\documentclass{article}
\usepackage{arxiv}
\setcitestyle{authoryear,open={(},close={)}}
\usepackage{graphicx}
\usepackage{amsmath}
\usepackage{amsthm}
\usepackage{booktabs}
\usepackage{array}
\usepackage{longtable}
\usepackage{threeparttable}
\usepackage{xcolor}
\usepackage[normalem]{ulem}
\usepackage{cleveref}
\usepackage{placeins}
\usepackage{float}
\usepackage{placeins}
\usepackage{siunitx}
\usepackage{makecell}
\usepackage{csquotes}
\usepackage[ruled,vlined,linesnumbered]{algorithm2e}
\usepackage{afterpage}
\usepackage{amsmath,amssymb,amsthm}
\usepackage{xspace}

\usepackage[breakable]{tcolorbox}
\usepackage{listings}
\usepackage{tikz}
\usepackage{nth}
\usepackage{adjustbox}
\usepackage{multirow}
\usepackage{subcaption}
\usepackage{crossreftools}
\usepackage{xcolor}
\usepackage{colortbl}
\usepackage{acro}

\DeclareSIUnit{\min}{min}
\DeclareSIUnit{\usd}{USD}
\DeclareSIUnit{\h}{h}

\newtcolorbox{promptframe}[2][]{%
  breakable,
  colback=gray!4,
  colframe=black!60,
  boxrule=0.4pt,
  arc=1.5pt,
  title={#2},
  fonttitle=\small\bfseries,
  coltitle=white,
  colbacktitle=black!60,
  left=4pt, right=4pt, top=4pt, bottom=4pt,
  #1
}
\newcounter{prompt}
\crefname{prompt}{prompt}{prompts}
\Crefname{prompt}{Prompt}{Prompts}

\lstdefinestyle{jinja}{
  moredelim=[s][\color{blue!55!black}]{\{\{}{\}\}},
  moredelim=[s][\color{purple!70!black}]{\{\%}{\%\}},
  moredelim=[s][\color{black!50}\itshape]{\{\#}{\#\}},
}
\newcommand{\promptfile}[3][]{%
  \refstepcounter{prompt}%
  \begin{promptframe}[#1]{Prompt \theprompt: #2}%
    \lstinputlisting[style=jinja]{#3}%
  \end{promptframe}%
}

\theoremstyle{remark}

\usetikzlibrary{patterns}

\newcommand{\jo}{\char`\{}
\newcommand{\jc}{\char`\}}

\newcommand{\eqcontrib}{$^{*}$}
\newcommand{\eqsup}{$^{\dagger}$}

\newcommand{\E}{\mathbb{E}}

\newcommand{\shotrow}[2]{\makebox[\linewidth]{#1\hfill#2}}

\newcommand{\uiimgheight}{0.35\textheight}
\NewDocumentCommand{\uiimg}{O{0.35\textheight} O{} m}{{%
  \setlength{\fboxsep}{0pt}\setlength{\fboxrule}{0.3pt}%
\fbox{\includegraphics[#2,width=\dimexpr\linewidth-2\fboxrule\relax,
    height=#1,keepaspectratio]{figs/ui/#3}}}}

\NewDocumentCommand{\shot}{O{} O{} m m}{%
  \begin{subfigure}[t]{0.48\linewidth}\vspace{0pt}\centering
    \captionsetup{font=footnotesize,justification=raggedright}%
    \uiimg[\uiimgheight][#2]{#3}\caption{#4}%
\if\relax\detokenize{#1}\relax\else\label{#1}\fi
  \end{subfigure}}

\newcommand{\umlpage}[2]{%
  \clearpage\thispagestyle{empty}%
  \noindent\vbox to \textheight{\vss
    \noindent\makebox[\linewidth][c]{\adjustbox{max width=580pt,max totalheight=660pt}{%
      \hypersetup{pdfborder={0 0 0}}\sffamily #1\unskip}}
    \captionsetup{hypcap=false}#2
  \vss}
  \clearpage}
\newcommand{\umlpagefigure}[3]{%
  \afterpage{\umlpage{#1}{\captionof{figure}{#2}\label{#3}}}}

\newcommand{\heval}{\textsuperscript{$\star$}\xspace}
\newcommand{\pref}[1]{P\ref{prompt:#1}}
\newcommand{\pslug}[1]{\hyperref[prompt:#1]{\textcolor{blue!55!black}{\texttt{#1}}}}

\crefname{algocf}{Algorithm}{Algorithms}\Crefname{algocf}{Algorithm}{Algorithms}

\newcommand{\onetcenter}{\onet Center}

\title{
TaskNet: Building Occupational Task \\Inventories from Worker Interviews at Scale
}

\author{%
  Jennifer Wang\eqcontrib{}$^{,1}$ \qquad
  Andy Haupt\eqcontrib{}$^{,2}$ \qquad
  Isaac Robinson$^{3}$ \\[0.2em]
  Phil Lewis$^{4}$ \qquad
  Erik Brynjolfsson\eqsup{}$^{,2,5}$ \qquad
  Diyi Yang\eqsup{}$^{,1}$\\[0.6em]
  {\small $^{1}$Stanford University, Department of Computer Science}\\
  {\small $^{2}$Stanford Institute for Human-Centered Artificial Intelligence}\\
  {\small $^{3}$Mercor Inc.}\\
  {\small $^{4}$National Center for O*NET Development}\\
  {\small $^{5}$National Bureau of Economic Research}\\[0.25em]
  {\small \eqcontrib{}Equal contribution. \eqsup{}Equal supervision.}%
}
\acsetup{first-style = long-short}

\newcommand{\onet}{O\textsuperscript{*}\kern-0.05em NET\xspace}
\newcommand{\sonet}{TaskNet\xspace}
\newcommand{\interviewer}{\sonet Interviewer\xspace}

\DeclareAcronym{onet}{
  short = {O\textsuperscript{*}\kern-0.05em NET},
  long  = Occupational Information Network
}
\DeclareAcronym{onetcenter}{
  short = O\textsuperscript{*}\kern-0.05em NET Center,
  long  = National Center for O\textsuperscript{*}\kern-0.05em NET Development
}
\DeclareAcronym{tasknet}{
  short = TaskNet,
  long  = Stanford Task Network
}

\date{\today}

\begin{document}

\maketitle

\begin{abstract}
Understanding how AI is reshaping work requires an accurate account of the tasks workers perform. Workers are often the first to see how their jobs are changing, 
as new responsibilities and tools often appear in everyday work before these changes reach formal descriptions. 
Interviews with workers can help capture these emerging changes in job tasks. 
Yet existing methods support standardized ratings across workers, while open-ended conversations with workers remain costly to collect and synthesize at scale. 
We introduce the Stanford Task Network (\textbf{TaskNet}), an occupational taxonomy grounded directly in workers' accounts of their everyday work. To construct TaskNet, we develop a mixed-initiative system that
induces task inventories directly from workers. The system conducts interviews, standardizes reports into individual task lists, and aggregates these lists into occupational task inventories. 
Applied to six occupations spanning a range of education requirements and AI exposure, our system interviews 132 workers and produces 202 task statements from \num{2726} reports, all of which were accepted by  \onet Center analysts, compared to roughly \qty{65}{\%} of workers’ write-in task suggestions collected through the current \onet data collection process, a major alternative source for emerging tasks. 
Every statement is validated by 318 incumbents in \num{7923} ratings of relevance and importance.
Relative to the task data from the \onet 31.0 database for the sampled occupations, \sonet covers 75\% of the 118 published \onet tasks and adds \num{79} tasks with no \onet counterpart and \num{58} that refine existing statements.
It covers \qty{89}{\%} of tasks reported by held-out workers, compared with \qty{79}{\%} for \onet, and a larger share of the activities described in employer job postings (72.5\% vs. 70.2\%).
Downstream, \sonet changes AI exposure estimates in both directions, raising them for Software Developers and Lawyers, two occupations where AI's effects are widely debated. Because such estimates guide workforce policy and training, more complete and up-to-date task lists can help direct these efforts toward the workers most likely to be affected. 
\sonet provides a foundation for keeping occupational information current and grounded in workers' experiences as AI reshapes work.
\end{abstract}

\section{Introduction}\label{sec:intro}
Thirty years ago, the Occupational Information Network (\onet) was created with an ambitious goal: to prepare workers and the institutions that train and employ them for a rapidly changing economy. 
Workers needed to understand how their skills translated to new opportunities, educators needed to know what capabilities to develop, and employers needed a common language for describing the work they needed done. \onet became the main source of occupational information in the U.S., providing systematic descriptions of more than \num{900} occupations, including the tasks workers perform and the knowledge and skills those tasks require \citep{peterson1999onet}.

Today, \onet's mission has taken on new importance.
As AI systems expand their capabilities on economically relevant tasks, researchers and policymakers need occupational information that is both current and granular \citep{autor2024newfrontiers,epoch2026towardanonetforairnd}. Task inventories have long been used to study how technology changes work activities and, through them, labor demand \citep{autor2003skill,autor2013putting,acemoglu2019automation}. Researchers now rely extensively on \onet task statements to estimate AI exposure \citep{brynjolfsson2018machines,felten2021aioe,webb2020,eloundou2024gpts, putka2026indexing},
characterize AI use \citep{ handa2025which,tomlinson2025working,chatterji2025},
and study AI's effects on employment \citep{brynjolfsson2025canaries}. 

The quality of these analyses depends on how occupational tasks are collected. 
\onet primarily gathers task information through structured surveys of workers and occupational experts.
Incumbents receive a list of task statements, rate each for relevance, frequency, and importance, and may write in tasks the list omits \citep{dierdorff2011}. Surveys provide standardized measurements of known tasks but are less suited to discovering work not already represented in the inventory.
Interviews offer a complementary approach. Rather than asking workers to react to pre-written statements, interviews allow them to describe their work in their own words. Workers can explain how they perform their responsibilities in practice, identify activities that are new or changing, and elaborate on them through follow-up questions. This makes interviews especially valuable for surfacing work that existing task lists or employee-facing records may not capture.

Until recently, conducting and synthesizing interviews at scale was prohibitively costly. Language models now make both more feasible. AI interviewers can elicit detailed worker accounts through open-ended conversations and follow-ups.
AI can also support concept discovery and aggregation to organize those accounts into a task taxonomy (\Cref{subsec:litrev}).
We bring these capabilities together in 
the Stanford Task Network (\sonet) Interviewer, an adaptive interview
system that induces occupational task inventories from workers' accounts of
their everyday work. 
Turning these accounts into comprehensive, comparable task inventories raises two challenges. 
First, workers tend to describe their work through episodes and anecdotes rather than discrete tasks, so the interviewer must elicit task-level detail and cover the full range of responsibilities without leading the worker. The \interviewer tracks coverage of a topic guide and infers a likely task inventory from the worker's role to probe tasks not yet mentioned. Second, interviews do not deliver the comparability that surveys get by design. Tasks reported by different workers must be combined into a single inventory, which means merging paraphrases, reconciling differences in granularity, and preserving infrequent but genuine tasks. Standard embedding-based clustering is poorly suited to this, because textual
similarity does not track whether two reports describe the same work, nor at what level of detail they should count as one task. The \interviewer aggregates tasks through an iterative procedure that adapts hierarchical task analysis and functional job analysis to language-model clustering. Each task statement remains traceable to the interview excerpts that support it.

We apply the \interviewer to six occupations---Personal Care Aides, Software Developers, Elementary School Teachers, Except Special Education, Emergency Medicine Physicians, Dishwashers, and Lawyers---selected to span education and training requirements and AI exposure, with recently updated \onet task data and clear occupational boundaries.
From interviews with 132 workers (20--25 per occupation), we construct TaskNet, a taxonomy of 202 task statements synthesized from \num{2726} task reports.
Trained \onet Center analysts judge all 202 \sonet statements valid under \onet’s standards, making them eligible for review as \emph{Emerging Tasks}. Another 318 incumbents (31--69 per occupation) provide \num{7923} ratings of task importance, time spent, verifiability, and variation in performance, enriching the inventory for analyses of task differences and AI exposure.
Compared with \onet, \sonet identifies 79 new and 58 refined tasks while covering 75\% of existing task statements (\Cref{subsec:overlap}). It also covers more tasks reported by held-out workers (89.3\% vs. 78.6\%; higher in five of six occupations) and more activities in employer job postings (72.5\% vs. 70.2\%; higher in four of six; \Cref{subsec:sample-comparison,subsec:postings}).
These differences affect downstream AI exposure estimates \citep{putka2026indexing}.  Under both the measures of \citet{eloundou2024gpts} and \citet{tomei2026rl}, \sonet raises exposure scores relative to \onet for Lawyers, Software Developers, and Elementary School Teachers, but lowers them for Personal Care Aides.
Much of this difference comes from newly identified coordination and oversight tasks. Although these tasks are highly exposed to AI, their reliance on human accountability and tacit knowledge suggests that such exposure may reflect complementarity as much as substitution. Finer-grained task descriptions also distinguish exposed from unexposed activities that \onet combines into broader tasks. Thus, task inventories shape both the overall level of estimated AI exposure and its distribution within occupations.
 
Beyond these six occupations, \sonet offers a repeatable approach to updating occupational task data from workers’ accounts. Extending the method across occupations and repeating it over time could reveal emerging responsibilities and changes in established tasks, providing a worker-centered complement to existing occupational data. 
Our contributions are as follows:
\begin{enumerate}
    \item We introduce the \interviewer (\Cref{subsec:discovery}), a mixed-initiative system that elicits tasks through semi-structured interviews with adaptive task probing, and verifies them through worker review.
    To our knowledge, we are the first to build occupational task inventories directly from workers’ own accounts in AI-conducted interviews.
    \item We present a task aggregation framework that derives an occupational task inventory from individual task lists (\Cref{subsec:aggregation}). The framework separates the definition of a task from the aggregation procedure, allowing task definitions to be revised while maintaining coverage and keeping tasks distinct.
    \item We propose a framework for evaluating task inventories as representations of occupational work. Because there is no ground truth for task lists, we triangulate across stakeholders and independent sources to test whether the inventory captures the work workers do.
    \item We release TaskNet, a worker-grounded taxonomy of 202 validated tasks across six occupations. Relative to \onet 31.0, it adds 79 newly identified tasks and 58 refinements, achieving higher coverage and finer granularity. 
    \item We find that \sonet produces different AI exposure estimates than \onet, with the largest increases for Lawyers and Software Developers and a decrease for Personal Care Aides. These differences highlight how more comprehensive and detailed task inventories can sharpen our understanding of where and how AI may affect work.
\end{enumerate}

\section{Related Work}\label{subsec:litrev}
\paragraph{Task inventories} Task lists have traditionally been built by job analysts through labor-intensive observation and analysis. Examples include the four editions of the Dictionary of Occupational Titles from 1939-1991 \citep{dol1991dot,peterson1999onet,miller1980dot} and the U.S. Air Force task inventories \citep{christal1974usaf,christal1988jobtask,ramseyklee1984handbook}. These efforts grounded task lists in direct study of workers but were costly to sustain across many occupations.
\onet broadens the sources of task information, drawing on surveys, write-in task statements, AI-assisted subject matter expert input, and other data sources \citep{apdot1993newdot,dierdorff2011,klein2025emerging,lewis2025drone}. Candidate tasks undergo review by occupational analysts before entering the inventory in a later survey cycle. \sonet introduces AI-conducted interviews as a complementary source of task statements, producing statements that meet \onet's standards and can enter its existing review process.

More recently, researchers have used language models to augment occupational data. 
\citet{putka2023nlp} predict the knowledge, skills, abilities, and other
characteristics (KSAOs) associated with occupations, \citet{lewis2024chatgpt}
predict additional task information, and \citet{lewis2025drone} generate
candidate tasks for drone manufacturing. \citet{klein2025emerging} describe the use of language models to assist \onet analysts in reviewing write-in task statements.
In these applications, language models either generate occupational information from their own knowledge or help process statements that workers have already submitted. 
In \sonet, workers provide the content of each task, while the model guides the
conversation and structures what workers report.

Separately, researchers have applied natural language processing methods to extract occupational information from job postings \citep{howison2025genai}, including skills \citep{deming2018kahn,atalay2020}. These approaches speed up the production of occupational data, but rely on model knowledge or employer-provided text rather than the workers who perform the tasks.

\sonet brings these strands together. Like the computational approaches,  it
uses language models to make the production of occupational data faster and
cheaper. Like \onet, it takes a human-centered approach, grounding task lists in incumbents' own accounts.

\paragraph{LLM-Based Interviewing} 
Recent advances in language models have enabled flexible systems for conducting semi-structured or adaptive interviews, ranging from single-LLM approaches guided by prompting \citep{geiecke2024,park2024agents,wuttke2024} to multi-agent systems \citep{liu2025mimitalkrevolutionizingqualitativeresearch,talaei2025storysageconversationalautobiographywriting, anugraha2026sparkme}. Many applications of LLM-based interviews focus on qualitative accounts of respondents' attitudes, experiences, and perspectives \citep{wuttke2024,cuevas2024collectingqualitativedatascale,wong2025}, with more recent work extending to professionals' descriptions of their work \citep{anthropic2025interviewer}. We build on this literature to elicit occupational tasks, drawing on mixed-initiative interaction \citep{horvitz1999principles,ziems2025culturecartographymappinglandscape} and conversational interviewing \citep{schober1997}.

\paragraph{AI-Assisted Qualitative Analysis}
Prior work uses language models to organize and synthesize open-ended text, including developing qualitative codebooks \citep{dai2023llmloop}, inducing interpretable concepts \citep{lam2024lloom}, and identifying latent topics \citep{pham2024topicgpt}. Related methods extract recurring patterns from large conversational datasets \citep{tamkin2024clio} and cluster semantically related observations \citep{zhang2023clusterllm,viswanathan2024fewshot}.

\section{System Design}\label{sec:system}

The \interviewer builds an occupational task inventory in three stages. \emph{Discovery} interviews individual workers and produces and verifies a task list for each worker (\Cref{subsec:discovery}). \emph{Aggregation} consolidates these lists into a single candidate inventory for the occupation (\Cref{subsec:aggregation}). \emph{Validation} brings in job analysts to review the inventory and workers to rate its tasks (\Cref{subsec:validation}).

We designed this system around three guiding principles. First, \emph{workers are the authority on their own work}. Every task in the inventory originates in an activity reported by workers during discovery. Second, \emph{task statements meet the standard that the \onetcenter{} applies in its own emerging tasks process}. This allows newly discovered tasks to enter the same adoption process as existing \onet tasks and preserves compatibility with the broader Occupational Information Network. Third, \emph{the inventory must support analyses that aggregate over tasks}. Such analyses require task statements to be consistent in granularity, collectively exhaustive of the work workers reported, and sufficiently distinct to prevent the same work from being counted twice.

\subsection{Task Discovery}\label{subsec:discovery}

\begin{figure}[htbp]
    \centering
    \includegraphics[width=\linewidth]{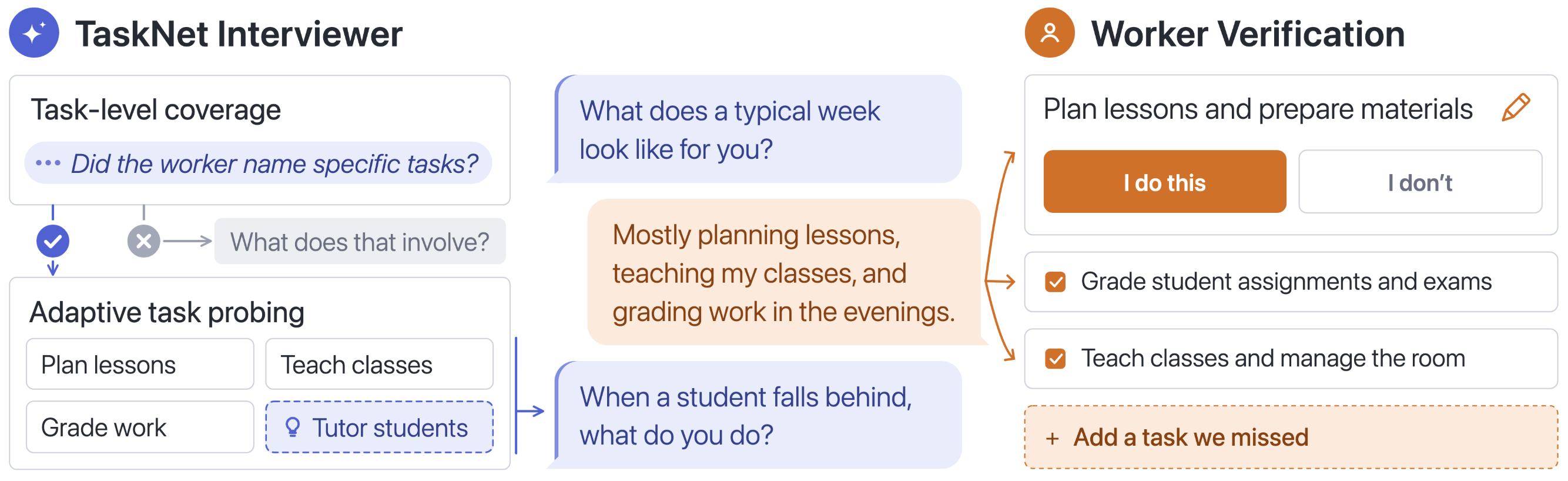}
    \caption{\textbf{The \interviewer elicits occupational tasks through a mixed-initiative process:} The interviewer (purple) conducts a semi-structured interview covering the core aspects of the worker's role.  After each answer, it checks whether the worker has named concrete tasks and follows up. It adaptively probes for tasks by comparing the tasks extracted so far with those likely for the role. The worker (orange)
   then verifies the resulting task list: they confirm, revise, or reject tasks the interviewer extracted and inferred, and add any tasks it missed.
    }
    \label{fig:task discovery}
\end{figure}

Task discovery aims to create a comprehensive task list for each worker. The challenge with creating exhaustive task lists is that a worker's first account of a job is rarely exhaustive \citep{morgeson1997social}. Workers are more likely to report recent or salient tasks while overlooking activities that are routine, infrequent, or taken for granted. Discovery therefore cannot simply record what workers volunteer.
We therefore treat task discovery as an \textbf{active elicitation} problem. To maximize coverage of the worker's task set, we apply a mixed-initiative design in which the interviewer helps the worker recall and elaborate on their responsibilities, a model constructs a candidate task list from the conversation and proposes likely missing tasks, and the worker confirms or revises the result (see \Cref{fig:task discovery}). 
Building on SparkMe \citep{anugraha2026sparkme}, our task induction system introduces three design innovations to a multi-agent framework for adaptive semi-structured interviews that tracks topic-guide coverage, incorporates emerging themes, and manages interview length.

First, we define topic coverage by tasks. Typically, in semi-structured interviews, a topic may be considered complete once the participant has addressed it. For task induction, this standard is insufficient: a participant can respond to every topic in broad terms (e.g., ``I see patients'') while yielding few concrete tasks. We therefore define coverage at the level of the task. A topic is complete only once the participant's response targets the granularity of an \onet task statement. Each coverage criterion evaluates the response in terms of the tasks it specifies. When a participant names a responsibility, tool, or stakeholder without describing the tasks it entails, the interviewer follows up to develop that description into concrete tasks.

Second, we search for uncovered tasks through adaptive task probing. An interviewer can adapt to themes that emerge in conversation, but it cannot pursue tasks that never surface in the first place.
Adaptive task probing addresses this gap by using knowledge of the worker's role to identify plausible omissions. Throughout the interview, the system maintains a running list of reported tasks. Separately, it infers a candidate task set for the worker's described role. This inventory draws on the model's prior knowledge of the role, conditioned on the conversation. The interviewer then compares these two lists and turns the most relevant gaps into open-ended follow-up questions. 

Finally, we present the induced task list for worker verification. Because recognizing a task is generally easier than recalling it \citep{mandler1980recognizing}, job analysis has long relied on inventories that incumbents review rather than requiring them to generate complete lists from scratch \citep{christal1974usaf}. Our approach preserves that advantage while personalizing the inventory to each worker. The system consolidates the reported tasks at \onet granularity and proposes additional tasks implied by the interview.
Across the 132 interviews that contribute to our six task inventories, workers reviewed \num{2798} proposed tasks, of which they confirmed \qty{94.2}{\%} unchanged, revised \qty{5.3}{\%}, deleted \qty{0.5}{\%}, and added 163 of their own.

\subsection{Task Aggregation}\label{subsec:aggregation}
Interviews provide rich accounts of work, but workers use different vocabulary and levels of detail, making their reports difficult to compare. Similar wording can describe distinct tasks, such as preparing meals and feeding clients, while different wording can describe the same task, such as recording vitals in an EHR and writing blood pressure in a care log. Aggregation must therefore resolve both \emph{task identity}---whether reports describe the same work---and \emph{task granularity}---the level of detail at which that work should be represented.
We introduce a framework that makes these boundary decisions explicit and produces standardized task inventories. \onet's guidelines specify how to formulate task statements but leave task boundaries largely to analyst judgment. Our framework separates the definition of a task from the aggregation procedure, allowing researchers to inspect boundary decisions and adapt the definition to different measurement needs.

Our definition combines hierarchical task analysis (HTA) and functional job analysis (FJA). HTA organizes work into goals and the actions used to achieve them, providing a basis for identifying reports of the same task \citep{annett1967task,stanton2006hta}. Because goals nest, however, HTA alone does not establish a consistent level of granularity \citep{stanton2006hta}. FJA helps establish that level by distinguishing workers' actions from their tools, materials, and settings \citep{fine1971introduction,fine1999fja}. Together, these principles define \emph{a task as the highest node in a goal hierarchy whose subtasks differ only in context}. Thus, recording vitals in different systems constitutes one task, while preparing meals and feeding clients remain distinct. Unlike similarity-based clustering, this criterion explicitly distinguishes differences in action from differences in context \citep{Steck_2024,zhou2022comprehensivesurveydeepclustering}.

We apply this definition through four iterative steps:
\emph{clustering, synthesis, overlap resolution, and coverage checking}.
First, we cluster worker reports by task identity and granularity, retaining only clusters reported by at least two workers, following \onet's emerging-tasks rule \citep{klein2025emerging}.
Second, a language model synthesizes each cluster into a task statement using \onet's guidelines \citep{onet2009taskwriting} and writing principles developed with feedback from \onetcenter  \ staff. Each statement generalizes only as far as its source reports support and is split if it combines distinct tasks.
Third, an LLM judge checks pairs of statements for overlap: duplicate or nested statements are merged, and partially overlapping statements are reworded to separate their scopes.
Finally, an LLM judge checks whether the revised statements still cover their source reports. Uncovered and unclustered reports are reassigned where possible; the remainder enter another round, continuing while new shared tasks emerge. We then manually compare each statement with its source reports and correct omissions or distortions.
These steps preserve distinct, measurable tasks while recovering coverage that may be lost during synthesis and revision.

\subsection{Task Validation}
\label{subsec:validation}

We use a multi-stakeholder validation procedure that pairs \onet analyst reviews with worker ratings. Job analysts assess task-writing quality and occupational fit, while workers assess whether the tasks reflect their jobs. These two assessments evaluate adherence to \onet's standards and fidelity to workers' accounts in line with our guiding principles.

Two trained job analysts at the \onetcenter{} jointly reviewed every statement using \onet's task-review procedure \citep{lewis2025drone}. They reached consensus on three questions: does the statement describe a task, does it meet \onet's writing guidelines \citep{onet2009taskwriting}, and is the work primarily performed by the target occupation? Their judgments distinguish valid occupational tasks from \emph{adjacent} tasks—valid work that would not belong in the target occupation's task list. We revised flagged statements in consultation with the analysts.

Workers assessed each statement on \onet's dimensions of \emph{relevance}, \emph{importance}, and \emph{frequency} \citep{onet_omb_clearance}. We retain tasks rated relevant by at least a quarter of incumbents. Among retained tasks, those with relevance of at least \qty{67}{\%} and mean importance of at least 3 are classified as \emph{core}, and the remainder are \emph{supplemental}. Workers also rated five additional, established properties relevant to AI capabilities, including duration \citep{metr2025domains,mertens2026crashing}, expertise requirements \citep{autor2025expertise}, and verifiability \citep{polanyi1966tacit} (\Cref{app:rating-items}; \Cref{app:characteristics}). Each worker rated a subset of statements to limit survey fatigue, with adaptive assignment balancing the number of ratings across tasks \citep{jeong2023exhaustive}.
\section{Task Inventories for Six Occupations}\label{sec:results}

To test the \interviewer, we recruited workers from six occupations in the \onet-SOC Taxonomy: Personal Care Aides (31-1122.00), Software Developers (15-1252.00), Elementary School Teachers, Except Special Education (25-2021.00), Emergency Medicine Physicians (29-1214.00), Dishwashers (35-9021.00), and Lawyers (23-1011.00)\footnote{We write Elementary School Teachers as shorthand, and drop the codes hereafter.}. We selected these occupations based on three criteria: the recency of their \onet task information (maximum of three years old with majority updated in 2025), their diversity in job zone\footnote{An \onet Job Zone is a group of occupations that share similar levels of required education, related work experience, and on-the-job training.} and AI exposure (see \Cref{sec:downstream}), and low ambiguity of their occupational titles. The last criterion avoids, for example, titles such as Accountants and Auditors (13-2011.00), for which respondents may conflate distinct specializations.
\begin{table}[H]
\centering
\small
\setlength{\tabcolsep}{4pt}
\begin{threeparttable}
\caption{\textbf{\sonet{} organizes content from worker interviews into 202 task statements, covering 89.3{\%} of reported activities.} Of the retained statements, \qty{89}{\%} are core tasks. The table summarizes inventory composition, source interviews (those used to construct the inventories), and coverage of their task reports by occupation. Supp.\ denotes supplemental tasks.}
\label{tab:tasklist-point}
\begin{tabular*}{\linewidth}{@{\extracolsep{\fill}}l
  S[table-format=3.0]
  S[table-format=3.0]
  S[table-format=2.0]
  S[table-format=2.0]
  S[table-format=3.0]
  S[table-format=4.0,group-minimum-digits=4]
  S[table-format=2.1]@{}}
\toprule
& \multicolumn{4}{c}{\sonet{} Inventory}
& \multicolumn{3}{c}{Source Interviews} \\
\cmidrule(lr){2-5} \cmidrule(lr){6-8}
Occupation & {Tasks} & {Core} & {Supp.} & {Core Share (\%)}
& {Workers} & {Task Reports} & {Coverage (\%)} \\
\midrule
Software Developers           & 44  & 40  & 4  & 91 & 21  & 468  & 87.4 \\
Lawyers                       & 32  & 28  & 4  & 88 & 22  & 529  & 83.6 \\
Elementary School Teachers    & 39  & 37  & 2  & 95 & 24  & 562  & 95.6 \\
Emergency Medicine Physicians & 38  & 36  & 2  & 95 & 25  & 556  & 91.5 \\
Personal Care Aides           & 36  & 30  & 6  & 83 & 20  & 344  & 94.2 \\
Dishwashers                   & 13  & 9   & 4  & 69 & 20  & 267  & 79.4 \\
\midrule
Total                         & 202 & 180 & 22 & 89 & 132 & 2726 & 89.3 \\
\bottomrule
\end{tabular*}
\end{threeparttable}
\end{table}
\subsection{Respondent Sample}\label{subsec:sample}

We recruited workers through Mercor Inc., an AI human data company. Workers reside and work in the 50 U.S. states and the District of Columbia, excluding California. Individuals living and working  in Puerto Rico and other U.S. territories are not included. Most participants came from Mercor’s existing platform population, while Dishwashers were also recruited externally through job-posting sites. A language model first identified likely occupational matches from candidates’ work histories and \onet occupation information, and Mercor staff then reviewed each match. Candidates who passed this review completed an interest form reporting their occupation, years of experience, and location. We required at least two years of relevant experience for Personal Care Aides and Dishwashers, and at least four years for the other four occupations.

Recruitment prioritized occupational fit and experience over representativeness. The sample is not stratified to match the U.S. workforce in the selected occupations (see \Cref{app:sample-stats} for sample characteristics). Workers were paid a minimum of \$80 per hour, or at a higher market rate for their occupation. Participation on the platform was voluntary.
This research was approved under IRB protocol 84069. 

Across six occupations, the \interviewer conducted discovery interviews with 132 workers (\Cref{subsec:discovery}) and collected task validations from 318 incumbents (\Cref{subsec:validation}), with modest demands on participants' time. Discovery interviews lasted a median of 29 minutes (IQR: 19--46 minutes)\footnote{Durations include breaks, which inflate mean completion times, so we report medians.}, with the shortest median durations among Dishwashers and Personal Care Aides (23 minutes) and the longest among Software Developers (43 minutes; \Cref{app:sample-stats}). Task validation took a comparable median of 28 minutes (IQR: 19--49 minutes), ranging from 16 minutes among Dishwashers to 40 minutes among Software Developers.

\subsection{\sonet Inventory}\label{subsec:task-list}

Across the six occupations, \sonet contains \num{202} task statements derived from interviews with \num{132} workers (\Cref{tab:tasklist-point}; full lists in \Cref{app:tasklists}). Inventories range from \num{13} tasks for Dishwashers to \num{44} for Software Developers, with Elementary School Teachers (\num{39}), Emergency Medicine Physicians (\num{38}), Personal Care Aides (\num{36}), and Lawyers (\num{32}) in between. Of these tasks, \num{180} (\qty{89}{\%}) are \emph{core} (i.e., relevant to at least two-thirds of workers and rated at least 3 in mean importance), capturing work that is both widespread and important. The remaining \num{22} are \emph{supplemental}, capturing less common or less central activities. Together, the statements cover \qty{89.3}{\%} of the \num{2726} tasks reported across the interviews, from \qty{79.4}{\%} for Dishwashers to \qty{95.6}{\%} for Elementary School Teachers.

\subsection{Task Overlap and Distinctiveness}
\label{subsec:overlap}

\begin{figure}[t]
    \centering
    \includegraphics[width=\linewidth]{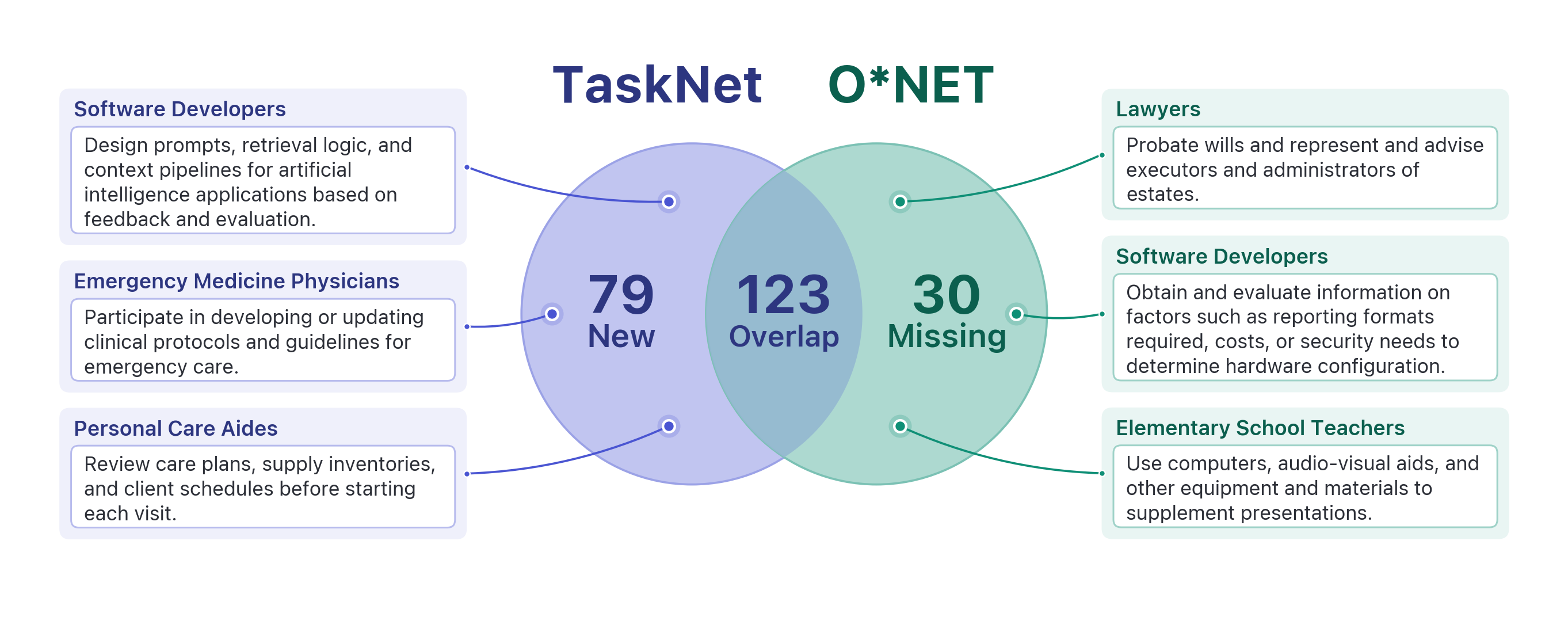}
\caption{\sonet recovers many existing \onet tasks while expanding coverage to additional activities. Across six occupations, \sonet contains 202 validated tasks and \onet contains 118. \sonet identifies 79 tasks with no \onet counterpart (\emph{new}), while 30 \onet tasks have no \sonet counterpart (\emph{missing}). The overlap is reported at \sonet's task granularity: 123 \sonet tasks correspond to 88 \onet tasks because a single \onet task can be represented by multiple, more granular \sonet tasks.
Examples of tasks unique to each inventory are shown.}
\label{fig:venn}
\end{figure}

\sonet overlaps substantially with \onet tasks while also identifying tasks not already captured by the existing inventory (\Cref{fig:venn}). Of the \num{118} \onet tasks, \num{88} (\qty{75}{\%}) are covered by \num{123} tasks in \sonet, as some existing tasks correspond to multiple tasks in \sonet. 
The remaining \num{30} (\qty{25}{\%}) are not covered, over a third of which are supplemental tasks. 
\sonet not only covers existing tasks but also adds tasks absent from \onet's inventory. Of the \num{202} tasks in \sonet, \num{79} (\qty{39}{\%}) lack an identified \onet counterpart (\emph{new}). The share of new tasks varies across occupations, ranging from \qty{15}{\%} for Dishwashers to \qty{52}{\%} for Software Developers.

Among the overlapping tasks, \sonet often provides finer-grained descriptions of existing tasks (\Cref{fig:distinct}). Of the \num{123} \sonet tasks with an identified \onet counterpart, \num{58} (\qty{47}{\%}) refine existing task descriptions by capturing more specific activities (\emph{refined}). The remaining \num{65} (\qty{53}{\%}) overlap without providing additional granularity (\emph{related}).

We use an LLM judge to map these relationships (\Cref{subsec:app-overlap}). The first authors independently labeled \num{40} randomly sampled statements, agreeing on counterpart presence at \qty{83}{\%} ($\kappa=0.66$) and the three-way relation at \qty{70}{\%} ($\kappa=0.53$). Where the authors agreed, the judge matched their labels \qty{85}{\%} and \qty{71}{\%} of the time, respectively (\Cref{app:human-eval}). 

\begin{figure}[H]
    \centering
    \includegraphics[width=\linewidth]{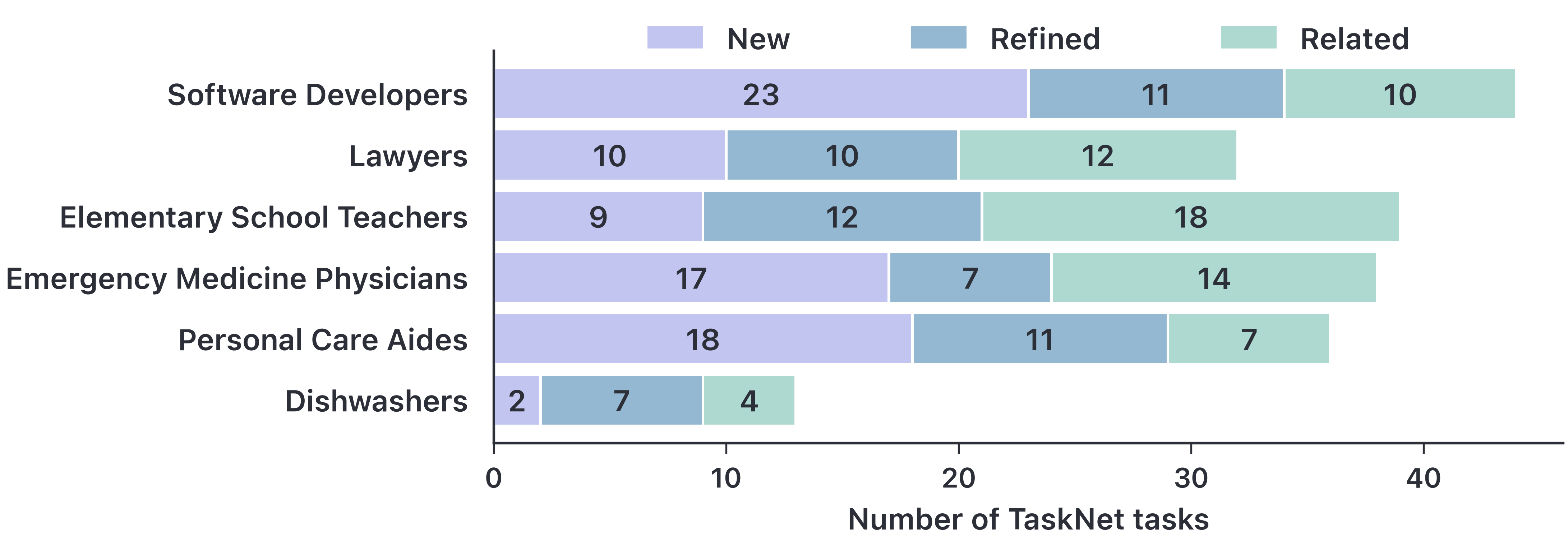}
\caption{\textbf{Most \sonet tasks add to or sharpen \onet, and the mix varies by occupation.} Each \sonet statement is assigned to \emph{New} (79), \emph{Refined} (a narrower subtask of an \onet task; 58), or \emph{Related} (overlapping with or broader than an \onet task; 65). New tasks make up about half of the inventories for Software Developers (23 of 44) and Personal Care Aides (18 of 36), whereas most Dishwashers statements refine or relate to existing \onet tasks (11 of 13).}
\label{fig:distinct}
    \label{fig:distinct}
\end{figure}
\section{Task Inventory Validation}\label{sec:comparison}
Although task inventories underpin much of the research on the economic impact of AI, there has been no systematic way to assess them, since no definitive list establishes the scope of an occupation’s tasks or their appropriate granularity.
We propose such a framework,  evaluating any task inventory at two levels: the quality of individual statements and the representativeness of the inventory as a whole. At the statement level, \emph{expert review} assesses task-writing quality and occupational fit (\Cref{subsec:results-review}). At the inventory level, we compare \sonet with \onet version 31.0  on how well they represent work beyond the construction sample from six occupations. An \emph{internal evaluation} tests coverage and cluster coherence on held-out worker reports collected through the same interview process (\Cref{subsec:sample-comparison}). An \emph{external evaluation} tests coverage of employers' descriptions of work in job postings (\Cref{subsec:postings}).

\subsection{Task Statement Quality}\label{subsec:results-review}

\paragraph{Every statement meets \onet’s standard for a task statement.} Occupational analysts at the \onetcenter reviewed \num{229} system-generated statements following \Cref{subsec:validation} and judged every task statement to be a valid task. For comparison, \qty{65.5}{\%} of initial write-in task suggestions provided by job incumbents and occupational experts were accepted as task statements in \onet's two most recent rounds of review (\onet's Analysis Cycles 26 and 27) \citep{lewis2026communication}.

Although every statement was a valid task, analysts flagged some that departed from \onet’s writing guidelines or described work primarily performed by another occupation. 
Their feedback led us to rewrite \qty{21}{\%} of statements (\Cref{app:add-review}).
The first authors separately checked each statement against its underlying worker reports before review, revising \qty{19}{\%} for fidelity.
Alongside revisions to wording, \onet analysts classified \qty{11}{\%} of tasks as \emph{adjacent}---valid tasks excluded from the respective occupation's task list due to occupational fit. The remaining \num{204} statements formed the primary list of \emph{occupational tasks}.

\paragraph{Workers recognize nearly every task as part of their work.} Workers in each occupation rated the \num{204} occupational
statements on \onet's dimensions of relevance, importance, and frequency. We retain statements that at least a quarter of workers rate as relevant to their occupation (\Cref{subsec:validation}), which removes two statements and leaves \num{202}. Of these statements, \num{180} (\qty{89}{\%}) are core, against \qty{82}{\%} of \onet's own tasks for these occupations (\Cref{tab:tasklist-point}). The gap is largest for Software Developers (\qty{91}{\%} vs. \qty{65}{\%}), Lawyers (\qty{88}{\%} vs. \qty{68}{\%}), and Personal Care Aides (\qty{83}{\%} vs. \qty{73}{\%}).

\subsection{Inventory Representativeness}
\label{subsec:sample-comparison}

To assess whether our inventories generalize beyond the interviews used to construct them, we compare \sonet and the sampled occupations from \onet 31.0 on two independent sources: internally, on tasks reported by workers held out from inventory construction, and externally, on tasks extracted from job postings. 

For internal evaluation, we interviewed \num{57} additional workers across the six occupations using the same recruitment and interview process. They reported \num{1184} tasks in total, none of which were used to build \sonet. We assess both the breadth and organization of each inventory using \emph{coverage} and \emph{silhouette score}. Coverage is the share of held-out tasks an LLM judge finds described by at least one statement. Silhouette scores use task embeddings to assess whether tasks assigned to the same best-matching statement are more similar than those assigned elsewhere (\Cref{tab:silhouette}).

For external evaluation, we use 2026 U.S. job postings from Revelio Labs, drawing on a \qty{1}{\%} random sample \citep{redivis_sample} and supplementing it with \num{1000} randomly selected postings each for Personal Care Aides, Elementary School Teachers, and Emergency Medicine Physicians. We extract task sentences
with the Job Ad Analysis Toolkit (JAAT) \citep{meisenbacher2025extractingonetfeaturesnlx} and split them into single activities, yielding \num{12474} activities from \num{2186} postings. An LLM then judges whether each inventory contains a statement describing each activity.

\paragraph{\sonet covers more of the held-out tasks.}
Our inventories achieve higher coverage in five of the six occupations, averaging \qty{89.3}{\%} compared with \onet's \qty{78.6}{\%} (\Cref{tab:crosswalk-coverage}). These differences are significant in all sampled occupations except Dishwashers, where both inventories cover \qty{85.7}{\%} of tasks. The gains are largest for Software Developers (\num{17.0} points), Emergency Medicine Physicians (\num{16.9}), and Personal Care Aides (\num{14.6}), where \onet leaves roughly a fifth to a third of the tasks workers report undescribed.

\begin{table}[H]
\centering
\small
\setlength{\tabcolsep}{5pt}
\begin{threeparttable}
\caption{\textbf{\sonet coverage is higher in five of six occupations, averaging \qty{89.3}{\%} versus \qty{78.6}{\%} with occupations weighted equally.} $\Delta$ is \sonet coverage minus \onet's, in percentage points. Standard errors are the standard deviation of a paired bootstrap that resamples held-out workers within each occupation (\num{10000} replications). 
$^{*}p<.05$, $^{**}p<.01$, $^{***}p<.001$.}
\label{tab:crosswalk-coverage}
\vspace{0.25em}
\begin{tabular*}{\columnwidth}{@{\extracolsep{\fill}}l
  S[table-format=2.0]
  S[table-format=4.0, group-minimum-digits=4, group-separator={,}]
  S[table-format=2.1]
  S[table-format=2.1]
  r@{}l
  c@{}}
\toprule
Occupation & {Workers} & {Tasks} & {\sonet\ (\%)} & {\onet\ (\%)} & \multicolumn{2}{c}{$\Delta$ (pp)} & {SE} \\
\midrule
Lawyers                       & 22 &  451 & 84.0 & 75.6 & $+8.4$  & $^{**}$  & (2.4) \\
Software Developers           & 10 &  264 & 81.4 & 64.4 & $+17.0$ & $^{***}$ & (3.3) \\
Emergency Medicine Physicians &  9 &  195 & 92.8 & 75.9 & $+16.9$ & $^{***}$ & (4.2) \\
Elementary School Teachers    &  6 &  143 & 97.9 & 90.9 & $+7.0$  & $^{***}$ & (1.5) \\
Personal Care Aides           &  5 &   82 & 93.9 & 79.3 & $+14.6$ & $^{*}$   & (5.5) \\
Dishwashers                   &  5 &   49 & 85.7 & 85.7 & $+0.0$  &         & (8.5) \\
\midrule
Pooled                        & 57 & 1184 & 89.3 & 78.6 & $+10.7$ & $^{***}$ & (2.0) \\
\bottomrule
\end{tabular*}
\end{threeparttable}
\end{table}

\paragraph{\sonet draws sharper boundaries between tasks.} Pooled across occupations, \sonet’s silhouette score under language model cosine similarity is nearly double \onet’s (\num{0.052} vs.\ \num{0.027}; $p<0.001$), with significant gains in four of six occupations. These gains range from \num{0.020} for Lawyers to \num{0.063} for Teachers (\Cref{app:silhouette}), suggesting that \sonet's statements capture tighter groups of related tasks, with less overlap between them.

\paragraph{\sonet also covers more activities in job postings.}
\label{subsec:postings}
Across six occupations, \sonet covers an average of \qty{72.5}{\%} of the activities in 2026 job postings, compared with \qty{70.2}{\%} for \onet, a difference of \num{2.3} percentage points (s.e.\ \num{0.6}, $p<0.001$; \Cref{tab:postings_jaat_coverage}). This difference varies by occupation. \sonet's coverage is higher for Personal Care Aides (\num{+11.4} percentage points) and Emergency Medicine Physicians  (\num{+10.1}), but lower for Elementary School Teachers (\num{-8.8}) and Dishwashers (\num{-7.4}), each at $p<0.001$.
Because job postings advertise selected activities rather than the full range of work, this comparison tests generalization beyond the interview sample.

\sonet's coverage advantage is driven by differences in task content. New \sonet tasks cover \num{6.5} percentage points of activities that \onet misses, whereas missing tasks in \onet cover only \num{3.4} points. For Software Developers, new tasks such as reviewing code changes and mentoring junior developers account for \num{13.5} points of coverage. In contrast, for work covered by both inventories, \onet's broader task descriptions better match generally worded job postings (\num{7.4} versus \num{6.6} points). This is particularly evident for Dishwashers, where general requirements such as maintaining kitchen cleanliness match \onet's broader tasks but not \sonet's specific descriptions.

\begin{table}[H]
\centering
\small
\setlength{\tabcolsep}{6pt}
\begin{threeparttable}
\caption{\textbf{\sonet covers more activities in job postings on average across occupations.}
Coverage is the percentage of activities that a language model judges to be described by an inventory statement. Postings are deduplicated by merging reposts and include only unique templates containing at least one task activity. $\Delta$ is \sonet minus \onet, in percentage points. Standard errors are estimated by bootstrapping postings within occupations (4,000 replications). $^{**}p<.01$, $^{***}p<.001$.}
\label{tab:postings_jaat_coverage}
\begin{tabular*}{\columnwidth}{@{\extracolsep{\fill}}l
  S[table-format=4.0, group-minimum-digits=4, group-separator={,}]
  S[table-format=5.0, group-minimum-digits=4, group-separator={,}]
  S[table-format=2.1]
  S[table-format=2.1]
  r@{}l
  c@{}}
\toprule
Occupation & {Postings} & {Activities} & {\sonet\ (\%)} & {\onet\ (\%)} & \multicolumn{2}{c}{$\Delta$ (pp)} & {SE} \\
\midrule
Software Developers           &  909 &  4733 & 79.2 & 74.1 & $+5.0$  & $^{***}$ & (0.9) \\
Lawyers                       &  279 &  1837 & 69.3 & 65.8 & $+3.5$  & $^{**}$  & (1.2) \\
Elementary School Teachers    &  137 &  1592 & 72.6 & 81.4 & $-8.8$  & $^{***}$ & (1.2) \\
Emergency Medicine Physicians &  202 &   575 & 68.9 & 58.8 & $+10.1$ & $^{***}$ & (2.3) \\
Personal Care Aides           &  549 &  3037 & 80.7 & 69.4 & $+11.4$ & $^{***}$ & (0.9) \\
Dishwashers                   &  110 &   700 & 64.1 & 71.6 & $-7.4$  & $^{***}$ & (1.7) \\
\midrule
Pooled                        & 2186 & 12474 & 72.5 & 70.2 & $+2.3$  & $^{***}$ & (0.6) \\
\bottomrule
\end{tabular*}
\end{threeparttable}
\end{table}

\section{New, Refined, and Missing Tasks}
\label{sec:qualitative}
Task-based models describe technological change as the net effect of two forces: automation \emph{displaces} labor from tasks it previously performed, while the creation of new tasks \emph{reinstates} it \citep{acemoglu2019automation}. The relation categories from \Cref{subsec:overlap} offer an initial view of both. New statements may signal emerging work, while missing tasks---\onet tasks with no counterpart in \sonet---may offer candidates for declining labor involvement or they may reflect methodological differences, such as sampling variation or \onet's use of multiple sources of task information.

To characterize each category, the first authors read all of its statements and identified recurring themes. We defined each theme in a codebook with inclusion and exclusion rules and applied it by consensus (\Cref{app:codebook}). For comparison, we coded the 79 new statements together with the 65 related statements, and the 30 unconfirmed \onet tasks together with the 88 covered ones, blind to category. Refined statements were coded against the \onet{} task they refine. Because the themes were derived from the same statements they describe, the resulting comparisons show which features distinguish each category in our data rather than test hypotheses specified in advance. The themes are also not exhaustive, so some statements fall outside them, and others span several.

\paragraph{New tasks surface invisible work.} 
Every occupation includes work that keeps it running but seldom appears in formal descriptions of the job \citep{Suchman1995MakingWV}. \citet{star1999layers} describe such work as invisible: backgrounded activity that enables occupations to carry out their core function. Over half of new statements (\qty{53}{\%}) fall into three themes that echo documented forms of invisible work, compared with about a third of related statements (\qty{34}{\%}). The most distinctive is \emph{oversight and quality assurance} (\qty{24}{\%} of new against \qty{9}{\%} of related): tasks that maintain standards and establish accountability for the quality and safety of the work, such as Lawyers approving staff-drafted reports and filings or Physicians countersigning residents' charts. The second is \emph{coordination} (\qty{22}{\%} against \qty{18}{\%}), in which workers hand off tasks, information, and responsibility between people, across shifts, and from one stage to the next, such as Physicians receiving patient information at shift changes or Developers passing completed features to quality assurance teams. The third is \emph{teaching and professional development} (\qty{11}{\%} against \qty{8}{\%}), tasks that sustain the expertise an occupation depends on, such as Physicians teaching residents or Personal Care Aides training staff in safe transfers.

\paragraph{Refined tasks clarify how work is structured and performed.}
Refined statements describe the core of each occupation (56 of 58 are core tasks). 
Refined statements add additional detail to their \onet{} counterparts in two ways. 48\% of our statements split an \onet task into the steps or duties it bundles (e.g., Lawyers' \enquote{represent clients in court or before government agencies} becomes drafting motions and briefs, preparing exhibits and witnesses, and presenting arguments). In 59\% of the tasks, it specifies how a task is performed, through particular methods, tools, or standards (e.g., Personal Care Aides' \enquote{Administer bedside or personal care, such as ambulation or personal hygiene assistance} becomes assisting clients with walking, transfers, and repositioning using mobility aids such as gait belts and ceiling lifts). 
The former reveals distinct duties within broad tasks, while the latter clarifies the conditions and requirements of performing them.

\paragraph{Missing tasks are \onet's least prevalent tasks.}
On \onet's own ratings, missing tasks are the ones its respondents report least often. 11 of the 30 missing tasks are supplemental, three times the share among covered tasks (37\% against 11\%). Our coding points the same way: 37\% are specialized or dated, against 5\% of covered tasks. Examples include Lawyers probating wills or serving as a trustee, guardian, or executor, and Dishwashers setting up banquet tables or packaging individual place settings. \onet may better capture such activities due to its sample.
 
\paragraph{Technology creates new tasks and displaces old ones.} 
\qty{20}{\%} of new statements depend on a recent tool or practice, against \qty{3}{\%} of shared ones. 
Technology enters the inventories in two ways. Sometimes it creates a task of its own, for example, Teachers reading and responding to email from colleagues or Developers building continuous integration and delivery pipelines. Technology also changes how existing tasks are done, for example, Teachers assigning computer-based activities to students. AI appears in the same two ways. For Software Developers, it creates new tasks such as designing prompts and evaluating model outputs. For Lawyers, it is a new object of existing review.
Technology can also render older task descriptions obsolete. For instance, four of the 17 \onet Software Developer tasks may predate current practice, such as \enquote{determine hardware configuration}, a decision that cloud platforms now largely abstract away.\footnote{%
All \onet tasks for our occupations were last updated between 2023 and 2025. Because these recently updated statements contain some potentially outdated terminology, our count may be a lower bound on obsolescence across \onet, especially where occupations were last updated considerably earlier.}

\section{Implications for AI Exposure Measurement}
\label{sec:downstream}
\label{subsec:task-exposure}

Nearly every AI exposure estimate relies on task inventories, making the choice of inventory consequential for measuring AI's potential labor market impacts. Conceptually, \emph{AI exposure} measures the degree to which AI capabilities overlap with the activities involved in a task \citep{webb2020, felten2021aioe}.
Exposure estimates therefore depend on how tasks are defined and represented in an inventory.
\sonet matches \onet's standards while covering more work in finer detail, making it a natural basis for revisiting exposure estimates. 

We use two established measures of AI exposure that rate each task based on its written description and average across tasks within each occupation.  Eloundou-$\beta$ \citep{eloundou2024gpts} captures whether access to a large language model would cut the time needed to complete a task by at least half, counting tasks that also require additional software at half weight (0--1 scale). RL feasibility \citep{tomei2026rl} uses a rubric to assess how feasible it is to train language models on a task through reinforcement learning (0--100 scale), based on dimensions including machine access, environment simulability, output gradeability, feedback frequency, and sequential decision depth (each rated 1--10; \Cref{app:exposure-measures}).
We then decompose the differences between inventories into contributions from newly identified, shared, and missing tasks.

\paragraph{Exposure estimates differ under \sonet and \onet in both directions.}
Lawyers show the largest differences (\num{+9.6} in RL feasibility and \num{+0.16} in Eloundou-$\beta$), followed by Software Developers (\num{+9.1} and \num{+0.07}) and Elementary School Teachers (\num{+8.1} and \num{+0.12}). Emergency Medicine Physicians score slightly higher (\num{+2.0} and \num{+0.03}), Dishwashers are unchanged, while Personal Care Aides score lower (\num{-6.5} and \num{-0.11}). Pooled across occupations, the net difference is \num{+3.7} points in RL feasibility and \num{+0.05} in Eloundou-$\beta$ (\Cref{tab:exposure_difference}).\footnote{Each occupation's exposure is a deterministic function of its task list rather than an estimate from a sample, so we report differences descriptively, without significance tests or confidence intervals. The differences describe the two inventories as constructed.}

\begin{table}[H]
\centering
\small
\setlength{\tabcolsep}{4pt}
\begin{threeparttable}
\caption{
\textbf{\sonet raises predicted AI exposure for some occupations but lowers it for others.} $\Delta$ is \sonet minus \onet. The pooled row weights the six occupations equally.}
\label{tab:exposure_difference}
\begin{tabular*}{\columnwidth}{@{\extracolsep{\fill}}l
S[table-format=1.2] S[table-format=1.2] r c S[table-format=2.1] S[table-format=2.1] r@{}}
\toprule
 & \multicolumn{3}{c}{Eloundou-$\beta$ (0--1)} & & \multicolumn{3}{c}{RL feasibility (0--100)} \\
\cmidrule(lr){2-4} \cmidrule(l){6-8}
Occupation & {\sonet} & {\onet} & {$\Delta$} & & {\sonet} & {\onet} & {$\Delta$} \\
\midrule
Software Developers           & 0.81 & 0.74 & $+0.07$ & & 62.4 & 53.3 & $+9.1$ \\
Lawyers                       & 0.55 & 0.39 & $+0.16$ & & 51.3 & 41.7 & $+9.6$ \\
Elementary School Teachers    & 0.38 & 0.26 & $+0.12$ & & 37.2 & 29.1 & $+8.1$ \\
Emergency Medicine Physicians & 0.26 & 0.24 & $+0.03$ & & 36.9 & 34.9 & $+2.0$ \\
Personal Care Aides           & 0.17 & 0.27 & $-0.11$ & & 12.2 & 18.7 & $-6.5$ \\
Dishwashers                   & 0.00 & 0.00 & $0.00$  & & 0.0  & 0.0  & $0.0$ \\
\midrule
Pooled (occupation-weighted)  & 0.36 & 0.32 & $+0.05$ & & 33.3 & 29.6 & $+3.7$ \\
\bottomrule
\end{tabular*}
\end{threeparttable}
\end{table}

\paragraph{New tasks drive the pooled difference.}
We decompose the exposure difference into the addition of new tasks, changes to shared tasks, and omission of missing tasks (\Cref{tab:impact_relation_decomposition}). New tasks raise RL feasibility in four of the six occupations, accounting for \num{+2.55} of the \num{+3.70} pooled difference, compared with \num{+0.71} from shared tasks and \num{+0.45} from missing tasks. For Eloundou-$\beta$, the \num{+0.046} difference is more evenly distributed across the three sources.
Among new tasks, the largest contributions come from coordination tasks (\num{+0.98}), followed by oversight and quality assurance (\num{+0.85}) and new technology (\num{+0.46}; \Cref{app:exposure-themes}). Coordination tasks are feasible because they do not require physical presence. Oversight tasks have more simulatable environments and verifiable outputs. And new technology tasks benefit from machine-accessible environments and frequent feedback.

\paragraph{Finer tasks reveal exposure within broader tasks.} Changes to shared tasks are larger within occupations but run both ways: they raise RL feasibility for Lawyers (\num{+8.5}), Software Developers (\num{+5.8}), and Elementary School Teachers (\num{+6.1}), but lower it for Emergency Medicine Physicians (\num{-3.9}) and Personal Care Aides (\num{-12.3}). These differences reflect how broad task descriptions can mask activities with different exposure levels. \sonet refines 28 \onet tasks into 58 statements, with the most exposed tasks scoring an average of \num{9.6} RL points and \num{0.18} on Eloundou-$\beta$ above their \onet counterparts. For example, \sonet separates an Emergency Medicine Physician task on coordinating medical staff ($\beta=0$; RL 16.7) into communicating patient status and orders ($\beta=0.5$; RL 51.4) and supervising residents ($\beta=0$; RL 0.0). This refinement locates AI exposure within a job, clarifying where AI capabilities may apply within occupations.
\section{Discussion}\label{sec:conclusion}

Understanding how AI changes work requires an up-to-date account of what people do in their jobs. This paper makes five contributions toward such an account. First, we introduce the \interviewer, a system that elicits tasks from incumbents through AI-conducted interviews with adaptive task probing and verifies them through worker review (\Cref{subsec:discovery}). Second, we present an aggregation framework that makes explicit two choices that most inventories make implicitly---whether different reports describe the same task and how finely tasks should be defined (\Cref{subsec:aggregation}). It defines task identity through hierarchical task analysis and task granularity through functional job analysis \citep{stanton2006hta,fine1999fja}, and applies these definitions in an iterative procedure that resolves overlaps and preserves coverage of the reported work.
Third, since task lists have no ground truth, we propose an evaluation framework that triangulates across \onetcenter{} Analysts, incumbents, worker ratings, and job postings (\Cref{sec:comparison}). Fourth, we release validated inventories for six occupations: \onetcenter{} Analysts judged all statements to be valid task statements, and incumbents endorsed all but two of the \num{204} as relevant. Finally, we show that AI exposure estimates differ between \sonet and \onet, with higher estimates under \sonet for Lawyers and Software Developers and lower estimates for Personal Care Aides (\Cref{sec:downstream}). 

\subsection{Explaining Differences in AI Exposure Estimates}

Substituting \sonet for \onet changes exposure estimates, with new tasks accounting for much of the difference (\Cref{subsec:task-exposure}). Three channels may explain this difference: task discovery methods, data collection periods, and worker samples. Our design cannot isolate each channel's respective contribution, so we discuss the evidence supporting each and its limitations.

\paragraph{Task Discovery Methods.} \onet's surveys ask incumbents to rate statements that already exist, and new tasks enter only through write-ins and Analyst review \citep{dierdorff2011,klein2025emerging}. In contrast, \sonet uses open-ended interviews that allow workers to describe their activities in their own words, with follow-ups to surface additional tasks (\Cref{subsec:discovery}). Under this explanation, \enquote{new} tasks are not necessarily newly emerging or increasingly performed tasks, but existing tasks that are newly documented. Over half of the new statements concern such invisible tasks, which contribute to the difference in exposure scores. These are activities that keep an occupation running but seldom appear in formal descriptions of a job \citep{star1999layers}. \sonet therefore captures AI-exposed work that existing inventories miss.

The high exposure of invisible tasks is notable because they typically draw on tacit knowledge and are difficult to fully automate. Work that is difficult to observe or articulate may still be exposed to AI, even if human judgment, accountability, and relationships may remain essential and prevent full automation. Hence, the extent to which AI replaces rather than supports human work depends not only on technical feasibility but also on how organizations choose to deploy it.

\paragraph{Task Collection Periods.} While we selected occupations whose \onet task information was updated recently (between 2023 and 2025), work may have evolved since, and \onet's discovery process adds new tasks only in later survey cycles (\Cref{sec:intro}). Some new statements do reflect genuinely recent work: \qty{20}{\%} depend on a recent tool or practice, against \qty{3}{\%} of related statements, and new technology is one theme behind the exposure difference. For these statements, \enquote{new} does mean newly performed. The high exposure of these tasks may partly reflect priorities of model developers. AI and related digital tools create new activities, such as prompt design and model evaluation, that align closely with the capabilities and environments developers are optimizing for.

\paragraph{Worker Sampling.} Finally, the inventories may differ because they draw on different worker samples. \sonet recruits workers through an AI data platform based on occupational fit and experience (\Cref{subsec:sample}), whereas \onet draws on multiple sampling frames, including business establishments, professional associations, and specialized occupational listings. These approaches may reach workers with different roles and experiences, potentially affecting which tasks are reported.
Notably, \onet tasks missing from \sonet are more often specialized or dated than covered tasks (\qty{37}{\percent} versus \qty{5}{\percent}). The omission of these tasks contributes to differences in AI exposure estimates.

\subsection{Limitations and Future Work}
Our approach has several limitations.

First, constructing task inventories requires judgments about task specificity and occupational fit. Although our task definition draws on existing theory \citep{stanton2006hta,fine1999fja}, it cannot eliminate subjectivity in determining task boundaries. Similarly, judgments about occupational fit may exclude relevant tasks: \qty{81}{\%} of the statements analysts judged adjacent still met our task criterion, and more than half were core (\Cref{app:add-core-occupational}). Such tasks may fall outside prevailing occupational definitions even as they become more important in practice.  These choices affect downstream measures, as specificity determines how work is represented in task averages, while occupational fit determines which activities are counted.

Second, although our inventories represent our sample well, roughly twenty workers per occupation recruited through a single platform may not capture the full range of occupational tasks. Expanding beyond six occupations would enable broader validation and help establish whether task-based exposure predicts short-term labor market outcomes \citep{brynjolfsson2025canaries,lichtinger2025generative} or long-term employment projections \citep{massenkoff2026labor}.

Third, our task inventories capture individual activities but omit workers' preferences and broader attributes, including knowledge, skills, and abilities. By representing tasks as unordered lists, they also overlook how activities interact within workflows, even though these relationships shape how automation affects production \citep{demirer2026chaining,gilbreth1921process,hammer1990reengineering,malone1994interdisciplinary}. Future work could use AI-guided interviews to capture both the human and organizational context surrounding tasks.

Despite these limitations, our study offers a proof of concept for using worker interviews to document tasks at scale and modest expense. Scaling our method across occupations could support more current and detailed representations of work, as a stronger empirical foundation for anticipating changes in skill demand and guiding economic policy. AI may be driving an unprecedented transformation of work. Our information infrastructure for understanding this transformation must advance alongside it.

\section{Acknowledgments}
We would like to thank members of the Stanford Social and Language Technology Lab and the Stanford Digital Economy Lab for their helpful discussions and feedback. We are especially grateful to Tijana Zrnic, Bharat Chandar, David Autor, Luca Vendraminelli, Henri Beyer, Joachim Baumann, Vishakh Padmakumar, and Michael Ryan.
This research is supported in part by the Laude Moonshot Seed Grant on \enquote{Collaborative Intelligence for the Future of Work}\footnote{\url{https://www.laude.org/moonshots/one/collaborative-intelligence-future-of-work}}, ONR grant N000142412532,
Singapore Ministry of Digital Development and Information (to DY),
and the Stanford Digital Economy Lab.
JW is partially supported by NSF DGE-2146755. EB and AH received support from Schmidt Sciences.

\section{Author Contributions}
JW led the design and implementation of the TaskNet Interviewer system, including the AI interviewer and the worker verification interface. JW developed the task aggregation pipeline, with design input from AH. JW and AH jointly conducted the task inventory validation and exposure score analysis. JW and AH collaborated on writing the paper. IR coordinated the data partnership with Mercor, including worker recruitment and research operations. PL advised on validating the task inventory against \onet's standards and contributed to refining the paper's framing. EB and DY supervised the project, shaped its research direction and framing, as well as advised on study design and interpretation.

\bibliographystyle{plainnat}
\bibliography{main}

@techreport{onet2009taskwriting,
  author      = {{National Center for O*NET Development}},
  title       = {Appendix {B}: Task Writing Guidelines},
  institution = {National Center for O*NET Development},
  year        = {2009},
  note        = {Appendix to \emph{Greening of the World of Work: Implications for O*NET-SOC and New and Emerging Occupations}},
  url         = {https://www.onetcenter.org/dl_files/GreenTask_AppB.pdf}
}

@misc{epoch2026towardanonetforairnd,
  title={{Toward an O*NET for AI R\&D}},
  author={Jean-Stanislas Denain and Joe Kwon and Anson Ho},
  year={2026},
  url={https://epoch.ai/gradient-updates/toward-an-onet-for-ai-rnd},
  note={Accessed: 2026-09-26}
}

@article{annett1967task,
  author  = {Annett, John and Duncan, Keith D.},
  title   = {Task Analysis and Training Design},
  journal = {Occupational Psychology},
  volume  = {41},
  pages   = {211--221},
  year    = {1967}
}

@techreport{lewis2025drone,
  title       = {Adding Drone-Specific Tasks to the {O*NET} Database: Initial Identification of Emerging Tasks using {ChatGPT}},
  author      = {Lewis, Phil and Gregory, Christina and Morris, Jeremiah},
  institution = {National Center for O*NET Development},
  year        = {2025},
  month       = may,
  url         = {https://www.onetcenter.org/reports/Drone_Tasks.html}
}

@misc{anugraha2026sparkme,
      title={{SparkMe}: Adaptive Semi-Structured Interviewing for Qualitative Insight Discovery}, 
      author={David Anugraha and Vishakh Padmakumar and Diyi Yang},
      year={2026},
      eprint={2602.21136},
      archivePrefix={arXiv},
      primaryClass={cs.HC},
      url={https://arxiv.org/abs/2602.21136}, 
}

@techreport{klein2025emerging,
  title       = {Identification of Emerging Tasks in the {O*NET} System: A Revised Approach},
  author      = {Klein, Katherine and Pontikes, Mitchell and Dahlke, Jeffrey A. and
                 Putka, Dan J. and Crawford, Brittany F. and Reeder, Matthew C. and Lewis, Phil},
  institution = {Human Resources Research Organization (HumRRO), prepared for the
                 National Center for {O*NET} Development},
  number      = {2025 No.\ 021},
  type        = {Technical Report},
  year        = {2025},
  month       = feb,
  url         = {https://www.onetcenter.org/dl_files/EmergingTasks_RevisedApproach.pdf},
}

@techreport{dierdorff2011,
  title       = {Summary of Procedures for {O*NET} Task Updating and New Task Generation},
  author      = {Dierdorff, Erich C. and Norton, Jennifer J.},
  institution = {National Center for {O*NET} Development},
  year        = {2011},
  url         = {https://www.onetcenter.org/reports/TaskUpdating.html},
}

@inproceedings{horvitz1999principles,
  author    = {Horvitz, Eric},
  title     = {Principles of Mixed-Initiative User Interfaces},
  booktitle = {Proceedings of the {SIGCHI} Conference on Human Factors in Computing Systems ({CHI} '99)},
  pages     = {159--166},
  year      = {1999},
  doi       = {10.1145/302979.303030}
}

@article{peterson2001understanding,
author = {PETERSON, NORMAN G. and MUMFORD, MICHAEL D. and BORMAN, WALTER C. and JEANNERET, P. RICHARD and FLEISHMAN, EDWIN A. and LEVIN, KERRY Y. and CAMPION, MICHAEL A. and MAYFIELD, MELINDA S. and MORGESON, FREDERICK P. and PEARLMAN, KENNETH and GOWING, MARILYN K. and LANCASTER, ANITA R. and SILVER, MARILYN B. and DYE, DONNA M.},
title = {UNDERSTANDING WORK USING THE OCCUPATIONAL INFORMATION NETWORK (O*NET): IMPLICATIONS FOR PRACTICE AND RESEARCH},
journal = {Personnel Psychology},
volume = {54},
number = {2},
pages = {451-492},
doi = {https://doi.org/10.1111/j.1744-6570.2001.tb00100.x},
url = {https://onlinelibrary.wiley.com/doi/abs/10.1111/j.1744-6570.2001.tb00100.x},
eprint = {https://onlinelibrary.wiley.com/doi/pdf/10.1111/j.1744-6570.2001.tb00100.x},
year = {2001}
}

@misc{onetcenter_dictionary,
  author       = {{National Center for O*NET Development}},
  title        = {{O*NET} 31.0 Data Dictionary},
  year         = {2026},
  institution  = {U.S. Department of Labor, Employment and Training Administration},
  url          = {https://www.onetcenter.org/dictionary/31.0/excel/task_statements.html},
  urldate      = {2026-10-22},
  note         = {Section ``Task Statements''}
}

@article{wilson1990value,
  author  = {Wilson, Mark A. and Harvey, Robert J.},
  title   = {The Value of Relative-Time-Spent Ratings in Task-Oriented Job Analysis},
  journal = {Journal of Business and Psychology},
  year    = {1990},
  volume  = {4},
  number  = {4},
  pages   = {453--461},
  doi     = {10.1007/BF01013608}
}

@book{dol1991dot,
  author    = {{U.S. Department of Labor, Employment and Training Administration}},
  title     = {Dictionary of Occupational Titles},
  edition   = {4th, revised},
  publisher = {U.S. Government Printing Office},
  address   = {Washington, DC},
  year      = {1991},
  note      = {Appendix C: Specific Vocational Preparation (SVP) levels 1--9}
}

@techreport{christal1974usaf,
  author      = {Christal, Raymond E.},
  title       = {The {U}nited {S}tates {A}ir {F}orce Occupational Research Project},
  institution = {Air Force Human Resources Laboratory, Occupational Research Division},
  address     = {Lackland AFB, TX},
  number      = {AFHRL-TR-73-75},
  year        = {1974}
}

@incollection{christal1988jobtask,
  author    = {Christal, Raymond E. and Weissmuller, Johnny J.},
  title     = {Job-Task Inventory Analysis},
  booktitle = {The Job Analysis Handbook for Business, Industry, and Government},
  editor    = {Gael, Sidney},
  volume    = {2},
  pages     = {1036--1050},
  publisher = {Wiley},
  address   = {New York},
  year      = {1988}
}

@techreport{ramseyklee1984handbook,
  author      = {Ramsey-Klee, Diane M.},
  title       = {Handbook for Construction of Task Inventories for {N}avy Enlisted Ratings},
  institution = {Navy Occupational Development and Analysis Center (NODAC)},
  address     = {Washington, DC},
  number      = {DTIC ADA150207},
  year        = {1984},
  doi         = {10.21236/ADA150207},
  note        = {Documents NOTAP task-inventory construction procedures}
}

@techreport{moore1976occupational,
  author      = {Moore, Brian E.},
  title       = {Occupational Analysis for Human Resource Development: A Review of Utility of the Task Inventory},
  institution = {Office of Civilian Manpower Management, Department of the Navy},
  address     = {Washington, DC},
  number      = {Research Report No. 25 (DTIC ADA026707)},
  year        = {1976},
  doi         = {10.21236/ADA026707}
}

@article{buehler1994exploring,
  author  = {Buehler, Roger and Griffin, Dale and Ross, Michael},
  title   = {Exploring the ``Planning Fallacy'': Why People Underestimate Their Task Completion Times},
  journal = {Journal of Personality and Social Psychology},
  year    = {1994},
  volume  = {67},
  number  = {3},
  pages   = {366--381},
  doi     = {10.1037/0022-3514.67.3.366}
}

@article{roy2005underestimating,
  author  = {Roy, Michael M. and Christenfeld, Nicholas J. S. and McKenzie, Craig R. M.},
  title   = {Underestimating the Duration of Future Events: Memory Incorrectly Used or Memory Bias?},
  journal = {Psychological Bulletin},
  year    = {2005},
  volume  = {131},
  number  = {5},
  pages   = {738--756},
  doi     = {10.1037/0033-2909.131.5.738}
}

@article{autor2003skill,
  author  = {Autor, David H. and Levy, Frank and Murnane, Richard J.},
  title   = {The Skill Content of Recent Technological Change: An Empirical Exploration},
  journal = {The Quarterly Journal of Economics},
  year    = {2003},
  volume  = {118},
  number  = {4},
  pages   = {1279--1333},
  doi     = {10.1162/003355303322552801}
}

@techreport{autor2014polanyi,
  author      = {Autor, David H.},
  title       = {Polanyi's Paradox and the Shape of Employment Growth},
  institution = {National Bureau of Economic Research},
  number      = {Working Paper 20485},
  year        = {2014},
  doi         = {10.3386/w20485}
}

@article{autor2015why,
  author  = {Autor, David H.},
  title   = {Why Are There Still So Many Jobs? The History and Future of Workplace Automation},
  journal = {Journal of Economic Perspectives},
  year    = {2015},
  volume  = {29},
  number  = {3},
  pages   = {3--30},
  doi     = {10.1257/jep.29.3.3}
}

@article{acemoglu2019automation,
  author  = {Acemoglu, Daron and Restrepo, Pascual},
  title   = {Automation and New Tasks: How Technology Displaces and Reinstates Labor},
  journal = {Journal of Economic Perspectives},
  year    = {2019},
  volume  = {33},
  number  = {2},
  pages   = {3--30},
  doi     = {10.1257/jep.33.2.3}
}

@book{levy2004new,
  author    = {Levy, Frank and Murnane, Richard J.},
  title     = {The New Division of Labor: How Computers Are Creating the Next Job Market},
  publisher = {Princeton University Press},
  address   = {Princeton, NJ},
  year      = {2004},
  doi       = {10.1515/9781400845927}
}

@article{autor2025expertise,
  author  = {Autor, David and Thompson, Neil},
  title   = {Expertise},
  journal = {Journal of the European Economic Association},
  year    = {2025},
  volume  = {23},
  number  = {4},
  pages   = {1203--1271},
  doi     = {10.1093/jeea/jvaf023},
  note    = {Also NBER Working Paper 33941}
}

@article{garicano2000hierarchies,
  author  = {Garicano, Luis},
  title   = {Hierarchies and the Organization of Knowledge in Production},
  journal = {Journal of Political Economy},
  year    = {2000},
  volume  = {108},
  number  = {5},
  pages   = {874--904},
  doi     = {10.1086/317671}
}

@book{polanyi1966tacit,
  author    = {Polanyi, Michael},
  title     = {The Tacit Dimension},
  publisher = {Doubleday},
  address   = {Garden City, NY},
  year      = {1966}
}

@article{brynjolfsson2018machines,
  author  = {Brynjolfsson, Erik and Mitchell, Tom and Rock, Daniel},
  title   = {What Can Machines Learn, and What Does It Mean for Occupations and the Economy?},
  journal = {AEA Papers and Proceedings},
  year    = {2018},
  volume  = {108},
  pages   = {43--47},
  doi     = {10.1257/pandp.20181019}
}

@article{eloundou2024gpts,
  author  = {Eloundou, Tyna and Manning, Sam and Mishkin, Pamela and Rock, Daniel},
  title   = {{GPTs} Are {GPTs}: Labor Market Impact Potential of {LLMs}},
  journal = {Science},
  year    = {2024},
  volume  = {384},
  number  = {6702},
  pages   = {1306--1308},
  doi     = {10.1126/science.adj0998}
}

@misc{handa2025which,
      title={Which Economic Tasks are Performed with {AI}? Evidence from Millions of {Claude} Conversations}, 
      author={Kunal Handa and Alex Tamkin and Miles McCain and Saffron Huang and Esin Durmus and Sarah Heck and Jared Mueller and Jerry Hong and Stuart Ritchie and Tim Belonax and Kevin K. Troy and Dario Amodei and Jared Kaplan and Jack Clark and Deep Ganguli},
      year={2025},
      eprint={2503.04761},
      archivePrefix={arXiv},
      primaryClass={cs.CY},
      url={https://arxiv.org/abs/2503.04761}, 
}

@misc{appel2025anthropic,
  author       = {Appel, Ruth and McCrory, Peter and Tamkin, Alex and McCain, Miles and Neylon, Tyler and Stern, Michael},
  title        = {Anthropic Economic Index Report: Uneven Geographic and Enterprise {AI} Adoption},
  howpublished = {Anthropic},
  year         = {2025},
  url          = {https://www.anthropic.com/research/anthropic-economic-index-september-2025-report}
}

@misc{tomlinson2025working,
      title={Working with {AI}: Measuring the Applicability of Generative {AI} to Occupations}, 
      author={Kiran Tomlinson and Sonia Jaffe and Will Wang and Scott Counts and Siddharth Suri},
      year={2025},
      eprint={2507.07935},
      archivePrefix={arXiv},
      primaryClass={cs.AI},
      url={https://arxiv.org/abs/2507.07935}, 
}

@misc{patwardhan2025gdpval,
      title={{GDPval}: Evaluating {AI} Model Performance on Real-World Economically Valuable Tasks}, 
      author={Tejal Patwardhan and Rachel Dias and Elizabeth Proehl and Grace Kim and Michele Wang and Olivia Watkins and Simón Posada Fishman and Marwan Aljubeh and Phoebe Thacker and Laurance Fauconnet and Natalie S. Kim and Patrick Chao and Samuel Miserendino and Gildas Chabot and David Li and Michael Sharman and Alexandra Barr and Amelia Glaese and Jerry Tworek},
      year={2025},
      eprint={2510.04374},
      archivePrefix={arXiv},
      primaryClass={cs.LG},
      url={https://arxiv.org/abs/2510.04374}, 
}

@techreport{putka2026indexing,
  author      = {Putka, Dan J. and Voss, Nathaniel M. and Lewis, Phil},
  title       = {Indexing the Impact of {AI} within the {O*NET} System: A Review of Methods and Development of Recommendations},
  institution = {National Center for {O*NET} Development},
  month       = jun,
  year        = {2026},
  url         = {https://www.onetcenter.org/reports/AI_Impact_Review.html}
}

@inproceedings{kwa2025measuring,
  author    = {Kwa, Thomas and West, Ben and Becker, Joel and Deng, Amy and Garcia, Katharyn and Hasin, Max and Jawhar, Sami and Kinniment, Megan and Rush, Nate and Von Arx, Sydney and Bloom, Ryan and Broadley, Thomas and Du, Haoxing and Goodrich, Brian and Jurkovic, Nikola and Miles, Luke Harold and Nix, Seraphina and Lin, Tao and Parikh, Neev and Rein, David and Sato, Lucas Jun Koba and Wijk, Hjalmar and Ziegler, Daniel M. and Barnes, Elizabeth and Chan, Lawrence},
  title     = {Measuring {AI} Ability to Complete Long Software Tasks},
  booktitle = {Advances in Neural Information Processing Systems 38 ({NeurIPS} 2025)},
  pages     = {102382--102435},
  year      = {2025},
  doi       = {10.52202/085713-3086},
  eprint    = {2503.14499},
  archivePrefix = {arXiv},
  primaryClass = {cs.AI}
}

@misc{metr2025domains,
  author       = {Kwa, Thomas and Cheng, Vincent},
  title        = {How Does Time Horizon Vary Across Domains?},
  year         = {2025},
  month        = jul,
  day          = {14},
  howpublished = {METR blog},
  institution  = {METR},
  url          = {https://metr.org/blog/2025-07-14-how-does-time-horizon-vary-across-domains/},
  urldate      = {2026-10-22},
  note         = {Code: \url{https://github.com/METR/cross-domain-horizon}}
}

@article{brynjolfsson2025generative,
  author  = {Brynjolfsson, Erik and Li, Danielle and Raymond, Lindsey},
  title   = {Generative {AI} at Work},
  journal = {The Quarterly Journal of Economics},
  year    = {2025},
  volume  = {140},
  number  = {2},
  pages   = {889--942},
  doi     = {10.1093/qje/qjae044}
}

@misc{brynjolfsson2025canaries,
  author       = {Brynjolfsson, Erik and Chandar, Bharat and Chen, Ruyu},
  title        = {Canaries in the Coal Mine? Six Facts about the Recent Employment Effects of Artificial Intelligence},
  howpublished = {Stanford Digital Economy Lab working paper},
  year         = {2025}
}

@article{noy2023experimental,
  author  = {Noy, Shakked and Zhang, Whitney},
  title   = {Experimental Evidence on the Productivity Effects of Generative Artificial Intelligence},
  journal = {Science},
  year    = {2023},
  volume  = {381},
  number  = {6654},
  pages   = {187--192},
  doi     = {10.1126/science.adh2586}
}

@misc{peng2023impact,
      title={The Impact of {AI} on Developer Productivity: Evidence from {GitHub} {Copilot}}, 
      author={Sida Peng and Eirini Kalliamvakou and Peter Cihon and Mert Demirer},
      year={2023},
      eprint={2302.06590},
      archivePrefix={arXiv},
      primaryClass={cs.SE},
      url={https://arxiv.org/abs/2302.06590}, 
}

@article{dellacqua2023navigating,
  author  = {Dell'Acqua, Fabrizio and McFowland III, Edward and Mollick, Ethan and Lifshitz, Hila and Kellogg, Katherine C. and Rajendran, Saran and Krayer, Lisa and Candelon, Fran{\c{c}}ois and Lakhani, Karim R.},
  title   = {Navigating the Jagged Technological Frontier: Field Experimental Evidence of the Effects of Artificial Intelligence on Knowledge Worker Productivity and Quality},
  journal = {Organization Science},
  year    = {2026},
  volume  = {37},
  number  = {2},
  pages   = {403--423},
  doi     = {10.1287/orsc.2025.21838}
}

@misc{lichtinger2025generative,
  author       = {Lichtinger, Guy and Hosseini Maasoum, Seyed Mahdi},
  title        = {Generative {AI} as Seniority-Biased Technological Change: Evidence from {U.S.} R\'esum\'e and Job Posting Data},
  howpublished = {SSRN Working Paper 5425555},
  year         = {2025},
  doi          = {10.2139/ssrn.5425555}
}

@article{huselid2005players,
  author  = {Huselid, Mark A. and Beatty, Richard W. and Becker, Brian E.},
  title   = {``{A} Players'' or ``{A} Positions''? {T}he Strategic Logic of Workforce Management},
  journal = {Harvard Business Review},
  volume  = {83},
  number  = {12},
  pages   = {110--117},
  year    = {2005}
}

@article{aguinis2014star,
  author  = {Aguinis, Herman and O'Boyle, Jr., Ernest},
  title   = {Star Performers in Twenty-First Century Organizations},
  journal = {Personnel Psychology},
  volume  = {67},
  number  = {2},
  pages   = {313--350},
  year    = {2014},
  doi     = {10.1111/peps.12054}
}

@misc{massenkoff2026labor,
  author       = {Massenkoff, Maxim and McCrory, Peter},
  title        = {Labor Market Impacts of {AI}: A New Measure and Early Evidence},
  howpublished = {Anthropic working paper},
  month        = mar,
  year         = {2026},
  url          = {https://www.anthropic.com/research/labor-market-impacts}
}

@misc{lewis2026communication,
  author       = {{National Center for O*NET Development}},
  title        = {Personal communication},
  month        = aug,
  year         = {2026},
  note         = {O*NET task analysis data for Cycles 26 and 27}
}

@article{jeong2023exhaustive,
  author  = {Jeong, Dahyeon and Aggarwal, Shilpa and Robinson, Jonathan and Kumar, Naresh and Spearot, Alan and Park, David Sungho},
  title   = {Exhaustive or Exhausting? {E}vidence on Respondent Fatigue in Long Surveys},
  journal = {Journal of Development Economics},
  volume  = {161},
  pages   = {102992},
  year    = {2023},
  doi     = {10.1016/j.jdeveco.2022.102992}
}

@misc{somerstep2026opensourceeconomicindex,
      title={The Open Source Economic Index of {AI} Adoption and Capability}, 
      author={Seamus Somerstep and Aritra Guha and Divesh Srivastava and Yuekai Sun},
      year={2026},
      eprint={2606.26118},
      archivePrefix={arXiv},
      primaryClass={cs.CY},
      url={https://arxiv.org/abs/2606.26118}, 
}

@inproceedings{zhao2024wildchat,
  author    = {Zhao, Wenting and Ren, Xiang and Hessel, Jack and Cardie, Claire and Choi, Yejin and Deng, Yuntian},
  title     = {{WildChat}: 1{M} {ChatGPT} Interaction Logs in the Wild},
  booktitle = {The Twelfth International Conference on Learning Representations ({ICLR} 2024)},
  year      = {2024},
  eprint    = {2405.01470},
  archivePrefix = {arXiv},
  primaryClass = {cs.CL}
}

@book{miller1980dot,
  editor = {Miller, Ann R. and Treiman, Donald J. and Cain, Pamela S. and Roos, Patricia A.},
  title = {Work, Jobs, and Occupations: A Critical Review of the {Dictionary of Occupational Titles}},
  year = {1980},
  publisher = {National Academy Press},
  address = {Washington, DC},
  doi = {10.17226/92},
}

@book{peterson1999onet,
  editor    = {Peterson, Norman G. and Mumford, Michael D. and Borman, Walter C. and Jeanneret, P. Richard and Fleishman, Edwin A.},
  title     = {An Occupational Information System for the 21st Century: The Development of {O*NET}},
  year      = {1999},
  publisher = {American Psychological Association},
  address   = {Washington, DC},
  doi       = {10.1037/10313-000}
}

@article{stanton2006hta,
  author  = {Stanton, Neville A.},
  title   = {Hierarchical Task Analysis: Developments, Applications, and Extensions},
  year    = {2006},
  journal = {Applied Ergonomics},
  volume  = {37},
  number  = {1},
  pages   = {55--79},
  doi     = {10.1016/j.apergo.2005.06.003}
}

@article{putka2023nlp,
  author  = {Putka, Dan J. and Oswald, Frederick L. and Landers, Richard N. and Beatty, Adam S. and McCloy, Rodney A. and Yu, Martin C.},
  title   = {Evaluating a Natural Language Processing Approach to Estimating {KSA} and Interest Job Analysis Ratings},
  year    = {2023},
  journal = {Journal of Business and Psychology},
  volume  = {38},
  number  = {2},
  pages   = {385--410},
  doi     = {10.1007/s10869-022-09824-0}
}

@techreport{lewis2024chatgpt,
  author = {Lewis, Phil and Morris, Jeremiah},
  title = {Supplementing the {O*NET} Sources of Additional Information: A Preliminary Exploration of the Use of {ChatGPT}},
  year = {2024},
  institution = {National Center for O*NET Development},
  url = {https://www.onetcenter.org/reports/SAI_GPT.html},
}

@article{howison2025genai,
  author  = {Howison, Mark and Ensor, William O. and Maharjan, Suraj and Parikh, Rahil and Sengamedu, Srinivasan H. and Daniels, Paul and Gaither, Amber and Yeats, Carrie and Reddy, Chandan K. and Hastings, Justine S.},
  title   = {Extracting Structured Labor Market Information from Job Postings with Generative {AI}},
  year    = {2025},
  journal = {Digital Government: Research and Practice},
  volume  = {6},
  number  = {1},
  pages   = {1--12},
  doi     = {10.1145/3674847}
}

@article{atalay2020,
  author  = {Atalay, Enghin and Phongthiengtham, Phai and Sotelo, Sebastian and Tannenbaum, Daniel},
  title   = {The Evolution of Work in the {United States}},
  year    = {2020},
  journal = {American Economic Journal: Applied Economics},
  volume  = {12},
  number  = {2},
  pages   = {1--34},
  doi     = {10.1257/app.20190070}
}

@article{deming2018kahn,
  author  = {Deming, David J. and Kahn, Lisa B.},
  title   = {Skill Requirements across Firms and Labor Markets: Evidence from Job Postings for Professionals},
  year    = {2018},
  journal = {Journal of Labor Economics},
  volume  = {36},
  number  = {S1},
  pages   = {S337--S369},
  doi     = {10.1086/694106}
}

@article{autor2024newfrontiers,
  author = {Autor, David and Chin, Caroline and Salomons, Anna and Seegmiller, Bryan},
  title = {New Frontiers: The Origins and Content of New Work, 1940--2018},
  year = {2024},
  journal = {The Quarterly Journal of Economics},
  volume = {139},
  number = {3},
  pages = {1399--1465},
  doi = {10.1093/qje/qjae008},
}

@article{felten2021aioe,
  author  = {Felten, Edward and Raj, Manav and Seamans, Robert},
  title   = {Occupational, Industry, and Geographic Exposure to Artificial Intelligence: A Novel Dataset and Its Potential Uses},
  year    = {2021},
  journal = {Strategic Management Journal},
  volume  = {42},
  number  = {12},
  pages   = {2195--2217},
  doi     = {10.1002/smj.3286}
}

@misc{webb2020,
  author       = {Webb, Michael},
  title        = {The Impact of Artificial Intelligence on the Labor Market},
  year         = {2020},
  howpublished = {SSRN Working Paper 3482150},
  doi          = {10.2139/ssrn.3482150}
}

@misc{tamkin2024clio,
      title={{Clio}: Privacy-Preserving Insights into Real-World {AI} Use}, 
      author={Alex Tamkin and Miles McCain and Kunal Handa and Esin Durmus and Liane Lovitt and Ankur Rathi and Saffron Huang and Alfred Mountfield and Jerry Hong and Stuart Ritchie and Michael Stern and Brian Clarke and Landon Goldberg and Theodore R. Sumers and Jared Mueller and William McEachen and Wes Mitchell and Shan Carter and Jack Clark and Jared Kaplan and Deep Ganguli},
      year={2024},
      eprint={2412.13678},
      archivePrefix={arXiv},
      primaryClass={cs.CY},
      url={https://arxiv.org/abs/2412.13678}, 
}

@techreport{chatterji2025,
  author      = {Chatterji, Aaron and Cunningham, Thomas and Deming, David J. and Hitzig, Zo{\"e} and Ong, Christopher and Shan, Carl Yan and Wadman, Kevin},
  title       = {How People Use {ChatGPT}},
  year        = {2025},
  institution = {National Bureau of Economic Research},
  type        = {NBER Working Paper},
  number      = {34255},
  doi         = {10.3386/w34255}
}

@article{schober1997,
  author  = {Schober, Michael F. and Conrad, Frederick G.},
  title   = {Does Conversational Interviewing Reduce Survey Measurement Error?},
  year    = {1997},
  journal = {Public Opinion Quarterly},
  volume  = {61},
  number  = {4},
  pages   = {576--602},
  doi     = {10.1086/297818}
}

@misc{geiecke2024,
  author = {Geiecke, Friedrich and Jaravel, Xavier},
  title = {Conversations at Scale: Robust {AI}-led Interviews},
  year = {2024},
  howpublished = {SSRN Working Paper 4974382; CEPR Discussion Paper 19705},
  doi = {10.2139/ssrn.4974382},
  url = {https://papers.ssrn.com/sol3/papers.cfm?abstract_id=4974382},
}

@inproceedings{wuttke2024,
  author    = {Wuttke, Alexander and A{\ss}enmacher, Matthias and Klamm, Christopher and Lang, Max M. and W{\"u}rschinger, Quirin and Kreuter, Frauke},
  title     = {{AI} Conversational Interviewing: Transforming Surveys with {LLMs} as Adaptive Interviewers},
  booktitle = {Proceedings of the 9th Joint {SIGHUM} Workshop on Computational Linguistics for Cultural Heritage, Social Sciences, Humanities and Literature ({LaTeCH-CLfL} 2025)},
  pages     = {179--204},
  year      = {2025},
  doi       = {10.18653/v1/2025.latechclfl-1.17},
  eprint    = {2410.01824},
  archivePrefix = {arXiv},
  primaryClass = {cs.CL}
}

@misc{park2024agents,
      title={{LLM} Agents Grounded in Self-Reports Enable General-Purpose Simulation of Individuals}, 
      author={Joon Sung Park and Carolyn Q. Zou and Jonne Kamphorst and Niles Egan and Aaron Shaw and Benjamin Mako Hill and Carrie Cai and Meredith Ringel Morris and Percy Liang and Robb Willer and Michael S. Bernstein},
      year={2026},
      eprint={2411.10109},
      archivePrefix={arXiv},
      primaryClass={cs.AI},
      url={https://arxiv.org/abs/2411.10109}, 
}

@misc{anthropic2025interviewer,
  author = {{Anthropic}},
  title = {Introducing {Anthropic Interviewer}: What 1,250 Professionals Told Us About Working with {AI}},
  year = {2025},
  howpublished = {Anthropic research report, 4 December 2025},
  url = {https://www.anthropic.com/research/anthropic-interviewer},
}

@misc{wong2025,
  title = {The {AI} Interviewer: Exploring the Use of Conversational
                  {AI}-Enabled Chatbots in Qualitative Data Collection},
  author = {Wong, Liang Ze and Juraimi, Siti Amelia and Tan, Yin Zhien and
                  Loh, Siyuan Brandon and Chong, Mary F.-F. and Bhattacharya, Prasanta
                  and Pink, Aimee E.},
  year = {2025},
  month = mar,
  howpublished = {SSRN Working Paper},
  url = {https://ssrn.com/abstract=5194078},
  doi = {10.2139/ssrn.5194078}
}

@book{fine1999fja,
  title     = {Functional Job Analysis: A Foundation for Human Resources Management},
  author    = {Fine, Sidney A. and Cronshaw, Steven F.},
  edition   = {1st},
  publisher = {Psychology Press},
  year      = {1999},
  doi       = {10.4324/9781410602497}
}

@misc{cuevas2024collectingqualitativedatascale,
      title={Collecting Qualitative Data at Scale with Large Language Models: A Case Study}, 
      author={Alejandro Cuevas and Jennifer V. Scurrell and Eva M. Brown and Jason Entenmann and Madeleine I. G. Daepp},
      year={2024},
      eprint={2309.10187},
      archivePrefix={arXiv},
      primaryClass={cs.HC},
      url={https://arxiv.org/abs/2309.10187}, 
}

@article{mandler1980recognizing,
  author  = {Mandler, George},
  title   = {Recognizing: The Judgment of Previous Occurrence},
  journal = {Psychological Review},
  volume  = {87},
  number  = {3},
  pages   = {252--271},
  year    = {1980},
  doi     = {10.1037/0033-295X.87.3.252}
}

@article{Suchman1995MakingWV,
  author  = {Suchman, Lucy},
  title   = {Making Work Visible},
  journal = {Communications of the ACM},
  year    = {1995},
  volume  = {38},
  number  = {9},
  pages   = {56--64},
  doi     = {10.1145/223248.223263}
}

@article{star1999layers,
  title   = {Layers of Silence, Arenas of Voice: The Ecology of Visible and Invisible Work},
  author  = {Star, Susan Leigh and Strauss, Anselm},
  journal = {Computer Supported Cooperative Work},
  volume  = {8},
  number  = {1--2},
  pages   = {9--30},
  year    = {1999},
  month   = feb,
  doi     = {10.1023/A:1008651105359}
}

@misc{talaei2025storysageconversationalautobiographywriting,
      title={{StorySage}: Conversational Autobiography Writing Powered by a {Multi-Agent} Framework}, 
      author={Shayan Talaei and Meijin Li and Kanu Grover and James Kent Hippler and Diyi Yang and Amin Saberi},
      year={2025},
      eprint={2506.14159},
      archivePrefix={arXiv},
      primaryClass={cs.HC},
      url={https://arxiv.org/abs/2506.14159}, 
}

@misc{liu2025mimitalkrevolutionizingqualitativeresearch,
      title={{MimiTalk}: Revolutionizing Qualitative Research with Dual-Agent {AI}}, 
      author={Fengming Liu and Shubin Yu},
      year={2025},
      eprint={2511.03731},
      archivePrefix={arXiv},
      primaryClass={cs.HC},
      url={https://arxiv.org/abs/2511.03731}, 
}

@inproceedings{ziems2025culturecartographymappinglandscape,
  author    = {Ziems, Caleb and Held, William and Yu, Jane and Goldberg, Amir and Grusky, David and Yang, Diyi},
  title     = {Culture Cartography: Mapping the Landscape of Cultural Knowledge},
  booktitle = {Proceedings of the 2025 Conference on Empirical Methods in Natural Language Processing ({EMNLP} 2025)},
  pages     = {1739--1757},
  year      = {2025},
  doi       = {10.18653/v1/2025.emnlp-main.91},
  eprint    = {2510.27672},
  archivePrefix = {arXiv},
  primaryClass = {cs.CL}
}

@inproceedings{dai2023llmloop,
  author = {Dai, Shih-Chieh and Xiong, Aiping and Ku, Lun-Wei},
  title = {{LLM}-in-the-loop: Leveraging Large Language Model for Thematic Analysis},
  year = {2023},
  booktitle = {Findings of the Association for Computational Linguistics: EMNLP 2023},
  pages = {9993--10001},
  doi = {10.18653/v1/2023.findings-emnlp.669},
}

@inproceedings{lam2024lloom,
  author = {Lam, Michelle S. and Teoh, Janice and Landay, James A. and Heer, Jeffrey and Bernstein, Michael S.},
  title = {Concept Induction: Analyzing Unstructured Text with High-Level Concepts Using {LLooM}},
  year = {2024},
  booktitle = {Proceedings of the 2024 CHI Conference on Human Factors in Computing Systems},
  pages = {Article 933},
  doi = {10.1145/3613904.3642830},
}

@inproceedings{pham2024topicgpt,
  author = {Pham, Chau Minh and Hoyle, Alexander and Sun, Simeng and Resnik, Philip and Iyyer, Mohit},
  title = {{TopicGPT}: A Prompt-based Topic Modeling Framework},
  year = {2024},
  booktitle = {Proceedings of the 2024 Conference of the North American Chapter of the Association for Computational Linguistics: Human Language Technologies (Volume 1: Long Papers)},
  pages = {2956--2984},
  doi = {10.18653/v1/2024.naacl-long.164},
}

@inproceedings{zhang2023clusterllm,
  author = {Zhang, Yuwei and Wang, Zihan and Shang, Jingbo},
  title = {{ClusterLLM}: Large Language Models as a Guide for Text Clustering},
  year = {2023},
  booktitle = {Proceedings of the 2023 Conference on Empirical Methods in Natural Language Processing},
  pages = {13903--13920},
  doi = {10.18653/v1/2023.emnlp-main.858},
}

@article{viswanathan2024fewshot,
  author = {Viswanathan, Vijay and Gashteovski, Kiril and Lawrence, Carolin and Wu, Tongshuang and Neubig, Graham},
  title = {Large Language Models Enable Few-Shot Clustering},
  year = {2024},
  journal = {Transactions of the Association for Computational Linguistics},
  volume = {12},
  pages = {321--333},
  doi = {10.1162/tacl_a_00648},
}

@misc{meisenbacher2025extractingonetfeaturesnlx,
      title={Extracting {O*NET} Features from the {NLx} Corpus to Build Public Use Aggregate Labor Market Data}, 
      author={Stephen Meisenbacher and Svetlozar Nestorov and Peter Norlander},
      year={2025},
      eprint={2510.01470},
      archivePrefix={arXiv},
      primaryClass={cs.CY},
      url={https://arxiv.org/abs/2510.01470}, 
}

@techreport{apdot1993newdot,
  author      = {{Advisory Panel for the Dictionary of Occupational Titles}},
  title       = {The New {DOT}: A Database of Occupational Titles for the Twenty-First Century},
  type        = {Final Report},
  institution = {U.S. Department of Labor, Employment and Training Administration, United States Employment Service},
  address     = {Washington, DC},
  year        = {1993},
  month       = may,
  url         = {https://www.onetcenter.org/dl_files/omb2002/AppendixC.pdf},
  note        = {Reproduced as Appendix C of the O*NET Data Collection Program OMB clearance package (2002)}
}

@techreport{fine1971introduction,
  author      = {Fine, Sidney A. and Wiley, Wretha W.},
  title       = {An Introduction to Functional Job Analysis: A Scaling of Selected Tasks from the Social Welfare Field},
  institution = {W. E. Upjohn Institute for Employment Research},
  year        = {1971},
  number      = {Methods for Manpower Analysis No. 4},
  address     = {Kalamazoo, MI},
  type        = {Monograph}
}

@misc{zhou2022comprehensivesurveydeepclustering,
      title={A Comprehensive Survey on Deep Clustering: Taxonomy, Challenges, and Future Directions}, 
      author={Sheng Zhou and Hongjia Xu and Zhuonan Zheng and Jiawei Chen and Zhao li and Jiajun Bu and Jia Wu and Xin Wang and Wenwu Zhu and Martin Ester},
      year={2022},
      eprint={2206.07579},
      archivePrefix={arXiv},
      primaryClass={cs.LG},
      url={https://arxiv.org/abs/2206.07579}, 
}

@inproceedings{Steck_2024,
  author    = {Steck, Harald and Ekanadham, Chaitanya and Kallus, Nathan},
  title     = {Is Cosine-Similarity of Embeddings Really About Similarity?},
  booktitle = {Companion Proceedings of the {ACM} Web Conference 2024 ({WWW} '24)},
  publisher = {ACM},
  pages     = {887--890},
  year      = {2024},
  month     = may,
  doi       = {10.1145/3589335.3651526}
}

@article{autor2013putting,
  author  = {Autor, David H. and Handel, Michael J.},
  title   = {Putting Tasks to the Test: Human Capital, Job Tasks, and Wages},
  journal = {Journal of Labor Economics},
  year    = {2013},
  volume  = {31},
  number  = {S1},
  pages   = {S59--S96},
  doi     = {10.1086/669332}
}

@article{morgeson1997social,
  author  = {Morgeson, Frederick P. and Campion, Michael A.},
  title   = {Social and Cognitive Sources of Potential Inaccuracy in Job Analysis},
  journal = {Journal of Applied Psychology},
  year    = {1997},
  volume  = {82},
  number  = {5},
  pages   = {627--655},
  doi     = {10.1037/0021-9010.82.5.627}
}

@misc{tomei2026rl,
      title={What Jobs Can {AI} Learn? Measuring Exposure by Reinforcement Learning}, 
      author={Philip Moreira Tomei and Bouke Klein Teeselink},
      year={2026},
      eprint={2605.02598},
      archivePrefix={arXiv},
      primaryClass={econ.GN},
      url={https://arxiv.org/abs/2605.02598}, 
}

@misc{appel2026economicprimitives,
  author       = {Appel, Ruth and Massenkoff, Maxim and McCrory, Peter and McCain, Miles and Heller, Ryan and Neylon, Tyler and Tamkin, Alex},
  title        = {Anthropic {E}conomic {I}ndex Report: Economic Primitives},
  year         = {2026},
  month        = jan,
  howpublished = {Anthropic research report},
  url          = {https://www.anthropic.com/research/anthropic-economic-index-january-2026-report}
}

@misc{onet_omb_clearance,
  author       = {{National Center for O*NET Development}},
  title        = {{O*NET} Resource Center},
  howpublished = {\url{https://www.onetcenter.org/}},
  year         = {2026},
  note         = {Accessed October 22, 2026}
}

@misc{mertens2026crashing,
      title={Crashing Waves vs. Rising Tides: Findings on {AI} Automation from Thousands of Worker Evaluations of Labor Market Tasks}, 
      author={Matthias Mertens and Adam Kuzee and Brittany S. Harris and Harry Lyu and Wensu Li and Jonathan Rosenfeld and Meiri Anto and Martin Fleming and Neil Thompson},
      year={2026},
      eprint={2604.01363},
      archivePrefix={arXiv},
      primaryClass={cs.AI},
      url={https://arxiv.org/abs/2604.01363}, 
}

@techreport{demirer2026chaining,
  author      = {Demirer, Mert and Horton, John J. and Immorlica, Nicole and Lucier, Brendan and Shahidi, Peyman},
  title       = {Chaining Tasks, Redefining Work: A Theory of {AI} Automation},
  institution = {National Bureau of Economic Research},
  type        = {NBER Working Paper},
  number      = {34859},
  year        = {2026},
  month       = feb,
  doi         = {10.3386/w34859}
}

@article{gilbreth1921process,
  author  = {Gilbreth, Frank B. and Gilbreth, Lillian M.},
  title   = {Process Charts: First Steps in Finding the One Best Way to Do Work},
  journal = {Transactions of the American Society of Mechanical Engineers},
  volume  = {43},
  pages   = {1029--1043},
  year    = {1921},
  doi     = {10.1115/1.4058133},
  note    = {Paper No.~1818, presented at the ASME Annual Meeting, December 1921}
}

@article{hammer1990reengineering,
  author  = {Hammer, Michael},
  title   = {Reengineering Work: Don't Automate, Obliterate},
  journal = {Harvard Business Review},
  volume  = {68},
  number  = {4},
  pages   = {104--112},
  year    = {1990}
}

@article{malone1994interdisciplinary,
  author  = {Malone, Thomas W. and Crowston, Kevin},
  title   = {The Interdisciplinary Study of Coordination},
  journal = {ACM Computing Surveys},
  volume  = {26},
  number  = {1},
  pages   = {87--119},
  year    = {1994},
  doi     = {10.1145/174666.174668}
}

@misc{redivis_sample,
  doi = {10.71778/V2DW-7A53},
  url = {https://redivis.com},
  author = {Redivis},
  language = {en},
  title = {Redivis},
  publisher = {Redivis},
  year = {2025}
}

\clearpage
\appendix
\section{Details on the \interviewer}\label{app:prompts-system}

This appendix documents the details of discovery and aggregation (\Cref{sec:system}) and the prompts of the language-model calls they make: the interview application, the processing of verified per-worker lists, and the aggregation into an occupation-level inventory. Prompts not printed here are in the code release (see \enquote{Additional Prompts} after \Cref{app:system-release}). \Cref{app:human-eval} reports the human evaluation of the judges marked with \heval.

We show an activity diagram for the discovery phase in \Cref{fig:uml-interview}. It follows one worker from intake to the processed task list. Rounded boxes are actions, blue boxes are actions of the worker, diamonds are decisions and merges, bars are forks and joins, and the filled and ringed circles are the initial and final nodes. Edges carry only the outcomes of decisions. A prompt is named by its key in typewriter type (for example \texttt{new-tasks}), which links to the prompt text below: in a decision when the reply only routes the flow, in an action when the call produces or changes content. Actions marked \enquote{no LLM} are deterministic. The diagram shows every language-model call and the decisions that route between calls. Fallbacks that would crowd it are stated in the paragraph that follows. \heval marks prompts whose output is subject to human evaluation (\Cref{app:human-eval}).

\umlpagefigure{\adjustbox{valign=t}{
\definecolor{plantucolor0000}{RGB}{34,34,34}
\definecolor{plantucolor0001}{RGB}{220,233,245}
\definecolor{plantucolor0002}{RGB}{51,51,51}
\definecolor{plantucolor0003}{RGB}{0,0,0}
\definecolor{plantucolor0004}{RGB}{255,255,255}
\definecolor{plantucolor0005}{RGB}{244,244,244}
\definecolor{plantucolor0006}{RGB}{241,241,241}
\definecolor{plantucolor0007}{RGB}{24,24,24}
\begin{tikzpicture}[yscale=-1
,pstyle0/.style={color=plantucolor0000,fill=plantucolor0000,line width=1.0pt}
,pstyle1/.style={color=plantucolor0002,fill=plantucolor0001,line width=0.5pt}
,pstyle2/.style={color=plantucolor0002,fill=white,line width=0.5pt}
,pstyle6/.style={color=plantucolor0002,line width=1.0pt}
,pstyle7/.style={color=plantucolor0002,fill=plantucolor0002,line width=1.0pt}
]
\draw[pstyle0] (111.795pt,20pt) ellipse (10pt and 10pt);
\draw[pstyle1] (30.46pt,70pt) arc (180:270:20pt) -- (50.46pt,50pt) -- (173.13pt,50pt) arc (270:360:20pt) -- (193.13pt,70pt) -- (193.13pt,70pt) arc (0:90:20pt) -- (173.13pt,90pt) -- (50.46pt,90pt) arc (90:180:20pt) -- (30.46pt,70pt) -- cycle;
\node at (40.46pt,61.53pt)[below right,color=black,inner sep=0]{Worker states job title and main};
\node at (40.46pt,71.25pt)[below right,color=black,inner sep=0]{responsibilities (Fig.~\ref{fig:discovery-ui-1})};
\draw[pstyle1] (41.56pt,178pt) arc (180:270:20pt) -- (61.56pt,158pt) -- (162.03pt,158pt) arc (270:360:20pt) -- (182.03pt,178pt) -- (182.03pt,178pt) arc (0:90:20pt) -- (162.03pt,198pt) -- (61.56pt,198pt) arc (90:180:20pt) -- (41.56pt,178pt) -- cycle;
\node at (51.56pt,169.475pt)[below right,color=black,inner sep=0]{Worker answers a follow-up};
\node at (51.56pt,179.25pt)[below right,color=black,inner sep=0]{question (Fig.~\ref{fig:discovery-ui-2})};
\draw[pstyle2] (35.83pt,110pt) -- (187.76pt,110pt) -- (199.76pt,122pt) -- (187.76pt,134pt) -- (35.83pt,134pt) -- (23.83pt,122pt) -- (35.83pt,110pt) -- cycle;
\node at (115.795pt,136.76pt)[below right,color=black,inner sep=0]{no};
\node at (35.83pt,112pt)[below right,color=black,inner sep=0]{140+ characters, or~};
\node at (124.57pt,112pt)[below right,color=black,inner sep=0]{\hyperref[prompt:screener-probe]{\textcolor{blue!55!black}{\vphantom{Ag}\fontsize{8.5}{10}\selectfont\ttfamily screener-probe}}};
\node at (35.83pt,123.475pt)[below right,color=black,inner sep=0]{judges the answer sufficient?};
\node at (199.76pt,114.76pt)[below right,color=black,inner sep=0]{yes};
\draw[pstyle2] (111.795pt,218pt) -- (123.795pt,230pt) -- (111.795pt,242pt) -- (99.795pt,230pt) -- (111.795pt,218pt) -- cycle;
\draw[color=plantucolor0002,fill=plantucolor0005,line width=0.5pt] (11pt,331pt) arc (180:270:25pt) -- (36pt,306pt) -- (187.59pt,306pt) arc (270:360:25pt) -- (212.59pt,331pt) -- (212.59pt,341pt) arc (0:90:25pt) -- (187.59pt,366pt) -- (36pt,366pt) arc (90:180:25pt) -- (11pt,341pt) -- cycle;
\node at (21pt,317.475pt)[below right,color=black,inner sep=0]{Rank the top 5 occupations of the full};
\node at (21pt,326pt)[below right,color=black,inner sep=0]{O*NET-SOC list with~};
\node at (122.03pt,326.56pt)[below right,color=black,inner sep=0]{\hyperref[prompt:occupation-match]{\textcolor{blue!55!black}{\vphantom{Ag}\fontsize{8.5}{10}\selectfont\ttfamily occupation-match}}};
\node at (199.81pt,332.44pt)[below right,color=black,inner sep=0]{,};
\node at (21pt,337.53pt)[below right,color=black,inner sep=0]{resolve the codes, drop rejected ones,};
\node at (21pt,347.53pt)[below right,color=black,inner sep=0]{widen with related occupations};
\draw[pstyle1] (11.06pt,423.5pt) arc (180:270:25pt) -- (36.06pt,398.5pt) -- (187.53pt,398.5pt) arc (270:360:25pt) -- (212.53pt,423.5pt) -- (212.53pt,423.5pt) arc (0:90:25pt) -- (187.53pt,448.5pt) -- (36.06pt,448.5pt) arc (90:180:25pt) -- (11.06pt,423.5pt) -- cycle;
\node at (21.06pt,409.975pt)[below right,color=black,inner sep=0]{Worker selects an occupation from the};
\node at (21.06pt,420.03pt)[below right,color=black,inner sep=0]{shortlist or the taxonomy search, or};
\node at (21.06pt,429.75pt)[below right,color=black,inner sep=0]{rejects the shortlist with a hint (Fig.~\ref{fig:discovery-ui-2})};
\draw[pstyle2] (111.795pt,262pt) -- (123.795pt,274pt) -- (111.795pt,286pt) -- (99.795pt,274pt) -- (111.795pt,262pt) -- cycle;
\draw[pstyle2] (72.825pt,468.5pt) -- (150.765pt,468.5pt) -- (162.765pt,480.5pt) -- (150.765pt,492.5pt) -- (72.825pt,492.5pt) -- (60.825pt,480.5pt) -- (72.825pt,468.5pt) -- cycle;
\node at (115.795pt,495.26pt)[below right,color=black,inner sep=0]{no};
\node at (72.825pt,476.975pt)[below right,color=black,inner sep=0]{shortlist rejected?};
\node at (162.765pt,473.26pt)[below right,color=black,inner sep=0]{yes};
\draw[pstyle2] (64.915pt,521.24pt) -- (158.675pt,521.24pt) -- (170.675pt,533.24pt) -- (158.675pt,545.24pt) -- (64.915pt,545.24pt) -- (52.915pt,533.24pt) -- (64.915pt,521.24pt) -- cycle;
\node at (115.795pt,548pt)[below right,color=black,inner sep=0]{yes};
\node at (64.915pt,524.77pt)[below right,color=black,inner sep=0]{code in the screener's};
\node at (64.915pt,534.715pt)[below right,color=black,inner sep=0]{target set?};
\node at (170.675pt,526pt)[below right,color=black,inner sep=0]{no};
\draw[color=plantucolor0000,line width=1.0pt] (203.675pt,533.24pt) ellipse (11pt and 11pt);
\draw[pstyle0] (203.675pt,533.24pt) ellipse (6pt and 6pt);
\draw[color=plantucolor0007,fill=plantucolor0006,line width=0.5pt] (111.795pt,583.98pt) ellipse (10pt and 10pt);
\node at (111.795pt,583.98pt)[]{\textbf{\Large A}};
\draw[pstyle6] (111.795pt,30pt) -- (111.795pt,50pt);
\draw[pstyle7] (107.795pt,40pt) -- (111.795pt,50pt) -- (115.795pt,40pt) -- (111.795pt,44pt) -- cycle;
\draw[pstyle6] (111.795pt,134pt) -- (111.795pt,158pt);
\draw[pstyle7] (107.795pt,148pt) -- (111.795pt,158pt) -- (115.795pt,148pt) -- (111.795pt,152pt) -- cycle;
\draw[pstyle6] (199.76pt,122pt) -- (211.76pt,122pt);
\draw[pstyle7] (207.76pt,168pt) -- (211.76pt,178pt) -- (215.76pt,168pt) -- (211.76pt,172pt) -- cycle;
\draw[pstyle6] (211.76pt,122pt) -- (211.76pt,230pt);
\draw[pstyle6] (211.76pt,230pt) -- (123.795pt,230pt);
\draw[pstyle7] (133.795pt,226pt) -- (123.795pt,230pt) -- (133.795pt,234pt) -- (129.795pt,230pt) -- cycle;
\draw[pstyle6] (111.795pt,198pt) -- (111.795pt,218pt);
\draw[pstyle7] (107.795pt,208pt) -- (111.795pt,218pt) -- (115.795pt,208pt) -- (111.795pt,212pt) -- cycle;
\draw[pstyle6] (111.795pt,90pt) -- (111.795pt,110pt);
\draw[pstyle7] (107.795pt,100pt) -- (111.795pt,110pt) -- (115.795pt,100pt) -- (111.795pt,104pt) -- cycle;
\draw[pstyle6] (111.795pt,366pt) -- (111.795pt,398.5pt);
\draw[pstyle7] (107.795pt,388.5pt) -- (111.795pt,398.5pt) -- (115.795pt,388.5pt) -- (111.795pt,392.5pt) -- cycle;
\draw[pstyle6] (111.795pt,286pt) -- (111.795pt,306pt);
\draw[pstyle7] (107.795pt,296pt) -- (111.795pt,306pt) -- (115.795pt,296pt) -- (111.795pt,300pt) -- cycle;
\draw[pstyle6] (162.765pt,480.5pt) -- (224.59pt,480.5pt);
\draw[pstyle7] (220.59pt,386pt) -- (224.59pt,376pt) -- (228.59pt,386pt) -- (224.59pt,382pt) -- cycle;
\draw[pstyle6] (224.59pt,274pt) -- (224.59pt,480.5pt);
\draw[pstyle6] (224.59pt,274pt) -- (123.795pt,274pt);
\draw[pstyle7] (133.795pt,270pt) -- (123.795pt,274pt) -- (133.795pt,278pt) -- (129.795pt,274pt) -- cycle;
\draw[pstyle6] (111.795pt,448.5pt) -- (111.795pt,468.5pt);
\draw[pstyle7] (107.795pt,458.5pt) -- (111.795pt,468.5pt) -- (115.795pt,458.5pt) -- (111.795pt,462.5pt) -- cycle;
\draw[pstyle6] (111.795pt,242pt) -- (111.795pt,262pt);
\draw[pstyle7] (107.795pt,252pt) -- (111.795pt,262pt) -- (115.795pt,252pt) -- (111.795pt,256pt) -- cycle;
\draw[pstyle6] (111.795pt,545.24pt) -- (111.795pt,573.98pt);
\draw[pstyle7] (107.795pt,563.98pt) -- (111.795pt,573.98pt) -- (115.795pt,563.98pt) -- (111.795pt,567.98pt) -- cycle;
\draw[pstyle6] (170.675pt,533.24pt) -- (192.675pt,533.24pt);
\draw[pstyle7] (182.675pt,529.24pt) -- (192.675pt,533.24pt) -- (182.675pt,537.24pt) -- (186.675pt,533.24pt) -- cycle;
\draw[pstyle6] (111.795pt,492.5pt) -- (111.795pt,521.24pt);
\draw[pstyle7] (107.795pt,511.24pt) -- (111.795pt,521.24pt) -- (115.795pt,511.24pt) -- (111.795pt,515.24pt) -- cycle;
\end{tikzpicture}
}\hspace{14pt}\adjustbox{valign=t}{\input{figs/uml/interview-2.tex}}\hspace{14pt}\adjustbox{valign=t}{
\definecolor{plantucolor0000}{RGB}{241,241,241}
\definecolor{plantucolor0001}{RGB}{24,24,24}
\definecolor{plantucolor0002}{RGB}{0,0,0}
\definecolor{plantucolor0003}{RGB}{244,244,244}
\definecolor{plantucolor0004}{RGB}{51,51,51}
\definecolor{plantucolor0005}{RGB}{255,255,255}
\definecolor{plantucolor0006}{RGB}{34,34,34}
\definecolor{plantucolor0007}{RGB}{220,233,245}
\begin{tikzpicture}[yscale=-1
,pstyle1/.style={color=plantucolor0004,fill=plantucolor0003,line width=0.5pt}
,pstyle2/.style={color=plantucolor0004,fill=white,line width=0.5pt}
,pstyle3/.style={color=plantucolor0006,line width=1.0pt}
,pstyle4/.style={color=plantucolor0006,fill=plantucolor0006,line width=1.0pt}
,pstyle5/.style={color=plantucolor0004,fill=plantucolor0007,line width=0.5pt}
,pstyle6/.style={color=plantucolor0004,line width=1.0pt}
,pstyle7/.style={color=plantucolor0004,fill=plantucolor0004,line width=1.0pt}
]
\draw[color=plantucolor0001,fill=plantucolor0000,line width=0.5pt] (123.56pt,20pt) ellipse (10pt and 10pt);
\node at (123.56pt,20pt)[]{\textbf{\Large B}};
\draw[pstyle1] (16.36pt,75pt) arc (180:270:25pt) -- (41.36pt,50pt) -- (205.76pt,50pt) arc (270:360:25pt) -- (230.76pt,75pt) -- (230.76pt,85pt) arc (0:90:25pt) -- (205.76pt,110pt) -- (41.36pt,110pt) arc (90:180:25pt) -- (16.36pt,85pt) -- cycle;
\node at (26.36pt,61.53pt)[below right,color=black,inner sep=0]{Extract the tasks the worker named with};
\node at (26.36pt,70pt)[below right,color=black,inner sep=0]{\hyperref[prompt:task-extract]{\textcolor{blue!55!black}{\vphantom{Ag}\fontsize{8.5}{10}\selectfont\ttfamily task-extract}}};
\node at (78.66pt,70pt)[below right,color=black,inner sep=0]{, consolidate them into at most};
\node at (26.36pt,80pt)[below right,color=black,inner sep=0]{30 statements with~};
\node at (112.84pt,80pt)[below right,color=black,inner sep=0]{\hyperref[prompt:task-consolidate]{\textcolor{blue!55!black}{\vphantom{Ag}\fontsize{8.5}{10}\selectfont\ttfamily task-consolidate}}};
\node at (182.67pt,79.89pt)[below right,color=black,inner sep=0]{, infer at};
\node at (26.36pt,90pt)[below right,color=black,inner sep=0]{most 10 implied tasks with~};
\node at (147.9pt,89.89pt)[below right,color=black,inner sep=0]{\hyperref[prompt:task-gapfill]{\textcolor{blue!55!black}{\vphantom{Ag}\fontsize{8.5}{10}\selectfont\ttfamily task-gapfill}}};
\draw[pstyle2] (79.91pt,130pt) -- (167.21pt,130pt) -- (179.21pt,142pt) -- (167.21pt,154pt) -- (79.91pt,154pt) -- (67.91pt,142pt) -- (79.91pt,130pt) -- cycle;
\node at (127.56pt,156.76pt)[below right,color=black,inner sep=0]{yes};
\node at (79.91pt,138.475pt)[below right,color=black,inner sep=0]{any task generated?};
\node at (179.21pt,134.76pt)[below right,color=black,inner sep=0]{no};
\draw[pstyle3] (212.21pt,142pt) ellipse (11pt and 11pt);
\draw[pstyle4] (212.21pt,142pt) ellipse (6pt and 6pt);
\draw[pstyle5] (30.88pt,246.74pt) arc (180:270:20pt) -- (50.88pt,226.74pt) -- (196.24pt,226.74pt) arc (270:360:20pt) -- (216.24pt,246.74pt) -- (216.24pt,246.74pt) arc (0:90:20pt) -- (196.24pt,266.74pt) -- (50.88pt,266.74pt) arc (90:180:20pt) -- (30.88pt,246.74pt) -- cycle;
\node at (40.88pt,238.215pt)[below right,color=black,inner sep=0]{Worker confirms, rewords, or removes};
\node at (40.88pt,247.99pt)[below right,color=black,inner sep=0]{the next task card (\Cref{fig:validation-ui-3})};
\draw[pstyle2] (88.67pt,286.74pt) -- (158.45pt,286.74pt) -- (170.45pt,298.74pt) -- (158.45pt,310.74pt) -- (88.67pt,310.74pt) -- (76.67pt,298.74pt) -- (88.67pt,286.74pt) -- cycle;
\node at (127.56pt,313.5pt)[below right,color=black,inner sep=0]{no};
\node at (88.67pt,290.27pt)[below right,color=black,inner sep=0]{attention-check};
\node at (88.67pt,300.215pt)[below right,color=black,inner sep=0]{card confirmed?};
\node at (170.45pt,291.5pt)[below right,color=black,inner sep=0]{yes};
\draw[pstyle3] (205.83pt,298.74pt) ellipse (11pt and 11pt);
\draw[pstyle4] (205.83pt,298.74pt) ellipse (6pt and 6pt);
\draw[pstyle2] (123.56pt,182.74pt) -- (135.56pt,194.74pt) -- (123.56pt,206.74pt) -- (111.56pt,194.74pt) -- (123.56pt,182.74pt) -- cycle;
\draw[pstyle2] (54.425pt,339.48pt) -- (192.695pt,339.48pt) -- (204.695pt,351.48pt) -- (192.695pt,363.48pt) -- (54.425pt,363.48pt) -- (42.425pt,351.48pt) -- (54.425pt,339.48pt) -- cycle;
\node at (127.56pt,366.24pt)[below right,color=black,inner sep=0]{no};
\node at (54.425pt,343.01pt)[below right,color=black,inner sep=0]{more cards, and worker has not};
\node at (54.425pt,352.73pt)[below right,color=black,inner sep=0]{finished early (from card 15)?};
\node at (204.695pt,344.24pt)[below right,color=black,inner sep=0]{yes};
\draw[pstyle5] (45.755pt,412.22pt) arc (180:270:20pt) -- (65.755pt,392.22pt) -- (181.365pt,392.22pt) arc (270:360:20pt) -- (201.365pt,412.22pt) -- (201.365pt,412.22pt) arc (0:90:20pt) -- (181.365pt,432.22pt) -- (65.755pt,432.22pt) arc (90:180:20pt) -- (45.755pt,412.22pt) -- cycle;
\node at (55.755pt,403.75pt)[below right,color=black,inner sep=0]{Worker adds missing tasks and};
\node at (55.755pt,413.47pt)[below right,color=black,inner sep=0]{submits the list (\Cref{fig:discovery-ui-3}))};
\draw[pstyle1] (28.47pt,569.22pt) arc (180:270:25pt) -- (53.47pt,544.22pt) -- (193.65pt,544.22pt) arc (270:360:25pt) -- (218.65pt,569.22pt) -- (218.65pt,569.22pt) arc (0:90:25pt) -- (193.65pt,594.22pt) -- (53.47pt,594.22pt) arc (90:180:25pt) -- (28.47pt,569.22pt) -- cycle;
\node at (38.47pt,554.22pt)[below right,color=black,inner sep=0]{Split into task lines with~};
\node at (149.7pt,554.33pt)[below right,color=black,inner sep=0]{\hyperref[prompt:split]{\textcolor{blue!55!black}{\vphantom{Ag}\fontsize{8.5}{10}\selectfont\ttfamily split}}};
\node at (168.65pt,560.21pt)[below right,color=black,inner sep=0]{,};
\node at (38.47pt,565.695pt)[below right,color=black,inner sep=0]{undo if all pieces share one lead verb,};
\node at (38.47pt,575.695pt)[below right,color=black,inner sep=0]{coalesce same-verb pieces of a sentence};
\draw[pstyle2] (49.31pt,496.22pt) -- (197.81pt,496.22pt) -- (209.81pt,508.22pt) -- (197.81pt,520.22pt) -- (49.31pt,520.22pt) -- (37.31pt,508.22pt) -- (49.31pt,496.22pt) -- cycle;
\node at (127.56pt,522.98pt)[below right,color=black,inner sep=0]{yes};
\node at (49.31pt,499.75pt)[below right,color=black,inner sep=0]{next entry is worker-written, with};
\node at (49.31pt,509.695pt)[below right,color=black,inner sep=0]{2+ sentences or over 30 words?};
\node at (209.81pt,500.98pt)[below right,color=black,inner sep=0]{no};
\draw[pstyle2] (123.56pt,614.22pt) -- (135.56pt,626.22pt) -- (123.56pt,638.22pt) -- (111.56pt,626.22pt) -- (123.56pt,614.22pt) -- cycle;
\draw[pstyle2] (123.56pt,452.22pt) -- (135.56pt,464.22pt) -- (123.56pt,476.22pt) -- (111.56pt,464.22pt) -- (123.56pt,452.22pt) -- cycle;
\draw[pstyle2] (94.345pt,658.22pt) -- (152.775pt,658.22pt) -- (164.775pt,670.22pt) -- (152.775pt,682.22pt) -- (94.345pt,682.22pt) -- (82.345pt,670.22pt) -- (94.345pt,658.22pt) -- cycle;
\node at (127.56pt,684.98pt)[below right,color=black,inner sep=0]{no};
\node at (94.345pt,666.695pt)[below right,color=black,inner sep=0]{more entries?};
\node at (164.775pt,662.98pt)[below right,color=black,inner sep=0]{yes};
\draw[pstyle2] (59.06pt,754.96pt) -- (188.06pt,754.96pt) -- (200.06pt,766.96pt) -- (188.06pt,778.96pt) -- (59.06pt,778.96pt) -- (47.06pt,766.96pt) -- (59.06pt,754.96pt) -- cycle;
\node at (59.06pt,761.96pt)[below right,color=black,inner sep=0]{\hyperref[prompt:filter]{\textcolor{blue!55!black}{\vphantom{Ag}\fontsize{8.5}{10}\selectfont\ttfamily filter}}};
\node at (79.65pt,762.07pt)[below right,color=black,inner sep=0]{~verdict on the next task};
\draw[pstyle1] (11pt,830.64pt) arc (180:270:15pt) -- (26pt,815.64pt) -- (38.12pt,815.64pt) arc (270:360:15pt) -- (53.12pt,830.64pt) -- (53.12pt,830.64pt) arc (0:90:15pt) -- (38.12pt,845.64pt) -- (26pt,845.64pt) arc (90:180:15pt) -- (11pt,830.64pt) -- cycle;
\node at (21pt,827.225pt)[below right,color=black,inner sep=0]{Drop};
\draw[pstyle1] (95.405pt,835.64pt) arc (180:270:20pt) -- (115.405pt,815.64pt) -- (128.505pt,815.64pt) arc (270:360:20pt) -- (148.505pt,835.64pt) -- (148.505pt,835.64pt) arc (0:90:20pt) -- (128.505pt,855.64pt) -- (115.405pt,855.64pt) arc (90:180:20pt) -- (95.405pt,835.64pt) -- cycle;
\node at (105.405pt,827.17pt)[below right,color=black,inner sep=0]{Use the};
\node at (105.405pt,837.355pt)[below right,color=black,inner sep=0]{rewrite};
\draw[pstyle2] (123.56pt,895.64pt) -- (123.56pt,895.64pt) -- (135.56pt,907.64pt) -- (123.56pt,919.64pt) -- (123.56pt,919.64pt) -- (111.56pt,907.64pt) -- (123.56pt,895.64pt) -- cycle;
\draw[pstyle2] (123.56pt,710.96pt) -- (135.56pt,722.96pt) -- (123.56pt,734.96pt) -- (111.56pt,722.96pt) -- (123.56pt,710.96pt) -- cycle;
\draw[pstyle2] (97.665pt,939.64pt) -- (149.455pt,939.64pt) -- (161.455pt,951.64pt) -- (149.455pt,963.64pt) -- (97.665pt,963.64pt) -- (85.665pt,951.64pt) -- (97.665pt,939.64pt) -- cycle;
\node at (127.56pt,966.4pt)[below right,color=black,inner sep=0]{no};
\node at (97.665pt,948.115pt)[below right,color=black,inner sep=0]{more tasks?};
\node at (161.455pt,944.4pt)[below right,color=black,inner sep=0]{yes};
\draw[pstyle1] (18.81pt,1017.38pt) arc (180:270:25pt) -- (43.81pt,992.38pt) -- (203.31pt,992.38pt) arc (270:360:25pt) -- (228.31pt,1017.38pt) -- (228.31pt,1017.93pt) arc (0:90:25pt) -- (203.31pt,1042.93pt) -- (43.81pt,1042.93pt) arc (90:180:25pt) -- (18.81pt,1017.93pt) -- cycle;
\node at (28.81pt,1003.63pt)[below right,color=black,inner sep=0]{Rewrite into O*NET action-on-object form};
\node at (28.81pt,1012.93pt)[below right,color=black,inner sep=0]{with~};
\node at (51.59pt,1012.93pt)[below right,color=black,inner sep=0]{\hyperref[prompt:normalize]{\textcolor{blue!55!black}{\vphantom{Ag}\fontsize{8.5}{10}\selectfont\ttfamily normalize}}};
\node at (93.84pt,1012.93pt)[below right,color=black,inner sep=0]{, replace brand names with};
\node at (28.81pt,1022.93pt)[below right,color=black,inner sep=0]{\hyperref[prompt:brand]{\textcolor{blue!55!black}{\vphantom{Ag}\fontsize{8.5}{10}\selectfont\ttfamily brand}}};
\node at (54.41pt,1022.93pt)[below right,color=black,inner sep=0]{, remove exact duplicates};
\draw[pstyle1] (53.17pt,1062.93pt) -- (193.95pt,1062.93pt) -- (203.95pt,1082.93pt) -- (193.95pt,1102.93pt) -- (53.17pt,1102.93pt) -- cycle;
\node at (63.17pt,1074.405pt)[below right,color=black,inner sep=0]{Output: the worker's tasks,};
\node at (63.17pt,1084.405pt)[below right,color=black,inner sep=0]{a list of strings};
\draw[pstyle3] (123.56pt,1133.93pt) ellipse (11pt and 11pt);
\draw[pstyle4] (123.56pt,1133.93pt) ellipse (6pt and 6pt);
\draw[pstyle6] (123.56pt,30pt) -- (123.56pt,50pt);
\draw[pstyle7] (119.56pt,40pt) -- (123.56pt,50pt) -- (127.56pt,40pt) -- (123.56pt,44pt) -- cycle;
\draw[pstyle6] (123.56pt,154pt) -- (123.56pt,182.74pt);
\draw[pstyle7] (119.56pt,172.74pt) -- (123.56pt,182.74pt) -- (127.56pt,172.74pt) -- (123.56pt,176.74pt) -- cycle;
\draw[pstyle6] (179.21pt,142pt) -- (201.21pt,142pt);
\draw[pstyle7] (191.21pt,138pt) -- (201.21pt,142pt) -- (191.21pt,146pt) -- (195.21pt,142pt) -- cycle;
\draw[pstyle6] (123.56pt,110pt) -- (123.56pt,130pt);
\draw[pstyle7] (119.56pt,120pt) -- (123.56pt,130pt) -- (127.56pt,120pt) -- (123.56pt,124pt) -- cycle;
\draw[pstyle6] (123.56pt,310.74pt) -- (123.56pt,339.48pt);
\draw[pstyle7] (119.56pt,329.48pt) -- (123.56pt,339.48pt) -- (127.56pt,329.48pt) -- (123.56pt,333.48pt) -- cycle;
\draw[pstyle6] (170.45pt,298.74pt) -- (194.83pt,298.74pt);
\draw[pstyle7] (184.83pt,294.74pt) -- (194.83pt,298.74pt) -- (184.83pt,302.74pt) -- (188.83pt,298.74pt) -- cycle;
\draw[pstyle6] (123.56pt,266.74pt) -- (123.56pt,286.74pt);
\draw[pstyle7] (119.56pt,276.74pt) -- (123.56pt,286.74pt) -- (127.56pt,276.74pt) -- (123.56pt,280.74pt) -- cycle;
\draw[pstyle6] (123.56pt,206.74pt) -- (123.56pt,226.74pt);
\draw[pstyle7] (119.56pt,216.74pt) -- (123.56pt,226.74pt) -- (127.56pt,216.74pt) -- (123.56pt,220.74pt) -- cycle;
\draw[pstyle6] (204.695pt,351.48pt) -- (240.83pt,351.48pt);
\draw[pstyle7] (236.83pt,295.24pt) -- (240.83pt,285.24pt) -- (244.83pt,295.24pt) -- (240.83pt,291.24pt) -- cycle;
\draw[pstyle6] (240.83pt,194.74pt) -- (240.83pt,351.48pt);
\draw[pstyle6] (240.83pt,194.74pt) -- (135.56pt,194.74pt);
\draw[pstyle7] (145.56pt,190.74pt) -- (135.56pt,194.74pt) -- (145.56pt,198.74pt) -- (141.56pt,194.74pt) -- cycle;
\draw[pstyle6] (123.56pt,363.48pt) -- (123.56pt,392.22pt);
\draw[pstyle7] (119.56pt,382.22pt) -- (123.56pt,392.22pt) -- (127.56pt,382.22pt) -- (123.56pt,386.22pt) -- cycle;
\draw[pstyle6] (123.56pt,520.22pt) -- (123.56pt,544.22pt);
\draw[pstyle7] (119.56pt,534.22pt) -- (123.56pt,544.22pt) -- (127.56pt,534.22pt) -- (123.56pt,538.22pt) -- cycle;
\draw[pstyle6] (209.81pt,508.22pt) -- (228.65pt,508.22pt);
\draw[pstyle7] (224.65pt,559.22pt) -- (228.65pt,569.22pt) -- (232.65pt,559.22pt) -- (228.65pt,563.22pt) -- cycle;
\draw[pstyle6] (228.65pt,508.22pt) -- (228.65pt,626.22pt);
\draw[pstyle6] (228.65pt,626.22pt) -- (135.56pt,626.22pt);
\draw[pstyle7] (145.56pt,622.22pt) -- (135.56pt,626.22pt) -- (145.56pt,630.22pt) -- (141.56pt,626.22pt) -- cycle;
\draw[pstyle6] (123.56pt,594.22pt) -- (123.56pt,614.22pt);
\draw[pstyle7] (119.56pt,604.22pt) -- (123.56pt,614.22pt) -- (127.56pt,604.22pt) -- (123.56pt,608.22pt) -- cycle;
\draw[pstyle6] (123.56pt,476.22pt) -- (123.56pt,496.22pt);
\draw[pstyle7] (119.56pt,486.22pt) -- (123.56pt,496.22pt) -- (127.56pt,486.22pt) -- (123.56pt,490.22pt) -- cycle;
\draw[pstyle6] (164.775pt,670.22pt) -- (252.65pt,670.22pt);
\draw[pstyle7] (248.65pt,579.22pt) -- (252.65pt,569.22pt) -- (256.65pt,579.22pt) -- (252.65pt,575.22pt) -- cycle;
\draw[pstyle6] (252.65pt,464.22pt) -- (252.65pt,670.22pt);
\draw[pstyle6] (252.65pt,464.22pt) -- (135.56pt,464.22pt);
\draw[pstyle7] (145.56pt,460.22pt) -- (135.56pt,464.22pt) -- (145.56pt,468.22pt) -- (141.56pt,464.22pt) -- cycle;
\draw[pstyle6] (123.56pt,638.22pt) -- (123.56pt,658.22pt);
\draw[pstyle7] (119.56pt,648.22pt) -- (123.56pt,658.22pt) -- (127.56pt,648.22pt) -- (123.56pt,652.22pt) -- cycle;
\draw[pstyle6] (123.56pt,432.22pt) -- (123.56pt,452.22pt);
\draw[pstyle7] (119.56pt,442.22pt) -- (123.56pt,452.22pt) -- (127.56pt,442.22pt) -- (123.56pt,446.22pt) -- cycle;
\draw[pstyle6] (47.06pt,766.96pt) -- (32.06pt,766.96pt);
\draw[pstyle6] (32.06pt,766.96pt) -- (32.06pt,815.64pt);
\draw[pstyle7] (28.06pt,805.64pt) -- (32.06pt,815.64pt) -- (36.06pt,805.64pt) -- (32.06pt,809.64pt) -- cycle;
\node at (32.06pt,787.615pt)[below right,color=black,inner sep=0]{remove};
\draw[pstyle6] (200.06pt,766.96pt) -- (215.06pt,766.96pt);
\draw[pstyle6] (215.06pt,766.96pt) -- (215.06pt,907.64pt);
\draw[pstyle6] (215.06pt,907.64pt) -- (135.56pt,907.64pt);
\draw[pstyle7] (145.56pt,903.64pt) -- (135.56pt,907.64pt) -- (145.56pt,911.64pt) -- (141.56pt,907.64pt) -- cycle;
\node at (219.06pt,763.49pt)[below right,color=black,inner sep=0]{keep};
\draw[pstyle6] (123.56pt,778.96pt) -- (123.56pt,788.855pt);
\draw[pstyle6] (123.56pt,788.855pt) -- (121.955pt,788.855pt);
\draw[pstyle6] (121.955pt,788.855pt) -- (121.955pt,815.64pt);
\draw[pstyle7] (117.955pt,805.64pt) -- (121.955pt,815.64pt) -- (125.955pt,805.64pt) -- (121.955pt,809.64pt) -- cycle;
\node at (121.955pt,787.57pt)[below right,color=black,inner sep=0]{rewrite};
\draw[pstyle6] (32.06pt,845.64pt) -- (32.06pt,907.64pt);
\draw[pstyle6] (32.06pt,907.64pt) -- (111.56pt,907.64pt);
\draw[pstyle7] (101.56pt,903.64pt) -- (111.56pt,907.64pt) -- (101.56pt,911.64pt) -- (105.56pt,907.64pt) -- cycle;
\draw[pstyle6] (121.955pt,855.64pt) -- (121.955pt,880.64pt);
\draw[pstyle6] (121.955pt,880.64pt) -- (123.56pt,880.64pt);
\draw[pstyle6] (123.56pt,880.64pt) -- (123.56pt,895.64pt);
\draw[pstyle7] (119.56pt,885.64pt) -- (123.56pt,895.64pt) -- (127.56pt,885.64pt) -- (123.56pt,889.64pt) -- cycle;
\draw[pstyle6] (123.56pt,734.96pt) -- (123.56pt,754.96pt);
\draw[pstyle7] (119.56pt,744.96pt) -- (123.56pt,754.96pt) -- (127.56pt,744.96pt) -- (123.56pt,748.96pt) -- cycle;
\draw[pstyle6] (161.455pt,951.64pt) -- (246.5pt,951.64pt);
\draw[pstyle7] (242.5pt,875.64pt) -- (246.5pt,865.64pt) -- (250.5pt,875.64pt) -- (246.5pt,871.64pt) -- cycle;
\draw[pstyle6] (246.5pt,722.96pt) -- (246.5pt,951.64pt);
\draw[pstyle6] (246.5pt,722.96pt) -- (135.56pt,722.96pt);
\draw[pstyle7] (145.56pt,718.96pt) -- (135.56pt,722.96pt) -- (145.56pt,726.96pt) -- (141.56pt,722.96pt) -- cycle;
\draw[pstyle6] (123.56pt,919.64pt) -- (123.56pt,939.64pt);
\draw[pstyle7] (119.56pt,929.64pt) -- (123.56pt,939.64pt) -- (127.56pt,929.64pt) -- (123.56pt,933.64pt) -- cycle;
\draw[pstyle6] (123.56pt,682.22pt) -- (123.56pt,710.96pt);
\draw[pstyle7] (119.56pt,700.96pt) -- (123.56pt,710.96pt) -- (127.56pt,700.96pt) -- (123.56pt,704.96pt) -- cycle;
\draw[pstyle6] (123.56pt,963.64pt) -- (123.56pt,992.38pt);
\draw[pstyle7] (119.56pt,982.38pt) -- (123.56pt,992.38pt) -- (127.56pt,982.38pt) -- (123.56pt,986.38pt) -- cycle;
\draw[pstyle6] (123.56pt,1042.93pt) -- (123.56pt,1062.93pt);
\draw[pstyle7] (119.56pt,1052.93pt) -- (123.56pt,1062.93pt) -- (127.56pt,1052.93pt) -- (123.56pt,1056.93pt) -- cycle;
\draw[pstyle6] (123.56pt,1102.93pt) -- (123.56pt,1122.93pt);
\draw[pstyle7] (119.56pt,1112.93pt) -- (123.56pt,1122.93pt) -- (127.56pt,1112.93pt) -- (123.56pt,1116.93pt) -- cycle;
\end{tikzpicture}
}\hspace{14pt}}{From intake to the processed task list. The activity takes no input: it runs against one worker, whose actions are the blue nodes (with the interface figure of \Cref{app:ui} that shows them), and it outputs that worker's tasks as a list of strings. Left: intake and occupation selection (screener mode). Center: the adaptive interview. Right: task generation, the worker's review, and processing. A prompt is set in \texttt{typewriter} and links to its text: in a decision when its reply only routes the flow, in an action when it produces or changes content.}{fig:uml-interview}

\FloatBarrier
\subsection{Task Discovery}\label{app:system-discovery}

An interview opens with two free-text questions: the worker's job title and main responsibilities. From these, a language model ranks candidate \onet-SOC occupations, adding the \onet related occupations of the top match (\pref{occupation-match}). The worker selects an occupation from this list or searches the full taxonomy, and this self-declared code determines the occupation under which their tasks are aggregated. The topic guide covers eight topics---role and field, tenure, main responsibilities, weekly tasks, periodic tasks, work outputs, collaborators and stakeholders, and time use---each with explicit coverage criteria (\pref{interview-guide}). On each turn, one call extracts newly reported tasks (\pref{new-tasks}) and another marks topics complete, when their criteria are met or the worker declines, and asks about the most valuable remaining topic (\pref{strike-and-generate}).

\subsubsection{Prompts for Task Discovery}

\phantomsection\label{prompt:screener-probe}\label{prompt:explain-question}\label{prompt:rewrite-varied}Three further calls manage the conversation without producing task content, and their prompts are omitted: \texttt{screener-probe} asks for more detail when the intake description of responsibilities is shorter than 140 characters, \texttt{explain-question} rephrases a question the worker asks to have clarified, and \texttt{rewrite-varied} rewords a question whose opening repeats an earlier one.

\pref{occupation-match} is the system message of a call to GPT-5.4 at the model's default sampling with a JSON-object reply. The instruction is followed by the complete \onet-SOC 2019 list (omitted below), byte-identical across calls so that it is served from the prompt cache; the user message carries the intake answers and, when the worker asks for different options, the rejected codes and the worker's free-text hint. The application asks for five candidates, re-resolves every returned code against the canonical taxonomy, and widens the shortlist with \onet related occupations.
\promptfile[label={prompt:occupation-match}]{Occupation Self-ID Match}{files/task-elicitation/occupation-match.txt}

\pref{interview-guide} is not a prompt but the data the planner reads: the topics not yet covered are listed with their criteria in the user message of \pref{strike-and-generate}, and the first topic's question opens the interview verbatim. We show the guide condensed: the general criterion summarizes the rules the per-topic criteria share, and the full criteria are in the released code.
\promptfile[label={prompt:interview-guide}]{Interview Guide}{files/task-elicitation/interview-guide.txt}

\pref{new-tasks} is the system message of a call to GPT-4o~mini at temperature 0 with a JSON-object reply; the user message lists the tasks covered so far and the latest answer. It runs on every turn, in parallel with the question planner, and once over all answers when a session is resumed.
\promptfile[label={prompt:new-tasks}]{Per-Turn Task Extraction}{files/task-elicitation/new-tasks.txt}

\pref{strike-and-generate} is the system message of a call to GPT-5.4 at temperature 0.4 with a JSON-object reply. The user message lists the remaining topics with their criteria, the conversation so far, the questions already asked, and the covered tasks. It runs on every turn while guide topics remain; the interview asks at most 17 and at least 5 questions.
\promptfile[label={prompt:strike-and-generate}]{Coverage Judgment and Next Question}{files/task-elicitation/strike-and-generate.txt}

\pref{emergent-gap} is the system message of a call to GPT-5.4 at temperature 0.4 with a JSON-object reply; the user message carries the conversation, the tasks gathered so far, all questions asked, and the last two questions. It runs on every turn after the guide is covered. The interview ends when the model reports done, when two consecutive emergent turns add no task (after at least five questions), or at the 17-question budget.
\promptfile[label={prompt:emergent-gap}]{Emergent Gap-Driving}{files/task-elicitation/emergent-gap.txt}

\subsection{Task Generation and Verification}

Tasks are first extracted from the whole transcript (\texttt{task-extract}), then consolidated and gap-filled as described in \Cref{subsec:discovery}. Workers are instructed to review the proposed tasks against the work they personally perform, not the occupation as a whole (\Cref{fig:ui-review,fig:ui-review-edit}).

\subsubsection{Prompts for Task Generation}

\pref{task-gapfill} is the system message of a call to GPT-5.4 at temperature 0.7 with one JSON object per line; the user message gives the occupation title, the extracted tasks, and the full transcript. At most 10 additions are kept, de-duplicated against the consolidated list and tagged as inferred; an error skips this step.
\promptfile[label={prompt:task-gapfill}]{Task-Statement Generation: Gap-Fill (inferred tasks)}{files/task-verification/task-gapfill.txt}

\subsection{Task Processing}

Each verified list is processed before aggregation. Long entries that a worker added or edited are split into single activities (\texttt{split}). A filter then keeps only valid tasks under \onet's definition (\pref{task-definition}), removing pure goals, outcomes, broad duties, skills, tools, vague statements, and off-topic text (\texttt{filter}). The remaining tasks are rewritten into action-on-object form without adding information (\texttt{normalize}), brand names are removed (\texttt{brand}), and exact duplicates within a worker's list are dropped.

\subsubsection{Prompts for Task Processing}

\pref{task-definition} is a shared text spliced into \texttt{filter} at its \texttt{\jo\% include "task-definition.txt" \%\jc} line.
\promptfile[label={prompt:task-definition}]{Task Definition (shared)}{files/task-processing/task-definition.txt}

\subsection{Task Aggregation}\label{app:system-aggregation}

\paragraph{Clustering.} Each task in the pool is filed under at most one cluster or left unassigned (\pref{cluster}). Clusters with tasks from fewer than two workers return their tasks to the pool.

\paragraph{Synthesis.} Each draft statement (\pref{synthesize}) is checked for coverage of its member tasks (\pref{coverage}) and for writing defects (\texttt{writing-only}), and failing drafts are repaired (\texttt{synthesize-repair}). A statement judged to fuse two duties is split (\pref{one-duty}).

\paragraph{Partitioning.} Only statement pairs above a cosine-similarity threshold are judged for overlap (\pref{overlap-labels}). The overlapping pairs form a graph, and each connected component goes, with its member tasks, to a model that merges statements describing the same work or nested within one another (\pref{resolve-group}). Statements that overlap but each cover distinct work are instead reworded to separate their scopes (\texttt{sharpen}).

\paragraph{Coverage and iteration.} A statement covers a task when performing the task means performing the activity the statement names, in whole or in part (\pref{coverage}). Tasks that fail this check, and those left in the pool, go to a judge that sees the full list and either refiles them under an existing statement or returns them to the pool (\pref{dispose}). Rounds repeat on the pool while each yields new tasks reported by at least two workers, up to three rounds.

\subsubsection{Prompts for Aggregation}

\pref{task-dimensions} is a shared text spliced into \pref{cluster}, \pref{one-duty}, \pref{overlap-labels}, \pref{resolve-group}, \texttt{sharpen}, and \pref{dispose} at their \texttt{\jo\% include "task-dimensions.txt" \%\jc} line.
\promptfile[label={prompt:task-dimensions}]{Task Dimensions (shared grouping doctrine)}{files/task-aggregation/task-dimensions.txt}

\pref{onet-statement} is a shared text spliced into \pref{synthesize}, \pref{resolve-group}, and \texttt{sharpen}.
\promptfile[label={prompt:onet-statement}]{\onet Statement Forms (shared)}{files/task-aggregation/onet-statement.txt}

\pref{writing-principles} is a shared text spliced into \pref{synthesize}, \texttt{writing-only}, and \texttt{sharpen}.
\promptfile[label={prompt:writing-principles}]{Writing Principles (shared)}{files/task-aggregation/writing-principles.txt}

\pref{cluster} is sent as one user message to GPT-5.4 at medium reasoning effort, with the occupation title and the numbered tasks of the pile in its slots. The reply is one line per family, a heading followed by the task numbers. The output limit is at least 32,000 tokens and a truncated reply is retried with a larger limit and then at low effort. Families with tasks from fewer than two workers return to the pile.
\promptfile[label={prompt:cluster}]{Clustering by Goal}{files/task-aggregation/cluster.txt}

\pref{synthesize} is sent as one user message to Claude Sonnet 4.6 with up to 12,000 output tokens and the model's default sampling; the static part of the prompt is cached. Its slots carry the occupation, the member tasks tagged by worker, and the sibling headings; the family heading itself is withheld. The call is skipped when members and prompt are unchanged, and an adopted statement whose member set overlaps by at least 60\,\% enters the gate as the draft.
\promptfile[label={prompt:synthesize}]{Statement Synthesis (writer)}{files/task-aggregation/synthesize.txt}

\pref{coverage} is sent as one user message to GPT-5.4~mini with up to 700 output tokens and a JSON-object reply, followed by the pair as \texttt{ATOM:} and \texttt{LABEL:} lines. Only the yes/no verdict is used; an unparseable reply is retried rather than cached.
\promptfile[label={prompt:coverage}]{Coverage Judge\heval}{files/task-aggregation/coverage.txt}

\pref{one-duty} is sent as one user message to GPT-5.4~mini at low reasoning effort with up to 2,000 output tokens and a JSON-object reply; the static prefix is cached. Its slots carry the occupation, the statement, and its member tasks. A failed call counts as one duty and is not cached; verdicts are kept in a ledger keyed by member set, and a statement the writer flagged as fused is heard once more.
\promptfile[label={prompt:one-duty}]{One-Duty Judge (split hearing)\heval}{files/task-aggregation/one-duty.txt}

\pref{overlap-labels} is sent as one user message to GPT-5.4 with up to 2,000 output tokens, followed by the two statements as bullet lines; the free-text verdict is parsed to yes or no. Only pairs with embedding cosine of at least 0.44 (\texttt{text-embedding-3-large}) are judged.
\promptfile[label={prompt:overlap-labels}]{Overlap Judge (router)\heval}{files/task-aggregation/overlap-labels.txt}

\pref{resolve-group} is sent as one user message to GPT-5.4 with up to 4,000 output tokens; its slots list the colliding pairs, every statement of the component with its member tasks, and the workers shared between statements together with strain evidence from earlier cycles. The JSON reply is validated as a partition of the component; a MERGE is applied only if a second independent draw merges the same set and the group has at most four statements.
\promptfile[label={prompt:resolve-group}]{Overlap Resolution\heval}{files/task-aggregation/resolve-group.txt}

\pref{dispose} is sent as one user message to GPT-5.4~mini with up to 300 output tokens and a JSON-object reply; the cached prefix lists every published statement of the occupation, and the slots carry the task, its current statement, and up to twelve of its sibling tasks. A proposed change is applied only when a second draw returns the same fate and statement.
\promptfile[label={prompt:dispose}]{Disposer (refile)\heval}{files/task-aggregation/dispose.txt}

\paragraph{Additional prompts.}
\phantomsection\label{app:system-release}\label{prompt:task-extract}\label{prompt:task-consolidate}\label{prompt:split}\label{prompt:filter}\label{prompt:normalize}\label{prompt:brand}\label{prompt:writing-only}\label{prompt:synthesize-repair}\label{prompt:sharpen}
Nine additional prompts are omitted for brevity but available in the code repository at \url{https://github.com/jennjwang/tasks}. These cover task extraction and consolidation (\texttt{interview/prompts/task-generator.js}), splitting, filtering, normalization, and brand removal (\texttt{prompts/processing/}), and writing evaluation, bounded repair, and sharpening (\texttt{prompts/evaluation/statement/} and \texttt{prompts/aggregation/}).
\section{Application Interfaces}\label{app:ui}

This appendix shows the two incumbent-facing applications: the discovery interview and the validation survey. The screenshots come from a scripted browser session on September 14, 2026 that walked each flow as a participant would. The interview ran with the answers of a fictitious back-end software developer and the survey ran with those of a fictitious family lawyer.

\subsection{Discovery Interview}
\begin{figure}[H]\centering
  \renewcommand{\uiimgheight}{0.3\textheight}%
  \shotrow{\shot{d01-welcome.png}{Welcome and consent form.}}
          {\shot{d03-question-voice.png}{Opening guide question (\pref{interview-guide}) in voice mode; the link below the microphone switches to typing.}}
  \par\medskip
  \shotrow{\shot{d04-question-typed.png}{The same question, typed.}}
          {\shot[fig:ui-occupation]{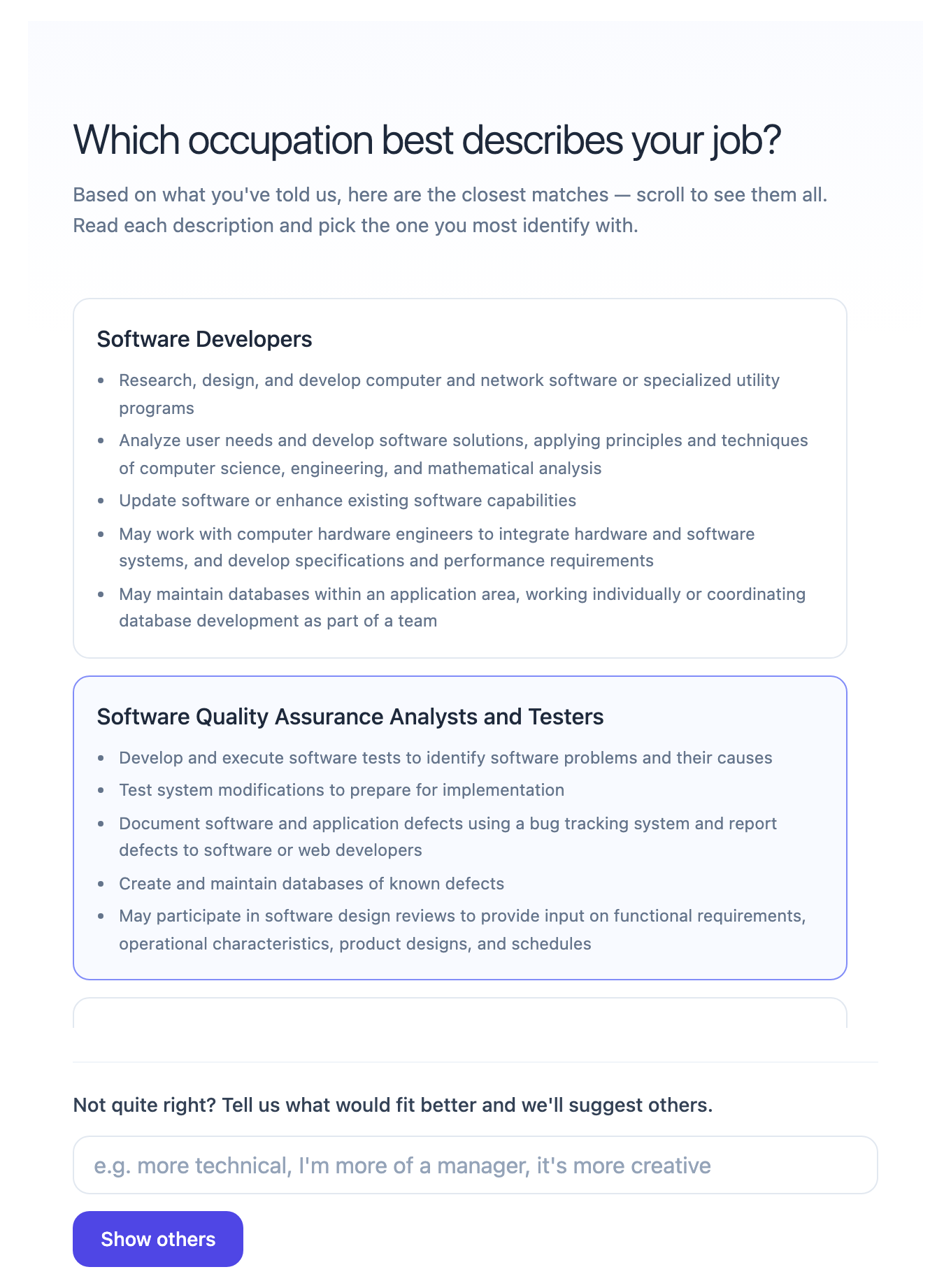}{Occupation self-identification from the ranked shortlist (\pref{occupation-match}); the field at the bottom takes a hint and requests other options.}}
  \caption{Discovery interview: consent, the opening question, and occupation matching.}
  \label{fig:discovery-ui-1}
\end{figure}

\begin{figure}[p]\centering
  \shotrow{\shot{d06-guide-question.png}{Adaptive guide question on periodic work, asked once the weekly routine was covered (\pref{strike-and-generate}).}}
          {\shot{d07-emergent-question.png}{Relational follow-up about the product manager the worker named, drafted from the inferred gaps (\pref{emergent-gap}).}}
  \par\medskip
  \shotrow{\shot{d08-review-intro.png}{Hand-off to task review: the generated tasks are framed as ``what we heard''.}}
          {\shot[fig:ui-review]{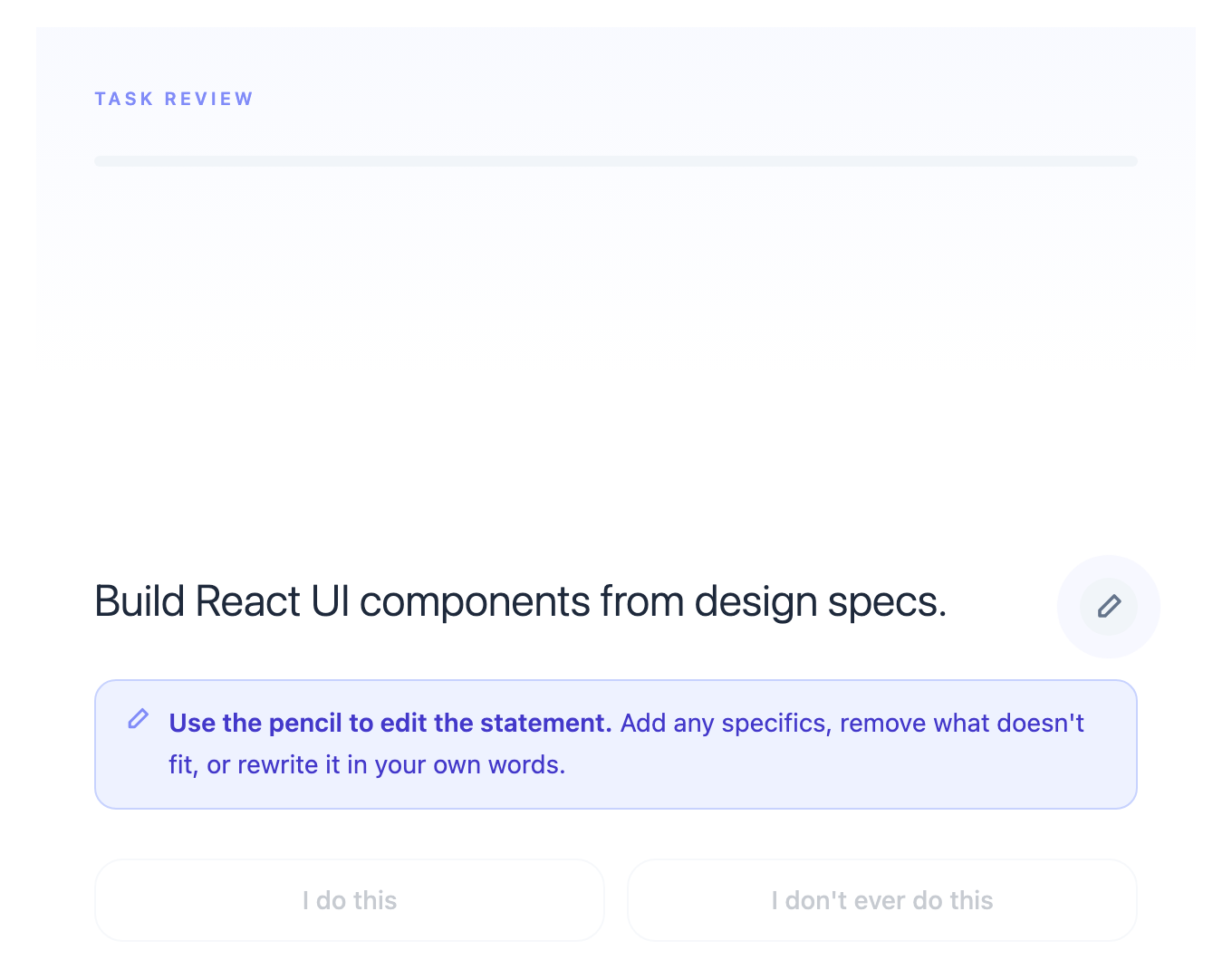}{Task card: confirm (``I do this''), reject (``I don't ever do this''), or edit via the pencil.}}
  \caption{Discovery interview: adaptive questions and hand-off to task review. The bar at the top of (a) and (b) shows the position in the guide.}
  \label{fig:discovery-ui-2}
\end{figure}

\begin{figure}[p]\centering
  \shotrow{\shot[fig:ui-review-edit]{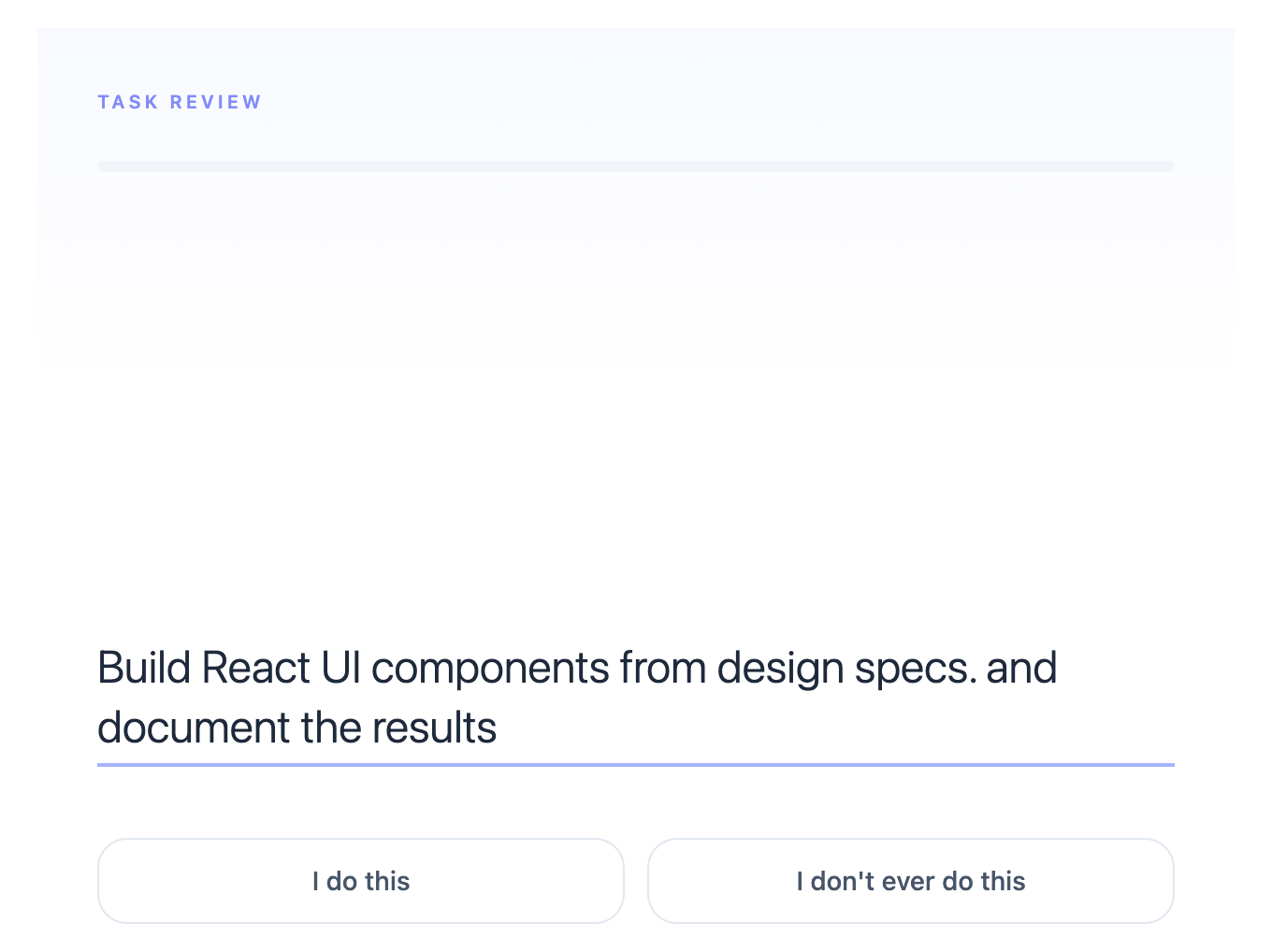}{The card of \cref{fig:ui-review} in edit mode, with the worker's rewording.}}
          {\shot{d11-attention.png}{Attention-check card from an unrelated occupation; confirming it screens the worker out.}}
  \par\medskip
  \shotrow{\shot{d12-summary.png}{Summary of confirmed tasks (edited ones marked), with removal on hover and a field for adding missing tasks.}}
  {}
  \caption{Discovery interview: task verification and summary.}
  \label{fig:discovery-ui-3}
\end{figure}

\Crefrange{fig:discovery-ui-1}{fig:discovery-ui-3} follow one worker from consent through the interview and the review of the generated tasks to the summary of confirmed tasks.

\clearpage


\subsection{Validation Survey}
\Crefrange{fig:validation-ui-1}{fig:validation-ui-3} follow one rater through the screener, the instructions, and the per-statement items. The design behind the survey is described in \Cref{app:stats}.

\begin{figure}[!t]\centering
  \shotrow{\shot{v01-welcome.png}{Welcome: the survey concerns the occupation as a whole, not the participant's own job.}}
          {\shot{v02-leadin.png}{Lead-in: only the screener questions concern the participant's own job.}}
  \par\medskip
  \shotrow{\shot{v03-screener.png}{A screener question, typed; the answers feed the occupation match.}}
          {\shot{v04-occupation.png}{Occupation pick from the ranked candidates, with search over the full taxonomy.}}
  \caption{Validation survey: welcome, screener, and occupation pick.}
  \label{fig:validation-ui-1}
\end{figure}

\begin{figure}[p]\centering
  \shotrow{\shot{v05-instructions-relevance.png}{Instructions, one tab per item; the relevance tab defines the \onet relevance question.}}
          {\shot{v06-instructions-evaluability.png}{Instructions for the two evaluability items (codifiability and verifiability). All seven tabs must be opened before the survey starts.}}
  \par\medskip
  \shotrow{\shot{v07-scope.png}{Scope reminder before the first task: rate the occupation in general.}}
          {\shot{v08-card-part1.png}{Task card, part one: relevance, then frequency and importance revealed in turn. ``Not relevant'' skips the remaining parts.}}
  \caption{Validation survey: instructions, scope reminder, and the first part of a task card.}
  \label{fig:validation-ui-2}
\end{figure}

\begin{figure}[p]\centering
  \shotrow{\shot{v09-card-part2.png}{Task card, part two: duration, and whether standards can be stated in advance and performance verified from the information available.}}
          {\shot{v10-card-part3.png}{Task card, part three: task-specific training and experience on the nine-point SVP scale.}}
  \par\medskip
  \shotrow{\shot{v11-review.png}{Review of the tasks rated relevant, with a required note on wording problems.}}
          {\shot{v12-performance.png}{Task performance: on which relevant tasks a top-decile worker outperforms a typical worker.}}
  \caption{Validation survey: the rest of the task card, review, and task performance (\Cref{subsec:validation}).}
  \label{fig:validation-ui-3}
\end{figure}
\clearpage

\section{Sample Statistics}\label{app:sample-stats}
This appendix describes participants in the six study occupations, separately for task discovery and task validation (\Cref{tab:sample-characteristics}). Respondents who participated in both phases appear in each phase's summary. Discovery statistics reflect participation as of September 14, 2026. Task-validation statistics include surveys completed as of September 28, 2026: 323 completed records, of which 322 passed the attention check. These descriptive samples may differ from the smaller analysis samples used elsewhere in the paper. 

\paragraph{Participant records and linkage.}
Mercor matched survey identifiers to participant profiles and resumes using recruitment records. Of the 322 validation records that passed the attention check, 319 were linked successfully. Occupation assignments follow the survey task lists. We used GPT-5.6 Sol to extract employers, roles, and employment intervals from resumes, then separately classify each role's relevance to the survey occupation.

\paragraph{Occupational tenure.}
Tenure measures the total time a respondent worked in roles relevant to the survey occupation, across employers and up to survey completion, as documented in their resume. Time spent in concurrent jobs is counted only once. Part-time, consulting, and self-employed work is included without adjusting for hours worked. Month-only dates cover the stated months, and year-only dates use midyear endpoints. We sum available dated intervals and exclude records with none, yielding tenure estimates for 297 of 322 validation records. These estimates may not capture complete career histories. For task-discovery Dishwashers, relevant experience also includes bussing and related food-service or equipment-sanitation work.

\paragraph{Employer matching and characteristics.}
We used model-assisted public web searches to identify relevant employers' LinkedIn company pages and corroborating sources, including official websites, based on employer names, locations, roles, and worksite details from resumes. We retained URLs and supporting passages and separately reviewed employer identity, headcount, and industry, requiring at least medium model confidence in both identity and each characteristic. These are evidence-based model assessments, not independent human verification. Six-digit 2022 NAICS codes identify the employer's primary business activity, not the participant's occupation, and were either source-reported or inferred from documented activity.

\paragraph{Employer-size and industry distributions.}

Employer size measures company-wide employees in the available source's reporting period, which may differ from the headcount at the respondent's worksite or during their employment. Each participant's resume may list several employers where they performed work relevant to the survey occupation. We assign each employer to a size category, then divide the participant's weight equally across their distinct relevant employers. This gives every participant the same total weight regardless of how many employers they list. Within each phase and occupation, we sum these contributions to calculate the size distribution. Missing employer or size information counts as Unknown.

Industry shares use the same weighting. Modal NAICS is the most common identified industry code, and its share is calculated over all participant weight, including Unknown. Industry and employer size are assessed separately, so one may be known even when the other is not.

\begin{table*}[!htbp]
\centering
\caption{Participant characteristics and employer-size distributions by study phase}
\label{tab:sample-characteristics}
\label{tab:employer-size-distribution}
\small
\setlength{\tabcolsep}{3pt}
\renewcommand{\arraystretch}{1.05}
\resizebox{\linewidth}{!}{%
\begin{tabular}{@{}l r c l *{9}{r}@{}}
\toprule
& & Tenure (years) & & \multicolumn{9}{c}{Employer size (employees): weighted share (\%)} \\
\cmidrule(lr){3-3}\cmidrule(lr){5-13}
Occupation & $n$ & Median [25th, 75th] & Modal NAICS
& 1--10 & 11--50 & 51--200 & 201--500
& \shortstack{501--\\1,000}
& \shortstack{1,001--\\5,000}
& \shortstack{5,001--\\10,000}
& 10,001+ & Unknown \\
\midrule
\multicolumn{13}{@{}l}{\textbf{Panel A. Task discovery}} \\
\addlinespace[2pt]
Dishwashers
& 25 & 3.8 [3.1, 6.9] & 722511 (28.1\%)
& 0.0 & 0.4 & 3.0 & 0.0 & 2.0 & 5.3 & 0.0 & 14.2 & 75.0 \\
Elementary School Teachers
& 30 & 12.0 [8.0, 18.0] & 611110 (88.1\%)
& 0.0 & 1.1 & 6.4 & 5.0 & 11.1 & 21.4 & 6.1 & 11.7 & 37.2 \\
Emergency Medicine Physicians
& 32 & 12.6 [8.6, 17.1] & 622110 (45.9\%)
& 0.0 & 3.2 & 1.4 & 2.2 & 1.2 & 9.6 & 8.2 & 14.0 & 60.2 \\
Lawyers
& 42 & 10.0 [6.3, 14.8] & 541110 (44.7\%)
& 8.8 & 9.4 & 10.1 & 12.9 & 4.6 & 6.2 & 1.5 & 1.3 & 45.3 \\
Personal Care Aides
& 24 & 6.2 [3.4, 11.4] & 624120 (17.0\%)
& 4.2 & 1.0 & 6.2 & 6.2 & 4.2 & 10.8 & 0.0 & 0.0 & 67.4 \\
Software Developers
& 30 & 8.0 [5.6, 11.9] & 513210 (16.7\%)
& 2.8 & 4.6 & 5.0 & 4.3 & 2.9 & 10.4 & 4.4 & 28.4 & 37.2 \\
\midrule
\multicolumn{13}{@{}l}{\textbf{Panel B. Task validation}} \\
\addlinespace[2pt]
Dishwashers
& 32 & 2.9 [2.3, 4.7] & 722511 (24.5\%)
& 0.0 & 3.1 & 6.8 & 0.0 & 3.1 & 3.1 & 0.0 & 6.2 & 77.6 \\
Elementary School Teachers
& 54 & 12.1 [8.1, 17.2] & 611110 (87.3\%)
& 0.0 & 0.2 & 6.8 & 6.1 & 5.8 & 16.7 & 9.6 & 8.0 & 46.9 \\
Emergency Medicine Physicians
& 57 & 11.8 [7.2, 17.0] & 622110 (45.0\%)
& 0.1 & 2.8 & 1.0 & 2.7 & 4.3 & 14.3 & 7.1 & 10.7 & 57.0 \\
Lawyers
& 69 & 11.4 [6.6, 16.0] & 541110 (43.7\%)
& 7.0 & 8.4 & 7.8 & 10.3 & 3.8 & 12.4 & 1.6 & 2.4 & 46.2 \\
Personal Care Aides
& 53 & 4.9 [3.1, 8.1] & 624120 (9.4\%)
& 1.9 & 1.1 & 3.8 & 7.5 & 4.4 & 6.8 & 0.9 & 0.0 & 73.6 \\
Software Developers
& 57 & 9.2 [6.1, 14.2] & 513210 (18.5\%)
& 4.8 & 8.4 & 7.1 & 6.3 & 5.9 & 11.9 & 3.3 & 21.7 & 30.6 \\
\bottomrule
\end{tabular}%
}

\end{table*}

\paragraph{Interview duration.} \Cref{tab:interview-durations} reports how long the 132 discovery interviews behind the inventories took. Participants spent a median of 29 minutes (interquartile range 19--46) in the interview and task review combined: a median of 25 minutes (16--40) answering interview questions and 3 minutes reviewing the resulting task statements. Interviews are longest for Software Developers and Elementary School Teachers and shortest for Dishwashers and Personal Care Aides. Participants answered a median of 16 questions (range 9--17). Elapsed times include breaks, since participants could pause and resume, so we report medians rather than means.

\begin{table}[H]
\centering
\small
\setlength{\tabcolsep}{5pt}
\begin{threeparttable}
\caption{\textbf{Discovery interviews take a median of 29 minutes.} Elapsed minutes per participant for the 132 interviews that contribute to the inventories, as median [interquartile range]. \emph{Interview}: from the first interview question to the hand-off to task review. \emph{Task review}: confirming, editing, and adding tasks. \emph{Total}: interview plus task review, per participant; medians do not sum across columns. Questions: answered interview questions (budget 17).}
\label{tab:interview-durations}
\begin{tabular*}{\textwidth}{@{\extracolsep{\fill}}lrcccr@{}}
\toprule
Occupation & $n$ & Interview & Task review & Total & Questions \\
\midrule
Software Developers           & 21  & 32.1 [17.4, 49.5] & 3.9 [2.0, 6.3] & 42.9 [20.8, 53.9] & 16.0 \\
Lawyers                       & 22  & 23.1 [18.8, 32.8] & 3.8 [2.5, 5.6] & 27.0 [21.7, 40.2] & 15.0 \\
Elementary School Teachers    & 24  & 32.4 [20.8, 49.6] & 3.4 [2.3, 6.3] & 37.3 [24.0, 54.5] & 16.5 \\
Emergency Medicine Physicians & 25  & 26.7 [15.7, 41.8] & 4.4 [2.9, 6.2] & 29.6 [20.9, 47.5] & 16.0 \\
Personal Care Aides           & 20  & 20.0 [13.9, 35.3] & 2.8 [1.8, 3.2] & 23.1 [15.6, 40.3] & 17.0 \\
Dishwashers                   & 20  & 16.9 [8.5, 25.6] & 3.0 [1.9, 4.9] & 23.2 [13.6, 29.5] & 14.0 \\
\midrule
All                           & 132 & 25.3 [16.1, 40.5] & 3.3 [2.3, 5.5] & 29.2 [19.3, 46.2] & 16.0 \\
\bottomrule
\end{tabular*}
\end{threeparttable}
\end{table}

\section{Analyst Review}\label{app:add-review}
\Cref{tab:analyst-review} reports the review of \Cref{subsec:results-review} by occupation. The first authors checked all 235 candidate statements against their worker reports and edited 45. The analysts then judged all 229 statements they reviewed to be tasks. They flagged 67 as not meeting \onet's writing guidelines, most often for their level of specificity (42 statements), followed by combining two activities in one statement (14), lacking face validity (11), and naming a specialty rather than the work (3); a statement can carry several flags. They judged 35 statements to describe work not primarily performed by the occupation, mostly work of a neighboring occupation such as paralegals, legal secretaries, nurses, or dining room attendants. After discussion with the analysts, 26 of these were classified as adjacent. In response to the review, we reworded 48 statements, split 3 into 7, and merged 3 into others, which yields the 230 statements rated by workers.

Three examples show the typical revisions. For Emergency Medicine Physicians, \enquote{Discuss goals of care, treatment aggressiveness, and code status with patients, families, or surrogates during end-of-life care decisions} was judged too specific and jargon-heavy and became \enquote{Discuss goals of care, treatment preferences, and resuscitation decisions with patients, families, or surrogates.} For Software Developers, \enquote{Review teammates' code changes for correctness, readability, security, and maintainability, and approve or request changes on pull requests} was judged specific to GitHub-like environments and became \enquote{Review code changes for correctness, readability, security, or maintainability, and provide feedback to other developers.} For Dishwashers, \enquote{Prepare food items such as vegetables, meats, or salads} could be read as cooking and overlapped with Food Preparation Workers, and became \enquote{Clean or prepare various food items for cooking or serving.}

\begin{table}[H]
\centering
\small
\setlength{\tabcolsep}{4pt}
\begin{threeparttable}
\caption{\textbf{Author check and analyst review by occupation.} Candidates: statements produced by aggregation. Author edits: statements the first authors revised, split, merged, or dropped after checking them against the worker reports. Writing flag: the analysts judged the statement not to meet \onet's writing guidelines. Not primary: the analysts judged the work not primarily performed by the occupation. Adjacent: statements excluded from the occupational list after re-review. Edited: statements revised, split, or merged after the analysts' feedback.}
\label{tab:analyst-review}
\begin{tabular*}{\linewidth}{@{\extracolsep{\fill}}lrrrrrrr@{}}
\toprule
& \multicolumn{2}{c}{Author check} & \multicolumn{5}{c}{Analyst review} \\
\cmidrule(lr){2-3}\cmidrule(l){4-8}
Occupation & Candidates & Edits & Reviewed & Writing flag & Not primary & Adjacent & Edited \\
\midrule
Software Developers           & 47  & 7  & 46  & 8  & 6  & 2  & 6  \\
Lawyers                       & 47  & 8  & 47  & 13 & 18 & 16 & 10 \\
Elementary School Teachers    & 37  & 11 & 37  & 15 & 0  & 0  & 14 \\
Emergency Medicine Physicians & 45  & 7  & 44  & 15 & 6  & 4  & 17 \\
Personal Care Aides           & 40  & 7  & 36  & 11 & 0  & 0  & 2  \\
Dishwashers                   & 19  & 5  & 19  & 5  & 5  & 4  & 5  \\
\midrule
Total                         & 235 & 45 & 229 & 67 & 35 & 26 & 54 \\
\bottomrule
\end{tabular*}
\end{threeparttable}
\end{table}

\subsection{Core and Supplemental Tasks by Occupational Fit}\label{app:add-core-occupational}
\Cref{tab:core-vs-occupational} splits our statements by the \onet Center's judgment of whether each describes work primarily performed by the occupation (occupational) or work that belongs to an adjacent occupation (adjacent). Occupational statements are more likely to be core: \qty{89}{\%} of the \num{202} occupational statements are core, against \qty{54}{\%} of the \num{26} adjacent statements, a difference of 35 percentage points.
Nonetheless, a substantial fraction of adjacent statements are validated as tasks, and more than half are core, so incumbents judge much of the work the analysts assign to other occupations as relevant to their own. Emergency Medicine Physicians are the exception: all four adjacent statements are core.

\begin{table}[H]
\centering
\small
\setlength{\tabcolsep}{4pt}
\begin{threeparttable}
\caption{\textbf{Occupational statements are more likely than adjacent statements to be core.} Statements are split by the \onet Center's judgment of whether each describes work primarily performed by the occupation (occupational) or work that belongs to an adjacent occupation (adjacent). Occupational statements are the 202 retained after the relevance filter. Cells give the number of statements and, in parentheses, their share of the column's $n$. Supp.\ = supplemental; -- indicates no adjacent statements.}
\label{tab:core-vs-occupational}
\begin{tabular*}{\linewidth}{@{\extracolsep{\fill}}lrrrrrrrr@{}}
\toprule
& \multicolumn{4}{c}{Occupational}
& \multicolumn{4}{c}{Adjacent} \\
\cmidrule(lr){2-5}\cmidrule(l){6-9}
Occupation
& $n$ & Core & Supp. & Non-task
& $n$ & Core & Supp. & Non-task \\
\midrule
Software Developers
& 44 & 40 (91\%) & 4 (9\%) & 0 (0\%)
& 2 & 1 (50\%) & 1 (50\%) & 0 (0\%) \\
Lawyers
& 32 & 28 (88\%) & 4 (12\%) & 0 (0\%)
& 16 & 8 (50\%) & 6 (38\%) & 2 (12\%) \\
Elementary School Teachers
& 39 & 37 (95\%) & 2 (5\%) & 0 (0\%)
& -- & -- & -- & -- \\
Emergency Medicine Physicians
& 38 & 36 (95\%) & 2 (5\%) & 0 (0\%)
& 4 & 4 (100\%) & 0 (0\%) & 0 (0\%) \\
Personal Care Aides
& 36 & 30 (83\%) & 6 (17\%) & 0 (0\%)
& -- & -- & -- & -- \\
Dishwashers
& 13 & 9 (69\%) & 4 (31\%) & 0 (0\%)
& 4 & 1 (25\%) & 0 (0\%) & 3 (75\%) \\
\midrule
All occupations
& 202 & 180 (89\%) & 22 (11\%) & 0 (0\%)
& 26 & 14 (54\%) & 7 (27\%) & 5 (19\%) \\
\bottomrule
\end{tabular*}

\end{threeparttable}
\end{table}

\section{Validation Survey}\label{app:survey}

This appendix documents the validation survey (\Cref{subsec:validation}): its items and assignment (\Cref{app:rating-items}), how ratings are turned into estimates and classifications (\Cref{app:stats}), and how stable those classifications are (\Cref{app:add-task-list,app:add-task-list-half}).

\subsection{Survey Items}\label{app:rating-items}

\paragraph{Task assignment} To balance statistical power with survey fatigue, each incumbent rates \num{30} tasks or \qty{60}{\percent} of the full task list, whichever is fewer \citep{jeong2023exhaustive}. Tasks are selected adaptively, prioritizing those with the fewest ratings so far, with ties broken at random. This distributes ratings relatively evenly across tasks without requiring each respondent to rate the full list.

\paragraph{Relevance} Relevance asks whether incumbents view the task as relevant for the occupation. This elicits the incumbent's concept of their occupation, as opposed to their own work, which we chose to maintain compatibility with the \onet system and to control the impact of our sampling frame on outcomes.\footnote{An alternative is the Percent Members Performing literature from military task inventories; compare \citep{christal1974usaf,christal1988jobtask,ramseyklee1984handbook}, and literature that relates this to actual time spent on a task and within-occupation heterogeneity \citep{autor2013putting,wilson1990value}.} If a task fails to be rated as relevant by at least \qty{25}{\percent} of raters, we drop it from the task list, following \onet's task definition \citep{onetcenter_dictionary}.

\paragraph{Importance} Importance elicits how important a task is to the profession on a five-point scale following \onet tradition \citep{peterson2001understanding}. As in \onet, we use relevance and importance to determine whether tasks are considered \emph{core} or \emph{supplemental}. Tasks for which the mean probability of relevance is at least \qty{67}{\percent} and for which estimated mean importance is at least \num{3} on a 5-point scale are declared as \emph{core}; others are \emph{supplemental}. 

\paragraph{Frequency} Frequency asks how often workers engage with the task. Prior work has associated task frequency with task routineness \citep{autor2003skill}. It is therefore a natural component of usage-based exposure measures, as in \citet{handa2025which,tomlinson2025working, patwardhan2025gdpval}

\paragraph{Time Duration} Duration measures the time required to complete a task.
It has a long history in manpower analysis \citep{moore1976occupational} and has recently gained attention in research on AI exposure \citep{eloundou2024gpts,metr2025domains,patwardhan2025gdpval}. 
For example, \citet{kwa2025measuring} find that AI success rates decline with human completion time and that the horizon for \qty{50}{\percent} success has doubled roughly every seven months since 2019. We combine incumbents' duration and frequency estimates to approximate time spent on each task, and normalize across tasks to obtain time shares for weighting AI exposure. These shares are approximate, as respondents may underestimate task duration \citep{buehler1994exploring,roy2005underestimating}, and continuous or monitoring tasks may lack a clear endpoint.

\paragraph{Articulability and Verifiability} We ask whether the standards for successful task performance can be clearly stated in advance (\emph{articulability}) and whether a trained coworker can assess the resulting output (\emph{verifiability}). Articulability informs the scope for computer substitution \citep{autor2003skill,levy2004new} and clarifies the role of tacit knowledge \citep{polanyi1966tacit,autor2014polanyi,autor2015why} in task performance. Verifiability has been related to AI exposure \citep{tomei2026rl}.

\paragraph{Absolute and Relative Expertise} Our final two items capture expertise in absolute and relative terms: the training a task demands, and how sharply performance separates top workers from the median. The first is a task-specific Specific Vocational Preparation (SVP) measure \citep{dol1991dot}, the total on-the-job and classroom training required to perform a task. It informs how jobs can be unbundled into expert and non-expert tasks and where the returns to expertise are concentrated \citep{autor2025expertise,garicano2000hierarchies}. The second item measures the performance gap between a typical worker and a high performer, the top 10\% within the same occupation and work setting. This dispersion has long figured in models of organizational performance \citep{huselid2005players,aguinis2014star}, while recent field studies find that AI compresses it, narrowing the gap between workers who were most and least productive before its introduction \citep{brynjolfsson2025generative,noy2023experimental,dellacqua2023navigating,peng2023impact}.

\subsection{Estimation}\label{app:stats}

\paragraph{Estimator.} Raters who fail the attention check, which shows statements from an unrelated occupation, are excluded. Let $Y_{tk}$ be rater $t$'s answer for statement $k$ and $\xi_{tk}=1$ if $t$ rated $k$. Because statements are assigned to the least-rated first with random ties, every statement on a rater's list has the same probability of being assigned, $\pi_t = n_t/K$, where $n_t$ is the number of statements $t$ rated and $K$ the length of the list. Each mean is estimated by inverse-probability weighting with normalized weights,
\begin{equation*}
\hat\mu_k=\sum_{t} w_{tk}\,Y_{tk},\qquad w_{tk}=\frac{\xi_{tk}/\pi_t}{\sum_s \xi_{sk}/\pi_s}.
\end{equation*}
Relevance is binary, so its mean is the probability of relevance. Importance (1--5) and the other items are asked only of raters who answered yes, so they are estimated as ratios $\E[Y^{\text{item}}Y^{\text{rel}}]/\E[Y^{\text{rel}}]$, with numerator and denominator each estimated as above. Standard errors come from the influence functions of these estimators, clustered by rater (with the delta method for ratios), and $95\%$ intervals are $\hat\mu\pm1.96\,\widehat{\mathrm{SE}}$, clipped to the item's range.

\paragraph{Classification.} A statement is a task if its estimated relevance is at least $0.25$, and a core task if in addition relevance is at least $0.67$ and importance at least $3$; other tasks are supplemental. For the certified classification (\Cref{app:add-task-list}), a statement is a non-task if the upper end of its relevance interval is below $0.25$ and undetermined if only the lower end is. It is certified core if the lower ends of both intervals clear the core thresholds and certified supplemental if the upper end of either falls below them; otherwise its core status is undetermined. Estimation uses the full list, and the tables count the statements the \onetcenter judged occupational and that pass the relevance filter.

\subsection{Task Determinations at 95\% Confidence}\label{app:add-task-list}
\onet classifies tasks as core or supplemental by point estimate, applying its thresholds to the sample mean of each rating. With our sample sizes, a statement near a threshold can change class with a few ratings, so we also report classifications that account for sampling uncertainty.

\Cref{tab:tasklist-cert} applies the task and core rules to both ends of each statement's \qty{95}{\%} confidence intervals for relevance and importance. A statement is certified in a class only when both ends agree; otherwise it is undetermined. Nearly all statements are certified as tasks, but the line between core and supplemental is often not settled at conventional confidence levels.

\begin{table}[H]
\centering
\small
\setlength{\tabcolsep}{5pt}
\begin{threeparttable}
\caption{\textbf{Nearly all statements are certified as tasks at \qty{95}{\%} confidence, but the line between core and supplemental is frequently undetermined.} The task and core rules are applied to both ends of each statement's \qty{95}{\%} confidence intervals for relevance and importance. A statement is certified in a class only when both ends agree; otherwise it is undetermined. Counts cover the 202 statements retained after the relevance filter. Statements whose task status is undetermined are counted under Undet., so Core, Suppl., and Undet.\ sum to Total minus Non-tasks. Suppl.\ = supplemental. Undet.\ = undetermined.}
\label{tab:tasklist-cert}
\begin{tabular*}{\linewidth}{@{\extracolsep{\fill}}lcccccc@{}}
\toprule
Occupation & Total & Non-tasks & Tasks & Core & Suppl. & Undet. \\
\midrule
Software Developers & 44 & 0 & 44 & 32 & 0 & 12 \\
Lawyers & 32 & 0 & 32 & 25 & 2 & 5 \\
Elementary School Teachers & 39 & 0 & 39 & 30 & 0 & 9 \\
Emergency Medicine Physicians & 38 & 0 & 38 & 32 & 0 & 6 \\
Personal Care Aides & 36 & 0 & 36 & 26 & 2 & 8 \\
Dishwashers & 13 & 0 & 10 & 7 & 0 & 6 \\
\bottomrule
\end{tabular*}

\end{threeparttable}
\end{table}

\subsection{Task Determinations with Half of the Raters}\label{app:add-task-list-half}
\Cref{tab:tasklist-cert-subsample} shows how sensitive the point classification is to the size of the rater panel. For each occupation, we draw 200 random subsets containing half its raters, without replacement, and re-estimate every statement on each subset (\Cref{app:stats}). We then apply the same task classification thresholds and compare the resulting labels with those from the full panel.

With half the raters, nearly every statement outside Dishwashers remains a task, and 95\% to 98\% of statements retain their full-panel class on average. Changes are almost entirely between core and supplemental. Dishwashers, with 15 raters per subset, are the least stable (90\% agreement): several statements lie near the task threshold and switch between task and non-task. Median confidence-interval widths increase by factors of 1.45 for relevance and 1.38 for importance, close to the $\sqrt{2}\approx1.41$ expected when halving the sample size.

\begin{table}[H]
\centering
\small
\setlength{\tabcolsep}{4pt}
\begin{threeparttable}
\caption{\textbf{Task classifications are stable when the rater panel is halved.} For each occupation, 200 random subsets of half its raters are drawn without replacement and the classification re-estimated. Counts cover the 202 statements retained after the relevance filter and are means across the 200 subsets. Raters shows full-panel $\to$ subset size. Agreement is the mean share of statements retaining their full-panel class. Suppl.\ = supplemental.}
\label{tab:tasklist-cert-subsample}
\begin{tabular*}{\linewidth}{@{\extracolsep{\fill}}lcccccccc@{}}
\toprule
 & & & \multicolumn{4}{c}{Mean count over subsets} & \\
\cmidrule(lr){4-7}
Occupation & Raters & Total & Non-tasks & Tasks & Core & Suppl. & Agreement \\
\midrule
Software Developers & 56 $\to$ 28 & 44 & 0.0 & 44.0 & 39.5 & 4.5 & 95\% \\
Lawyers & 69 $\to$ 34 & 32 & 0.0 & 32.0 & 28.0 & 4.0 & 97\% \\
Elementary School Teachers & 54 $\to$ 27 & 39 & 0.0 & 39.0 & 36.2 & 2.8 & 95\% \\
Emergency Medicine Physicians & 57 $\to$ 28 & 38 & 0.0 & 38.0 & 36.1 & 1.9 & 98\% \\
Personal Care Aides & 51 $\to$ 25 & 36 & 0.0 & 36.0 & 29.7 & 6.3 & 96\% \\
Dishwashers & 31 $\to$ 15 & 13 & 0.7 & 12.3 & 8.5 & 3.8 & 90\% \\
\bottomrule
\end{tabular*}

\end{threeparttable}
\end{table}

\section{\sonet Inventories by Occupation}\label{app:tasklists}

{\small
\setlength{\tabcolsep}{4pt}
\renewcommand{\arraystretch}{1.15}
\begin{longtable}{@{}>{\raggedright\arraybackslash}p{\dimexpr0.44\linewidth-1.5\tabcolsep\relax}>{\raggedright\arraybackslash}p{\dimexpr0.12\linewidth-1\tabcolsep\relax}>{\raggedright\arraybackslash}p{\dimexpr0.44\linewidth-1.5\tabcolsep\relax}@{}}
\caption{\textbf{Task statements for Dishwashers.} \onet{} tasks next to the \sonet{} statements related to them, followed by \onet{}-only tasks and \sonet{}-only tasks.}
\label{tab:tasklist-dishwashers}\\
\toprule
\onet{} task & Relation & \sonet{} statement \\
\midrule
\endfirsthead
\multicolumn{3}{@{}l}{\textit{Dishwashers (continued)}} \\
\toprule
\onet{} task & Relation & \sonet{} statement \\
\midrule
\endhead
\midrule
\multicolumn{3}{r@{}}{\footnotesize\textit{continued on next page}} \\
\endfoot
\bottomrule
\endlastfoot
\multicolumn{3}{@{}l}{\textbf{Matched tasks}} \\[2pt]
Wash dishes, glassware, flatware, pots, or pans, using dishwashers or by hand. & \textit{refined by} & Load dishes, glassware, flatware, and cookware into racks and run them through the dish machine. \\
 & \textit{refined by} & Retrieve soiled pots, pans, dishes, and utensils from kitchen work areas and bring them to the dishwashing area. \\
 & \textit{refined by} & Scrape food debris from dirty dishes, glassware, and cookware, then sort and pre-rinse them into racks before machine washing. \\
 & \textit{overlaps} & Hand wash cookware, pots, pans, and utensils, sanitizing them after cleaning. \\
\arrayrulecolor{black!15}\midrule\arrayrulecolor{black}
Place clean dishes, utensils, or cooking equipment in storage areas. & \textit{overlaps} & Dry and restock clean dishes, glassware, flatware, and cookware in their designated kitchen and service areas. \\
\arrayrulecolor{black!15}\midrule\arrayrulecolor{black}
Maintain kitchen work areas, equipment, or utensils in clean and orderly condition. & \textit{refined by} & Clean and sanitize food-preparation surfaces, countertops, walls, and kitchen equipment to keep cooking areas free of grease and contamination. \\
 & \textit{refined by} & Hand wash cookware, pots, pans, and utensils, sanitizing them after cleaning. \\
 & \textit{refined by} & Maintain the dish machine, sinks, drains, and surrounding work area throughout and between shifts. \\
 & \textit{refined by} & Remove trash and replace can liners in the kitchen, dish area, and dining room. \\
 & \textit{refined by} & Retrieve soiled pots, pans, dishes, and utensils from kitchen work areas and bring them to the dishwashing area. \\
\arrayrulecolor{black!15}\midrule\arrayrulecolor{black}
Stock supplies, such as food or utensils, in serving stations, cupboards, refrigerators, or salad bars. & \textit{overlaps} & Dry and restock clean dishes, glassware, flatware, and cookware in their designated kitchen and service areas. \\
 & \textit{overlaps} & Retrieve and redistribute supplies, ingredients, and utensils between on-site storage areas and kitchen or dining service stations. \\
\arrayrulecolor{black!15}\midrule\arrayrulecolor{black}
Sweep or scrub floors. & \textit{overlaps} & Sweep, scrub, and mop kitchen and dining area floors, placing wet-floor signs and squeegeeing away standing water. \\
\arrayrulecolor{black!15}\midrule\arrayrulecolor{black}
Sort and remove trash, placing it in designated pickup areas. & \textit{overlaps} & Remove trash and replace can liners in the kitchen, dish area, and dining room. \\
\arrayrulecolor{black!15}\midrule\arrayrulecolor{black}
Transfer supplies or equipment between storage and work areas, by hand or using hand trucks. & \textit{overlaps} & Retrieve and redistribute supplies, ingredients, and utensils between on-site storage areas and kitchen or dining service stations. \\
\arrayrulecolor{black!15}\midrule\arrayrulecolor{black}
Receive and store supplies. & \textit{overlaps} & Receive, unload, and store incoming deliveries of food, beverages, tableware, and cleaning supplies in designated storage areas. \\
\arrayrulecolor{black!15}\midrule\arrayrulecolor{black}
Load or unload trucks that deliver or pick up food or supplies. & \textit{overlaps} & Receive, unload, and store incoming deliveries of food, beverages, tableware, and cleaning supplies in designated storage areas. \\
\arrayrulecolor{black!15}\midrule\arrayrulecolor{black}
Clean and sanitize the dining area, including tables. & \textit{overlaps} & Clear, wipe, and reset dining tables and chairs between customers. \\
\midrule[0.8pt]
\multicolumn{3}{@{}l}{\textbf{\onet{}-only tasks} (no \sonet{} counterpart)} \\[2pt]
\multicolumn{3}{@{}p{0.94\linewidth}}{Clean garbage cans with water or steam.} \\
\multicolumn{3}{@{}p{0.94\linewidth}}{Clean or prepare various foods for cooking or serving.} \\
\multicolumn{3}{@{}p{0.94\linewidth}}{Set up banquet tables.} \\
\multicolumn{3}{@{}p{0.94\linewidth}}{Prepare and package individual place settings.} \\
\midrule[0.8pt]
\multicolumn{3}{@{}l}{\textbf{\sonet{}-only tasks} (no \onet{} counterpart)} \\[2pt]
\multicolumn{3}{@{}p{0.94\linewidth}}{Move chairs, tables, and other dining-area furniture to assist with cleaning, closing, or storage tasks, including stacking chairs at the end of the night.} \\
\end{longtable}
}

{\small
\setlength{\tabcolsep}{4pt}
\renewcommand{\arraystretch}{1.15}
\begin{longtable}{@{}>{\raggedright\arraybackslash}p{\dimexpr0.44\linewidth-1.5\tabcolsep\relax}>{\raggedright\arraybackslash}p{\dimexpr0.12\linewidth-1\tabcolsep\relax}>{\raggedright\arraybackslash}p{\dimexpr0.44\linewidth-1.5\tabcolsep\relax}@{}}
\caption{\textbf{Task statements for Elementary School Teachers.} \onet{} tasks next to the \sonet{} statements related to them, followed by \onet{}-only tasks and \sonet{}-only tasks.}\label{tab:tasklist-elementary}\\
\toprule
\onet{} task & Relation & \sonet{} statement \\
\midrule
\endfirsthead
\multicolumn{3}{@{}l}{\textit{Elementary School Teachers (continued)}} \\
\toprule
\onet{} task & Relation & \sonet{} statement \\
\midrule
\endhead
\midrule
\multicolumn{3}{r@{}}{\footnotesize\textit{continued on next page}} \\
\endfoot
\bottomrule
\endlastfoot
\multicolumn{3}{@{}l}{\textbf{Matched tasks}} \\[2pt]
Establish and enforce rules for behavior and procedures for maintaining order among the students. & \textit{overlaps} & Establish and enforce classroom rules, routines, and behavior expectations. \\
\arrayrulecolor{black!15}\midrule\arrayrulecolor{black}
Instruct students individually and in groups, using teaching methods such as lectures, discussions, and demonstrations. & \textit{refined by} & Assign independent, small-group, or computer-based activities to students. \\
 & \textit{refined by} & Monitor student understanding during lessons and adjust instruction in real time. \\
 & \textit{refined by} & Prepare students for standardized tests by reviewing content, practicing test questions, and discussing errors or areas of difficulty. \\
 & \textit{refined by} & Teach social-emotional skills, such as recognizing and managing emotions, demonstrating empathy and kindness, and solving interpersonal problems. \\
 & \textit{overlaps} & Teach daily lessons across core subjects, introducing concepts, modeling skills, and guiding independent practice. \\
 & \textit{overlaps} & Teach small-group and one-on-one lessons to reinforce or extend skills based on student need. \\
\arrayrulecolor{black!15}\midrule\arrayrulecolor{black}
Confer with parents or guardians, teachers, counselors, and administrators to resolve students' behavioral and academic problems. & \textit{overlaps} & Collaborate with teachers, specialists, counselors, and administrators to coordinate student support plans, accommodations, and intervention services. \\
 & \textit{overlaps} & Hold parent-teacher conferences to discuss student progress, strengths, and support needs with families. \\
\arrayrulecolor{black!15}\midrule\arrayrulecolor{black}
Provide a variety of materials and resources for children to explore, manipulate, and use, both in learning activities and in imaginative play. & \textit{overlaps} & Produce materials, such as slide decks, graphic organizers, or manipulatives, for lessons and classroom activities. \\
\arrayrulecolor{black!15}\midrule\arrayrulecolor{black}
Administer standardized ability and achievement tests, and interpret results to determine student strengths and needs. & \textit{overlaps} & Administer assessments, such as quizzes, exit tickets, or benchmark tests, to evaluate student learning and progress. \\
 & \textit{overlaps} & Analyze assessment data to place students for targeted instruction and intervention. \\
 & \textit{overlaps} & Analyze student performance data, assessment results, and classroom work to identify learning gaps, track progress, and determine next instructional steps. \\
\arrayrulecolor{black!15}\midrule\arrayrulecolor{black}
Maintain accurate and complete student records as required by laws, district policies, and administrative regulations. & \textit{overlaps} & Maintain student records, such as attendance logs, gradebooks, report cards, and portfolios. \\
\arrayrulecolor{black!15}\midrule\arrayrulecolor{black}
Organize and label materials and display students' work. & \textit{overlaps} & Set up, organize, and maintain the classroom environment, including displays and supplies. \\
\arrayrulecolor{black!15}\midrule\arrayrulecolor{black}
Meet with parents and guardians to discuss their children's progress and to determine priorities for their children and their resource needs. & \textit{overlaps} & Hold parent-teacher conferences to discuss student progress, strengths, and support needs with families. \\
\arrayrulecolor{black!15}\midrule\arrayrulecolor{black}
Observe and evaluate students' performance, behavior, social development, and physical health. & \textit{refined by} & Monitor student health and refer those feeling unwell to the school nurse. \\
\arrayrulecolor{black!15}\midrule\arrayrulecolor{black}
Prepare, administer, and grade tests and assignments to evaluate students' progress. & \textit{refined by} & Administer assessments, such as quizzes, exit tickets, or benchmark tests, to evaluate student learning and progress. \\
 & \textit{refined by} & Grade student work and provide written or verbal feedback on strengths, progress, and next steps. \\
 & \textit{overlaps} & Design classroom assessments, such as quizzes, projects, or unit tests, aligned with intended learning outcomes and content standards. \\
\arrayrulecolor{black!15}\midrule\arrayrulecolor{black}
Confer with other staff members to plan and schedule lessons promoting learning, following approved curricula. & \textit{refined by} & Plan intervention or enrichment lessons targeting prerequisite skills and unmastered content. \\
 & \textit{overlaps} & Meet with grade-level teammates to review student data, lesson pacing, and instructional plans. \\
 & \textit{overlaps} & Meet with grade-level teams to plan lessons and coordinate instruction. \\
 & \textit{overlaps} & Plan daily and weekly lessons across core subjects, aligned with state standards, pacing guides, and student assessment data. \\
\arrayrulecolor{black!15}\midrule\arrayrulecolor{black}
Attend professional meetings, educational conferences, and teacher training workshops to maintain and improve professional competence. & \textit{overlaps} & Attend professional development sessions, trainings, and professional learning communities to improve teaching practice. \\
\arrayrulecolor{black!15}\midrule\arrayrulecolor{black}
Plan and supervise class projects, field trips, visits by guest speakers or other experiential activities, and guide students in learning from those activities. & \textit{overlaps} & Coordinate field trips, performances, or other school activities and events such as open houses and family nights. \\
\arrayrulecolor{black!15}\midrule\arrayrulecolor{black}
Select, store, order, issue, and inventory classroom equipment, materials, and supplies. & \textit{overlaps} & Acquire books and supplies for classroom use, sourcing from second-hand stores, family donations, or grants. \\
 & \textit{overlaps} & Set up, organize, and maintain the classroom environment, including displays and supplies. \\
\arrayrulecolor{black!15}\midrule\arrayrulecolor{black}
Perform administrative duties, such as school library assistance, hall and cafeteria monitoring, and bus loading and unloading. & \textit{overlaps} & Supervise students in hallways, the cafeteria, recess, and bus lines throughout the school day. \\
\arrayrulecolor{black!15}\midrule\arrayrulecolor{black}
Prepare objectives and outlines for courses of study, following curriculum guidelines or requirements of states and schools. & \textit{overlaps} & Plan daily and weekly lessons across core subjects, aligned with state standards, pacing guides, and student assessment data. \\
\arrayrulecolor{black!15}\midrule\arrayrulecolor{black}
Meet with other professionals to discuss individual students' needs and progress. & \textit{overlaps} & Collaborate with teachers, specialists, counselors, and administrators to coordinate student support plans, accommodations, and intervention services. \\
 & \textit{overlaps} & Meet with grade-level teammates to review student data, lesson pacing, and instructional plans. \\
\arrayrulecolor{black!15}\midrule\arrayrulecolor{black}
Prepare reports on students and activities as required by administration. & \textit{overlaps} & Prepare intervention history documentation and committee reports to support referral and special education review decisions. \\
\arrayrulecolor{black!15}\midrule\arrayrulecolor{black}
Adapt teaching methods and instructional materials to meet students' varying needs and interests. & \textit{refined by} & Differentiate instruction with modified materials, accommodations, and structured language supports to meet varied student learning needs. \\
 & \textit{overlaps} & Monitor student understanding during lessons and adjust instruction in real time. \\
 & \textit{overlaps} & Teach small-group and one-on-one lessons to reinforce or extend skills based on student need. \\
\arrayrulecolor{black!15}\midrule\arrayrulecolor{black}
Prepare materials and classrooms for class activities. & \textit{overlaps} & Set up, organize, and maintain the classroom environment, including displays and supplies. \\
\arrayrulecolor{black!15}\midrule\arrayrulecolor{black}
Plan and conduct activities for a balanced program of instruction, demonstration, and work time that provides students with opportunities to observe, question, and investigate. & \textit{refined by} & Assign independent, small-group, or computer-based activities to students. \\
 & \textit{refined by} & Meet with grade-level teams to plan lessons and coordinate instruction. \\
 & \textit{refined by} & Monitor student understanding during lessons and adjust instruction in real time. \\
 & \textit{refined by} & Plan daily and weekly lessons across core subjects, aligned with state standards, pacing guides, and student assessment data. \\
 & \textit{refined by} & Plan intervention or enrichment lessons targeting prerequisite skills and unmastered content. \\
 & \textit{refined by} & Teach small-group and one-on-one lessons to reinforce or extend skills based on student need. \\
 & \textit{overlaps} & Teach daily lessons across core subjects, introducing concepts, modeling skills, and guiding independent practice. \\
\arrayrulecolor{black!15}\midrule\arrayrulecolor{black}
Assign and grade class work and homework. & \textit{refined by} & Assign independent, small-group, or computer-based activities to students. \\
 & \textit{refined by} & Grade student work and provide written or verbal feedback on strengths, progress, and next steps. \\
\arrayrulecolor{black!15}\midrule\arrayrulecolor{black}
Prepare and implement remedial programs for students requiring extra help. & \textit{refined by} & Assign independent, small-group, or computer-based activities to students. \\
 & \textit{overlaps} & Differentiate instruction with modified materials, accommodations, and structured language supports to meet varied student learning needs. \\
 & \textit{overlaps} & Plan intervention or enrichment lessons targeting prerequisite skills and unmastered content. \\
 & \textit{overlaps} & Teach small-group and one-on-one lessons to reinforce or extend skills based on student need. \\
\arrayrulecolor{black!15}\midrule\arrayrulecolor{black}
Attend staff meetings and serve on committees, as required. & \textit{overlaps} & Attend staff and faculty meetings and serve on school committees. \\
\arrayrulecolor{black!15}\midrule\arrayrulecolor{black}
Use computers, audio-visual aids, and other equipment and materials to supplement presentations. & \textit{overlaps} & Prepare and deliver presentations for faculty meetings or professional development sessions to support license renewal and ongoing educator training. \\
\midrule[0.8pt]
\multicolumn{3}{@{}l}{\textbf{\onet{}-only tasks} (no \sonet{} counterpart)} \\[2pt]
\multicolumn{3}{@{}p{0.94\linewidth}}{Read books to entire classes or small groups.} \\
\multicolumn{3}{@{}p{0.94\linewidth}}{Guide and counsel students with adjustment or academic problems or with special academic interests.} \\
\multicolumn{3}{@{}p{0.94\linewidth}}{Collaborate with other teachers and administrators in the development, evaluation, and revision of elementary school programs.} \\
\multicolumn{3}{@{}p{0.94\linewidth}}{Organize and lead activities designed to promote physical, mental, and social development, such as games, arts and crafts, music, and storytelling.} \\
\multicolumn{3}{@{}p{0.94\linewidth}}{Involve parent volunteers and older students in children's activities to facilitate involvement in focused, complex play.} \\
\multicolumn{3}{@{}p{0.94\linewidth}}{Supervise, evaluate, and plan assignments for teacher assistants and volunteers.} \\
\multicolumn{3}{@{}p{0.94\linewidth}}{Prepare students for later grades by encouraging them to explore learning opportunities and to persevere with challenging tasks.} \\
\multicolumn{3}{@{}p{0.94\linewidth}}{Sponsor extracurricular activities, such as clubs, student organizations, and academic contests.} \\
\multicolumn{3}{@{}p{0.94\linewidth}}{Prepare for assigned classes and show written evidence of preparation upon request of immediate supervisors.} \\
\multicolumn{3}{@{}p{0.94\linewidth}}{Establish clear objectives for all lessons, units, and projects and communicate those objectives to students.} \\
\multicolumn{3}{@{}p{0.94\linewidth}}{Enforce administration policies and rules governing students.} \\
\multicolumn{3}{@{}p{0.94\linewidth}}{Instruct and monitor students in the use and care of equipment and materials to prevent injuries and damage.} \\
\multicolumn{3}{@{}p{0.94\linewidth}}{Provide students with disabilities with assistive devices, supportive technology, and assistance accessing facilities, such as restrooms.} \\
\midrule[0.8pt]
\multicolumn{3}{@{}l}{\textbf{\sonet{}-only tasks} (no \onet{} counterpart)} \\[2pt]
\multicolumn{3}{@{}p{0.94\linewidth}}{Administer basic first aid, such as bandages, and help students calm down after minor incidents.} \\
\multicolumn{3}{@{}p{0.94\linewidth}}{Communicate with parents and families about student behavior and classroom updates through newsletters, emails, and calls.} \\
\multicolumn{3}{@{}p{0.94\linewidth}}{Complete teacher evaluation tasks, such as goal-setting reviews and student learning objective submissions, as required by school administration.} \\
\multicolumn{3}{@{}p{0.94\linewidth}}{Engage students and families in casual conversation during daily interactions or school events to develop relationships.} \\
\multicolumn{3}{@{}p{0.94\linewidth}}{Lead morning meetings to open the school day and build classroom community and routines.} \\
\multicolumn{3}{@{}p{0.94\linewidth}}{Mentor student teachers and less experienced colleagues by observing classrooms and attending model lessons.} \\
\multicolumn{3}{@{}p{0.94\linewidth}}{Prepare students for transitioning to the next grade by organizing end-of-year activities and closing out the classroom.} \\
\multicolumn{3}{@{}p{0.94\linewidth}}{Read and respond to emails from colleagues and school leaders about school updates, student support, and classroom logistics.} \\
\multicolumn{3}{@{}p{0.94\linewidth}}{Refer students for learning disability testing or additional evaluation when assessment data show persistent learning difficulties.} \\
\end{longtable}
}

{\small
\setlength{\tabcolsep}{4pt}
\renewcommand{\arraystretch}{1.15}
\begin{longtable}{@{}>{\raggedright\arraybackslash}p{\dimexpr0.44\linewidth-1.5\tabcolsep\relax}>{\raggedright\arraybackslash}p{\dimexpr0.12\linewidth-1\tabcolsep\relax}>{\raggedright\arraybackslash}p{\dimexpr0.44\linewidth-1.5\tabcolsep\relax}@{}}
\caption{\textbf{Task statements for Lawyers.} \onet{} tasks next to the \sonet{} statements related to them, followed by \onet{}-only tasks and \sonet{}-only tasks.}
\label{tab:tasklist-lawyers}\\
\toprule
\onet{} task & Relation & \sonet{} statement \\
\midrule
\endfirsthead
\multicolumn{3}{@{}l}{\textit{Lawyers (continued)}} \\
\toprule
\onet{} task & Relation & \sonet{} statement \\
\midrule
\endhead
\midrule
\multicolumn{3}{r@{}}{\footnotesize\textit{continued on next page}} \\
\endfoot
\bottomrule
\endlastfoot
\multicolumn{3}{@{}l}{\textbf{Matched tasks}} \\[2pt]
Advise clients concerning business transactions, claim liability, advisability of prosecuting or defending lawsuits, or legal rights and obligations. & \textit{overlaps} & Advise clients, executives, and internal teams on legal options, risks, and recommended courses of action. \\
\arrayrulecolor{black!15}\midrule\arrayrulecolor{black}
Analyze the probable outcomes of cases, using knowledge of legal precedents. & \textit{overlaps} & Analyze case facts, legal authorities, and records to assess viability, risks, damages, and litigation or settlement strategy. \\
 & \textit{overlaps} & Draft legal memoranda, opinion letters, summaries, and plain-language updates to explain legal analysis, case outcomes, or regulatory developments. \\
\arrayrulecolor{black!15}\midrule\arrayrulecolor{black}
Present and summarize cases to judges and juries. & \textit{overlaps} & Present legal arguments, evidence, and witness testimony at trials, hearings, and appeals before judges, juries, or administrative authorities. \\
\arrayrulecolor{black!15}\midrule\arrayrulecolor{black}
Evaluate findings and develop strategies and arguments in preparation for presentation of cases. & \textit{overlaps} & Advise clients, executives, and internal teams on legal options, risks, and recommended courses of action. \\
 & \textit{overlaps} & Analyze case facts, legal authorities, and records to assess viability, risks, damages, and litigation or settlement strategy. \\
 & \textit{overlaps} & Prepare arguments, exhibits, witnesses, and case materials for trials, hearings, depositions, and mediation sessions. \\
 & \textit{overlaps} & Present legal arguments, evidence, and witness testimony at trials, hearings, and appeals before judges, juries, or administrative authorities. \\
\arrayrulecolor{black!15}\midrule\arrayrulecolor{black}
Gather evidence to formulate defense or to initiate legal actions by such means as interviewing clients and witnesses to ascertain the facts of a case. & \textit{refined by} & Interview clients and other parties to gather facts, documents, and evidence for new and active matters. \\
\arrayrulecolor{black!15}\midrule\arrayrulecolor{black}
Represent clients in court or before government agencies. & \textit{refined by} & Communicate with courts, agencies, opposing counsel, and other parties on client matters to clear procedural obstacles and resolve delays. \\
 & \textit{refined by} & Draft and file motions, briefs, pleadings, complaints, and related court filings for active cases. \\
 & \textit{refined by} & Prepare arguments, exhibits, witnesses, and case materials for trials, hearings, depositions, and mediation sessions. \\
 & \textit{refined by} & Present legal arguments, evidence, and witness testimony at trials, hearings, and appeals before judges, juries, or administrative authorities. \\
\arrayrulecolor{black!15}\midrule\arrayrulecolor{black}
Examine legal data to determine advisability of defending or prosecuting lawsuit. & \textit{overlaps} & Analyze case facts, legal authorities, and records to assess viability, risks, damages, and litigation or settlement strategy. \\
 & \textit{overlaps} & Review potential cases and referrals for legal merit and fit with the firm's practice to decide whether to accept, refer to co-counsel, or return them to the client. \\
\arrayrulecolor{black!15}\midrule\arrayrulecolor{black}
Select jurors, argue motions, meet with judges, and question witnesses during the course of a trial. & \textit{overlaps} & Present legal arguments, evidence, and witness testimony at trials, hearings, and appeals before judges, juries, or administrative authorities. \\
\arrayrulecolor{black!15}\midrule\arrayrulecolor{black}
Present evidence to defend clients or prosecute defendants in criminal or civil litigation. & \textit{refined by} & Prepare arguments, exhibits, witnesses, and case materials for trials, hearings, depositions, and mediation sessions. \\
 & \textit{overlaps} & Present legal arguments, evidence, and witness testimony at trials, hearings, and appeals before judges, juries, or administrative authorities. \\
\arrayrulecolor{black!15}\midrule\arrayrulecolor{black}
Study Constitution, statutes, decisions, regulations, and ordinances of quasi-judicial bodies to determine ramifications for cases. & \textit{overlaps} & Monitor developments in legislation, regulation, and judicial decisions to stay current on changes affecting legal practice. \\
 & \textit{overlaps} & Research case law, statutes, regulations, and rules to support litigation, transactional, and regulatory matters. \\
\arrayrulecolor{black!15}\midrule\arrayrulecolor{black}
Prepare legal briefs and opinions, and file appeals in state and federal courts of appeal. & \textit{overlaps} & Draft and file motions, briefs, pleadings, complaints, and related court filings for active cases. \\
\arrayrulecolor{black!15}\midrule\arrayrulecolor{black}
Negotiate settlements of civil disputes. & \textit{refined by} & Negotiate settlements, payment arrangements, or other out-of-court agreements with opposing attorneys, insurance adjusters, regulators, or other parties on behalf of clients. \\
 & \textit{refined by} & Review proposed settlement terms with clients and obtain their approval before finalizing agreements. \\
\arrayrulecolor{black!15}\midrule\arrayrulecolor{black}
Confer with colleagues with specialties in appropriate areas of legal issue to establish and verify bases for legal proceedings. & \textit{overlaps} & Consult colleagues, co-counsel, and outside experts on legal analysis, case strategy, review methods, or specialized issues. \\
\arrayrulecolor{black!15}\midrule\arrayrulecolor{black}
Search for and examine public and other legal records to write opinions or establish ownership. & \textit{overlaps} & Research case law, statutes, regulations, and rules to support litigation, transactional, and regulatory matters. \\
\arrayrulecolor{black!15}\midrule\arrayrulecolor{black}
Supervise legal assistants. & \textit{overlaps} & Supervise and train paralegals or legal assistants by assigning and reviewing casework tasks. \\
\arrayrulecolor{black!15}\midrule\arrayrulecolor{black}
Perform administrative and management functions related to the practice of law. & \textit{refined by} & Check legal citations against source documents and review executed court-required forms for accuracy. \\
\arrayrulecolor{black!15}\midrule\arrayrulecolor{black}
Help develop federal and state programs, draft and interpret laws and legislation, and establish enforcement procedures. & \textit{overlaps} & Draft and revise statutes, regulations, court policies, and organizational policy memoranda to reflect legal or operational changes. \\
 & \textit{overlaps} & Review proposed legislation, draft regulations, and statutory language from partner organizations to identify required revisions or agency response. \\
\arrayrulecolor{black!15}\midrule\arrayrulecolor{black}
Prepare, draft, and review legal documents, such as wills, deeds, patent applications, mortgages, leases, and contracts. & \textit{refined by} & Draft written discovery requests, such as interrogatories, requests for admissions, or requests for production. \\
 & \textit{refined by} & Review and revise legal drafts and AI-generated legal content for accuracy, compliance, and supporting authority before filing or circulation. \\
 & \textit{overlaps} & Draft and revise statutes, regulations, court policies, and organizational policy memoranda to reflect legal or operational changes. \\
 & \textit{overlaps} & Draft legal documents for client matters, such as contracts, estate planning instruments, corporate governance records, or real estate agreements. \\
\arrayrulecolor{black!15}\midrule\arrayrulecolor{black}
Negotiate contractual agreements. & \textit{refined by} & Negotiate settlements, payment arrangements, or other out-of-court agreements with opposing attorneys, insurance adjusters, regulators, or other parties on behalf of clients. \\
 & \textit{refined by} & Review proposed settlement terms with clients and obtain their approval before finalizing agreements. \\
 & \textit{overlaps} & Negotiate contract terms and mark up agreements to reflect legal and business positions. \\
\midrule[0.8pt]
\multicolumn{3}{@{}l}{\textbf{\onet{}-only tasks} (no \sonet{} counterpart)} \\[2pt]
\multicolumn{3}{@{}p{0.94\linewidth}}{Interpret laws, rulings and regulations for individuals and businesses.} \\
\multicolumn{3}{@{}p{0.94\linewidth}}{Act as agent, trustee, guardian, or executor for businesses or individuals.} \\
\multicolumn{3}{@{}p{0.94\linewidth}}{Probate wills and represent and advise executors and administrators of estates.} \\
\midrule[0.8pt]
\multicolumn{3}{@{}l}{\textbf{\sonet{}-only tasks} (no \onet{} counterpart)} \\[2pt]
\multicolumn{3}{@{}p{0.94\linewidth}}{Approve staff-drafted financial, operational, and compliance reports and recurring filings before they are submitted to oversight agencies.} \\
\multicolumn{3}{@{}p{0.94\linewidth}}{Complete continuing legal education and professional development training.} \\
\multicolumn{3}{@{}p{0.94\linewidth}}{Deliver legal training to prosecutors, law enforcement officers, and non-legal audiences on investigative procedures, legal changes, and compliance topics.} \\
\multicolumn{3}{@{}p{0.94\linewidth}}{Develop legal templates, precedents, and playbooks from past contracts and current legal or business needs.} \\
\multicolumn{3}{@{}p{0.94\linewidth}}{Exchange and produce documents with opposing counsel during pretrial discovery.} \\
\multicolumn{3}{@{}p{0.94\linewidth}}{Prepare and submit document packets, written responses, and corrective action plans in response to government examinations and audits.} \\
\multicolumn{3}{@{}p{0.94\linewidth}}{Prepare and take depositions of fact and expert witnesses to develop the case record.} \\
\multicolumn{3}{@{}p{0.94\linewidth}}{Refer clients to accountants, other legal organizations, or external service providers when their needs fall outside the firm's scope.} \\
\multicolumn{3}{@{}p{0.94\linewidth}}{Review and respond to discovery requests served on clients, including document review for production.} \\
\multicolumn{3}{@{}p{0.94\linewidth}}{Update clients on case status, procedural next steps, and hearing or arbitration outcomes.} \\
\end{longtable}
}

{\small
\setlength{\tabcolsep}{4pt}
\renewcommand{\arraystretch}{1.15}
\begin{longtable}{@{}>{\raggedright\arraybackslash}p{\dimexpr0.44\linewidth-1.5\tabcolsep\relax}>{\raggedright\arraybackslash}p{\dimexpr0.12\linewidth-1\tabcolsep\relax}>{\raggedright\arraybackslash}p{\dimexpr0.44\linewidth-1.5\tabcolsep\relax}@{}}
\caption{\textbf{Task statements for Personal Care Aides.} \onet{} tasks next to the \sonet{} statements related to them, followed by \onet{}-only tasks and \sonet{}-only tasks.}
\label{tab:tasklist-personal}\\
\toprule
\onet{} task & Relation & \sonet{} statement \\
\midrule
\endfirsthead
\multicolumn{3}{@{}l}{\textit{Personal Care Aides (continued)}} \\
\toprule
\onet{} task & Relation & \sonet{} statement \\
\midrule
\endhead
\midrule
\multicolumn{3}{r@{}}{\footnotesize\textit{continued on next page}} \\
\endfoot
\bottomrule
\endlastfoot
\multicolumn{3}{@{}l}{\textbf{Matched tasks}} \\[2pt]
Perform healthcare-related tasks, such as monitoring vital signs and medication, under the direction of registered nurses or physiotherapists. & \textit{refined by} & Administer prescribed medications to clients at scheduled times, recording doses and responses in their charts. \\
 & \textit{refined by} & Set out doses and prompt clients to self-administer medications on schedule, following their care plan. \\
\arrayrulecolor{black!15}\midrule\arrayrulecolor{black}
Administer bedside or personal care, such as ambulation or personal hygiene assistance. & \textit{refined by} & Provide toileting assistance and incontinence care, including changing briefs and soiled bedding. \\
 & \textit{overlaps} & Assist clients with bathing, grooming, and dressing during daily personal care routines. \\
 & \textit{overlaps} & Assist clients with walking, transfers, and repositioning, using mobility aids such as gait belts and ceiling lifts. \\
\arrayrulecolor{black!15}\midrule\arrayrulecolor{black}
Prepare and maintain records of client progress and services performed, reporting changes in client condition to manager or supervisor. & \textit{overlaps} & Communicate observed changes in clients' condition, needs, or safety concerns to supervisors, family members, or care team members. \\
 & \textit{overlaps} & Document care provided, client observations, and completed tasks in charts and shift notes after each visit or shift. \\
\arrayrulecolor{black!15}\midrule\arrayrulecolor{black}
Perform housekeeping duties, such as cooking, cleaning, washing clothes or dishes, or running errands. & \textit{refined by} & Clean and arrange clients' homes, including floors, kitchens, bathrooms, and laundry. \\
 & \textit{refined by} & Run errands on behalf of clients, such as grocery shopping or picking up medications and household supplies. \\
\arrayrulecolor{black!15}\midrule\arrayrulecolor{black}
Care for individuals or families during periods of incapacitation, family disruption, or convalescence, providing companionship, personal care, or help in adjusting to new lifestyles. & \textit{refined by} & Assist clients with bathing, grooming, and dressing during daily personal care routines. \\
 & \textit{refined by} & Assist clients with walking, transfers, and repositioning, using mobility aids such as gait belts and ceiling lifts. \\
 & \textit{refined by} & Confirm that clients have eaten, taken their medications, and need nothing else before ending a visit. \\
 & \textit{refined by} & Greet clients and assess their communication, health, and daily care needs at the start of each visit. \\
 & \textit{refined by} & Listen to clients and respond to their everyday requests and needs during care interactions. \\
 & \textit{refined by} & Provide companionship to clients through conversation, games, walks, or shared leisure activities such as music, crafts, or television. \\
 & \textit{refined by} & Provide toileting assistance and incontinence care, including changing briefs and soiled bedding. \\
 & \textit{overlaps} & Feed clients or assist them with eating and drinking during meals and snacks, following any dietary restrictions. \\
\arrayrulecolor{black!15}\midrule\arrayrulecolor{black}
Instruct or advise clients on issues, such as household cleanliness, utilities, hygiene, nutrition, or infant care. & \textit{overlaps} & Teach clients daily living skills, such as personal hygiene, household tasks, or budgeting, through guided practice and repetition. \\
\arrayrulecolor{black!15}\midrule\arrayrulecolor{black}
Plan, shop for, or prepare nutritious meals or assist families in planning, shopping for, or preparing nutritious meals. & \textit{overlaps} & Prepare meals and snacks for clients, including modified textures or diet-specific foods to meet individual nutritional needs. \\
 & \textit{overlaps} & Run errands on behalf of clients, such as grocery shopping or picking up medications and household supplies. \\
\arrayrulecolor{black!15}\midrule\arrayrulecolor{black}
Transport clients to locations outside the home, such as to physicians' offices or on outings, using a motor vehicle. & \textit{overlaps} & Transport clients by vehicle to appointments, stores, or community activities. \\
\arrayrulecolor{black!15}\midrule\arrayrulecolor{black}
Provide clients with communication assistance, typing their correspondence or obtaining information for them. & \textit{overlaps} & Support clients' communication skills, using conversation, augmentative communication devices, or mood and emotion boards. \\
\midrule[0.8pt]
\multicolumn{3}{@{}l}{\textbf{\onet{}-only tasks} (no \sonet{} counterpart)} \\[2pt]
\multicolumn{3}{@{}p{0.94\linewidth}}{Participate in case reviews, consulting with the team caring for the client, to evaluate the client's needs and plan for continuing services.} \\
\multicolumn{3}{@{}p{0.94\linewidth}}{Train family members to provide bedside care.} \\
\midrule[0.8pt]
\multicolumn{3}{@{}l}{\textbf{\sonet{}-only tasks} (no \onet{} counterpart)} \\[2pt]
\multicolumn{3}{@{}p{0.94\linewidth}}{Accompany clients to appointments, outings, or community activities to provide support and advocacy during visits.} \\
\multicolumn{3}{@{}p{0.94\linewidth}}{Arrange specialized training for clients with individual care needs.} \\
\multicolumn{3}{@{}p{0.94\linewidth}}{Assist clients with prescribed exercises, such as range-of-motion or speech therapy routines.} \\
\multicolumn{3}{@{}p{0.94\linewidth}}{Care for clients' pets during home visits, such as feeding or cleaning up after animals.} \\
\multicolumn{3}{@{}p{0.94\linewidth}}{Complete required safety training, refresher courses, and emergency drills with clients and staff.} \\
\multicolumn{3}{@{}p{0.94\linewidth}}{Connect clients with community resources or covered care providers.} \\
\multicolumn{3}{@{}p{0.94\linewidth}}{Develop individualized care plans for clients, incorporating behavioral, health, nutritional, and financial goals based on client preferences and needs.} \\
\multicolumn{3}{@{}p{0.94\linewidth}}{Follow infection control and emergency safety procedures during client care.} \\
\multicolumn{3}{@{}p{0.94\linewidth}}{Maintain care supplies and medication to support uninterrupted daily health routines.} \\
\multicolumn{3}{@{}p{0.94\linewidth}}{Observe clients throughout care shifts for changes in condition, mobility, behavior, or safety, such as altered gait, skin breakdown, or mood shifts.} \\
\multicolumn{3}{@{}p{0.94\linewidth}}{Perform catheter, ostomy, or feeding tube care for clients during scheduled care visits.} \\
\multicolumn{3}{@{}p{0.94\linewidth}}{Plan daily schedules and activity options for clients based on their interests, sensory needs, and available resources.} \\
\multicolumn{3}{@{}p{0.94\linewidth}}{Redirect clients when they become frustrated or behave unacceptably.} \\
\multicolumn{3}{@{}p{0.94\linewidth}}{Respond to medical emergencies, such as falls or injuries, providing first aid and escalating to nursing staff or first responders.} \\
\multicolumn{3}{@{}p{0.94\linewidth}}{Review care plans, supply inventories, and client schedules before starting each visit.} \\
\multicolumn{3}{@{}p{0.94\linewidth}}{Schedule transportation for client appointments or follow-up visits.} \\
\multicolumn{3}{@{}p{0.94\linewidth}}{Train staff on person-centered care techniques, such as safe transfers, positioning, and dignified assistance with daily routines.} \\
\multicolumn{3}{@{}p{0.94\linewidth}}{Work through homework and academic materials with school-age clients, setting up a suitable workspace and removing distractions.} \\
\end{longtable}
}

{\small
\setlength{\tabcolsep}{4pt}
\renewcommand{\arraystretch}{1.15}
\begin{longtable}{@{}>{\raggedright\arraybackslash}p{\dimexpr0.44\linewidth-1.5\tabcolsep\relax}>{\raggedright\arraybackslash}p{\dimexpr0.12\linewidth-1\tabcolsep\relax}>{\raggedright\arraybackslash}p{\dimexpr0.44\linewidth-1.5\tabcolsep\relax}@{}}
\caption{\textbf{Task statements for Software Developers.} \onet{} tasks next to the \sonet{} statements related to them, followed by \onet{}-only tasks and \sonet{}-only tasks.}\label{tab:tasklist-software}\\
\toprule
\onet{} task & Relation & \sonet{} statement \\
\midrule
\endfirsthead
\multicolumn{3}{@{}l}{\textit{Software Developers (continued)}} \\
\toprule
\onet{} task & Relation & \sonet{} statement \\
\midrule
\endhead
\midrule
\multicolumn{3}{r@{}}{\footnotesize\textit{continued on next page}} \\
\endfoot
\bottomrule
\endlastfoot
\multicolumn{3}{@{}l}{\textbf{Matched tasks}} \\[2pt]
Analyze information to determine, recommend, and plan installation of a new system or modification of an existing system. & \textit{overlaps} & Research new technologies, design patterns, and implementation approaches to inform planned software work. \\
\arrayrulecolor{black!15}\midrule\arrayrulecolor{black}
Analyze user needs and software requirements to determine feasibility of design within time and cost constraints. & \textit{overlaps} & Estimate implementation effort, technical risks, and timelines for planned features and projects. \\
 & \textit{overlaps} & Gather, clarify, and document business requirements, acceptance criteria, and project scope with clients, product owners, and other stakeholders. \\
\arrayrulecolor{black!15}\midrule\arrayrulecolor{black}
Confer with systems analysts, engineers, programmers and others to design systems and to obtain information on project limitations and capabilities, performance requirements and interfaces. & \textit{overlaps} & Advise engineers, product managers, and technical leaders on design choices, implementation approaches, and engineering trade-offs before or during development. \\
 & \textit{overlaps} & Review technical designs, implementation approaches, and solution options with engineers and other stakeholders before development. \\
\arrayrulecolor{black!15}\midrule\arrayrulecolor{black}
Consult with customers or other departments on project status, proposals, or technical issues, such as software system design or maintenance. & \textit{overlaps} & Advise engineers, product managers, and technical leaders on design choices, implementation approaches, and engineering trade-offs before or during development. \\
 & \textit{overlaps} & Present proposed designs, plans, acceptance criteria, or requests for comment to managers, clients, or other teams for approval before development proceeds. \\
 & \textit{overlaps} & Review technical designs, implementation approaches, and solution options with engineers and other stakeholders before development. \\
\arrayrulecolor{black!15}\midrule\arrayrulecolor{black}
Design, develop and modify software systems, using scientific analysis and mathematical models to predict and measure outcomes and consequences of design. & \textit{refined by} & Decompose approved features and product requirements into technical implementation tasks for development teams. \\
 & \textit{refined by} & Design backend software architecture, data structures, or application programming interfaces for new features and systems. \\
 & \textit{refined by} & Optimize application code and systems to reduce latency, resource use, and operating costs. \\
 & \textit{refined by} & Refactor code to remove duplication, consolidate shared logic, and separate concerns across the codebase. \\
 & \textit{refined by} & Research new technologies, design patterns, and implementation approaches to inform planned software work. \\
 & \textit{refined by} & Write application code for new features, backend services, or application programming interfaces. \\
\arrayrulecolor{black!15}\midrule\arrayrulecolor{black}
Develop or direct software system testing or validation procedures, programming, or documentation. & \textit{refined by} & Define test coverage, test parameters, and manual test scenarios for software releases in collaboration with quality assurance teams. \\
 & \textit{refined by} & Test software builds against functional, integration, accessibility, or acceptance criteria across development, staging, or production environments. \\
 & \textit{refined by} & Write automated tests for new features, backend services, or existing code paths. \\
\arrayrulecolor{black!15}\midrule\arrayrulecolor{black}
Modify existing software to correct errors, adapt it to new hardware, or upgrade interfaces and improve performance. & \textit{refined by} & Refactor code to remove duplication, consolidate shared logic, and separate concerns across the codebase. \\
 & \textit{overlaps} & Fix software bugs in application code, game features, or production systems. \\
 & \textit{overlaps} & Migrate or upgrade existing applications, platforms, and architecture to current technology standards. \\
 & \textit{overlaps} & Optimize application code and systems to reduce latency, resource use, and operating costs. \\
\arrayrulecolor{black!15}\midrule\arrayrulecolor{black}
Monitor functioning of equipment to ensure system operates in conformance with specifications. & \textit{overlaps} & Monitor production systems, logs, and performance metrics after deployment to detect errors, regressions, and reliability issues. \\
\arrayrulecolor{black!15}\midrule\arrayrulecolor{black}
Prepare reports or correspondence concerning project specifications, activities, or status. & \textit{overlaps} & Document experiment results and performance findings for product partners, engineers, and other stakeholders. \\
 & \textit{overlaps} & Report progress, risks, and blockers to team members, managers, and other stakeholders in stand-up meetings or written updates. \\
\arrayrulecolor{black!15}\midrule\arrayrulecolor{black}
Supervise the work of programmers, technologists and technicians and other engineering and scientific personnel. & \textit{refined by} & Evaluate team members' performance using code quantity and quality metrics. \\
 & \textit{refined by} & Mentor junior developers and engineers on coding practices, debugging, and technical problem-solving. \\
\midrule[0.8pt]
\multicolumn{3}{@{}l}{\textbf{\onet{}-only tasks} (no \sonet{} counterpart)} \\[2pt]
\multicolumn{3}{@{}p{0.94\linewidth}}{Store, retrieve, and manipulate data for analysis of system capabilities and requirements.} \\
\multicolumn{3}{@{}p{0.94\linewidth}}{Confer with data processing or project managers to obtain information on limitations or capabilities for data processing projects.} \\
\multicolumn{3}{@{}p{0.94\linewidth}}{Coordinate installation of software system.} \\
\multicolumn{3}{@{}p{0.94\linewidth}}{Determine system performance standards.} \\
\multicolumn{3}{@{}p{0.94\linewidth}}{Obtain and evaluate information on factors such as reporting formats required, costs, or security needs to determine hardware configuration.} \\
\multicolumn{3}{@{}p{0.94\linewidth}}{Supervise and assign work to programmers, designers, technologists, technicians, or other engineering or scientific personnel.} \\
\multicolumn{3}{@{}p{0.94\linewidth}}{Train users to use new or modified equipment.} \\
\midrule[0.8pt]
\multicolumn{3}{@{}l}{\textbf{\sonet{}-only tasks} (no \onet{} counterpart)} \\[2pt]
\multicolumn{3}{@{}p{0.94\linewidth}}{Approve software releases after reviewing test results, launch checklists, integration health, and rollback readiness.} \\
\multicolumn{3}{@{}p{0.94\linewidth}}{Build and package software release images for deployment.} \\
\multicolumn{3}{@{}p{0.94\linewidth}}{Build and troubleshoot continuous integration and continuous delivery pipelines, using source control workflows and automation scripts, to manage software version releases.} \\
\multicolumn{3}{@{}p{0.94\linewidth}}{Build data ingestion and processing pipelines to move, clean, chunk, and index content for search and retrieval systems.} \\
\multicolumn{3}{@{}p{0.94\linewidth}}{Define evaluation datasets, acceptance criteria, and development rubrics for artificial intelligence model tasks.} \\
\multicolumn{3}{@{}p{0.94\linewidth}}{Deploy application changes to staging or production environments.} \\
\multicolumn{3}{@{}p{0.94\linewidth}}{Design prompts, retrieval logic, and context pipelines for artificial intelligence applications based on feedback and evaluation.} \\
\multicolumn{3}{@{}p{0.94\linewidth}}{Diagnose software bugs and production incidents to identify root causes and estimate fix scope.} \\
\multicolumn{3}{@{}p{0.94\linewidth}}{Document bug reports, incident postmortems, model failure cases, and internal records of technical decisions and follow-up work.} \\
\multicolumn{3}{@{}p{0.94\linewidth}}{Draft and revise pull requests for code changes based on review feedback.} \\
\multicolumn{3}{@{}p{0.94\linewidth}}{Escalate unresolved engineering blockers, approval gaps, and recurring model failure risks to project leads or partner teams.} \\
\multicolumn{3}{@{}p{0.94\linewidth}}{Evaluate artificial intelligence model outputs for instruction following, correctness, and failure patterns across prompt or model variants.} \\
\multicolumn{3}{@{}p{0.94\linewidth}}{Gather user feedback on bugs, feature requests, and usage patterns to guide software fixes and enhancements.} \\
\multicolumn{3}{@{}p{0.94\linewidth}}{Hand off completed features or production changes to quality assurance or production support teams.} \\
\multicolumn{3}{@{}p{0.94\linewidth}}{Integrate external services such as language models into backend systems and artificial intelligence agent workflows.} \\
\multicolumn{3}{@{}p{0.94\linewidth}}{Merge approved code changes into the shared codebase.} \\
\multicolumn{3}{@{}p{0.94\linewidth}}{Plan and prioritize software development work, including sprint goals, backlog items, bug fixes, and quarterly projects.} \\
\multicolumn{3}{@{}p{0.94\linewidth}}{Plan and schedule production releases, including deployment timelines and sprint-based release dates.} \\
\multicolumn{3}{@{}p{0.94\linewidth}}{Present completed work, feature ideas, and process plans to product owners, leadership, or other teams.} \\
\multicolumn{3}{@{}p{0.94\linewidth}}{Provision and configure application environments, developer workspaces, cloud storage, and messaging queues.} \\
\multicolumn{3}{@{}p{0.94\linewidth}}{Review code changes for correctness, readability, security, or maintainability, and provide feedback to other developers.} \\
\multicolumn{3}{@{}p{0.94\linewidth}}{Triage, troubleshoot, and route production incidents and service issues to restore systems and resolve customer-impacting failures.} \\
\multicolumn{3}{@{}p{0.94\linewidth}}{Write and revise technical design documents, such as architecture diagrams, decision records, and implementation plans.} \\
\end{longtable}
}

{\small
\setlength{\tabcolsep}{4pt}
\renewcommand{\arraystretch}{1.15}
\begin{longtable}{@{}>{\raggedright\arraybackslash}p{\dimexpr0.44\linewidth-1.5\tabcolsep\relax}>{\raggedright\arraybackslash}p{\dimexpr0.12\linewidth-1\tabcolsep\relax}>{\raggedright\arraybackslash}p{\dimexpr0.44\linewidth-1.5\tabcolsep\relax}@{}}
\caption{\textbf{Task statements for Emergency Medicine Physicians.} \onet{} tasks next to the \sonet{} statements related to them, followed by \onet{}-only tasks and \sonet{}-only tasks.}
\label{tab:tasklist-emergency}\\
\toprule
\onet{} task & Relation & \sonet{} statement \\
\midrule
\endfirsthead
\multicolumn{3}{@{}l}{\textit{Emergency Medicine Physicians (continued)}} \\
\toprule
\onet{} task & Relation & \sonet{} statement \\
\midrule
\endhead
\midrule
\multicolumn{3}{r@{}}{\footnotesize\textit{continued on next page}} \\
\endfoot
\bottomrule
\endlastfoot
\multicolumn{3}{@{}l}{\textbf{Matched tasks}} \\[2pt]
Analyze records, examination information, or test results to diagnose medical conditions. & \textit{overlaps} & Develop and revise differential diagnoses for emergency department patients to guide workup and rule out life-threatening conditions. \\
 & \textit{overlaps} & Evaluate emergency department patients through histories, physical examinations, and chart review. \\
 & \textit{overlaps} & Interpret laboratory results, imaging studies, and electrocardiograms to guide diagnosis and clinical decision-making for emergency department patients. \\
 & \textit{overlaps} & Reassess emergency patients after treatment or test results to update diagnoses, adjust care plans, and determine next steps. \\
\arrayrulecolor{black!15}\midrule\arrayrulecolor{black}
Assess patients' pain levels or sedation requirements. & \textit{overlaps} & Administer procedural sedation to patients undergoing reductions or other painful bedside procedures. \\
\arrayrulecolor{black!15}\midrule\arrayrulecolor{black}
Collect and record patient information, such as medical history or examination results, in electronic or handwritten medical records. & \textit{overlaps} & Document patient encounters in medical records, including histories, examination findings, and medical decision-making. \\
\arrayrulecolor{black!15}\midrule\arrayrulecolor{black}
Communicate likely outcomes of medical diseases or traumatic conditions to patients or their representatives. & \textit{overlaps} & Discuss goals of care, treatment preferences, and resuscitation decisions with patients, families, or surrogates. \\
 & \textit{overlaps} & Explain diagnoses, test results, and care plans to patients and families, and answer their questions about treatment options and next steps. \\
\arrayrulecolor{black!15}\midrule\arrayrulecolor{black}
Conduct primary patient assessments that include information from prior medical care. & \textit{overlaps} & Evaluate emergency department patients through histories, physical examinations, and chart review. \\
\arrayrulecolor{black!15}\midrule\arrayrulecolor{black}
Consult with hospitalists and other professionals, such as social workers, regarding patients' hospital admission, continued observation, transition of care, or discharge. & \textit{overlaps} & Consult specialists, hospitalists, or primary care physicians about emergency department patient evaluation and management. \\
 & \textit{overlaps} & Coordinate with specialists, hospitalists, and admitting teams to arrange hospital admissions, observation status, or inpatient handoffs for emergency department patients. \\
\arrayrulecolor{black!15}\midrule\arrayrulecolor{black}
Discuss patients' treatment plans with physicians and other medical professionals. & \textit{overlaps} & Communicate patient status, care plans, and orders with nurses and other emergency department staff. \\
 & \textit{overlaps} & Consult specialists, hospitalists, or primary care physicians about emergency department patient evaluation and management. \\
\arrayrulecolor{black!15}\midrule\arrayrulecolor{black}
Evaluate patients' vital signs or laboratory data to determine emergency intervention needs and priority of treatment. & \textit{overlaps} & Evaluate emergency department patients through histories, physical examinations, and chart review. \\
 & \textit{overlaps} & Interpret laboratory results, imaging studies, and electrocardiograms to guide diagnosis and clinical decision-making for emergency department patients. \\
 & \textit{overlaps} & Reassess emergency patients after treatment or test results to update diagnoses, adjust care plans, and determine next steps. \\
 & \textit{overlaps} & Triage emergency department patients to assess acuity, identify life-threatening conditions, and prioritize the order of care. \\
\arrayrulecolor{black!15}\midrule\arrayrulecolor{black}
Monitor patients' conditions, and reevaluate treatments, as necessary. & \textit{overlaps} & Determine whether to admit, discharge, transfer, or observe patients based on their condition and response to treatment. \\
 & \textit{overlaps} & Reassess emergency patients after treatment or test results to update diagnoses, adjust care plans, and determine next steps. \\
\arrayrulecolor{black!15}\midrule\arrayrulecolor{black}
Perform emergency resuscitations on patients. & \textit{refined by} & Assist nurses and other clinical staff with physical tasks during bedside emergency care. \\
 & \textit{overlaps} & Lead resuscitations of critically ill or cardiac arrest patients, directing team roles, airway management, and life-saving interventions such as defibrillation, intubation, or chest compressions. \\
 & \textit{overlaps} & Respond to medical emergencies or resuscitation calls in other areas of the hospital. \\
 & \textit{overlaps} & Treat emergency department patients with medications, fluids, and other bedside interventions for acute illnesses and injuries. \\
\arrayrulecolor{black!15}\midrule\arrayrulecolor{black}
Perform such medical procedures as emergent cricothyrotomy, endotracheal intubation, and emergency thoracotomy. & \textit{overlaps} & Lead resuscitations of critically ill or cardiac arrest patients, directing team roles, airway management, and life-saving interventions such as defibrillation, intubation, or chest compressions. \\
 & \textit{overlaps} & Respond to medical emergencies or resuscitation calls in other areas of the hospital. \\
\arrayrulecolor{black!15}\midrule\arrayrulecolor{black}
Refer patients to specialists or other practitioners. & \textit{overlaps} & Escalate critically ill patients to intensive care or surgical teams in coordination with hospitalists or intensivists. \\
\arrayrulecolor{black!15}\midrule\arrayrulecolor{black}
Select and prescribe medications to address patient needs. & \textit{overlaps} & Order diagnostic tests and medications for emergency department patients. \\
 & \textit{overlaps} & Treat emergency department patients with medications, fluids, and other bedside interventions for acute illnesses and injuries. \\
\arrayrulecolor{black!15}\midrule\arrayrulecolor{black}
Select, request, perform, or interpret diagnostic procedures, such as laboratory tests, electrocardiograms, emergency ultrasounds, and radiographs. & \textit{refined by} & Interpret laboratory results, imaging studies, and electrocardiograms to guide diagnosis and clinical decision-making for emergency department patients. \\
 & \textit{refined by} & Order diagnostic tests and medications for emergency department patients. \\
 & \textit{refined by} & Perform bedside ultrasound to diagnose urgent conditions and guide procedures. \\
\arrayrulecolor{black!15}\midrule\arrayrulecolor{black}
Stabilize patients in critical condition. & \textit{overlaps} & Lead resuscitations of critically ill or cardiac arrest patients, directing team roles, airway management, and life-saving interventions such as defibrillation, intubation, or chest compressions. \\
 & \textit{overlaps} & Treat emergency department patients with medications, fluids, and other bedside interventions for acute illnesses and injuries. \\
\arrayrulecolor{black!15}\midrule\arrayrulecolor{black}
Direct and coordinate activities of nurses, assistants, specialists, residents, and other medical staff. & \textit{refined by} & Coordinate with specialists, hospitalists, and admitting teams to arrange hospital admissions, observation status, or inpatient handoffs for emergency department patients. \\
 & \textit{refined by} & Lead resuscitations of critically ill or cardiac arrest patients, directing team roles, airway management, and life-saving interventions such as defibrillation, intubation, or chest compressions. \\
 & \textit{refined by} & Supervise residents, physician assistants, and nurse practitioners during emergency department patient care. \\
\arrayrulecolor{black!15}\midrule\arrayrulecolor{black}
Consult and direct other medical personnel on patient care. & \textit{refined by} & Consult specialists, hospitalists, or primary care physicians about emergency department patient evaluation and management. \\
 & \textit{refined by} & Escalate critically ill patients to intensive care or surgical teams in coordination with hospitalists or intensivists. \\
 & \textit{refined by} & Supervise residents, physician assistants, and nurse practitioners during emergency department patient care. \\
 & \textit{overlaps} & Communicate patient status, care plans, and orders with nurses and other emergency department staff. \\
 & \textit{overlaps} & Lead resuscitations of critically ill or cardiac arrest patients, directing team roles, airway management, and life-saving interventions such as defibrillation, intubation, or chest compressions. \\
\midrule[0.8pt]
\multicolumn{3}{@{}l}{\textbf{\onet{}-only tasks} (no \sonet{} counterpart)} \\[2pt]
\multicolumn{3}{@{}p{0.94\linewidth}}{Identify factors that may affect patient management, such as age, gender, barriers to communication, and underlying disease.} \\
\multicolumn{3}{@{}p{0.94\linewidth}}{Process patient transfers to and from other hospitals.} \\
\midrule[0.8pt]
\multicolumn{3}{@{}l}{\textbf{\sonet{}-only tasks} (no \onet{} counterpart)} \\[2pt]
\multicolumn{3}{@{}p{0.94\linewidth}}{Activate emergency response pathways for time-sensitive conditions such as stroke, cardiac arrest, or sepsis.} \\
\multicolumn{3}{@{}p{0.94\linewidth}}{Attend emergency department, committee, and multidisciplinary meetings on operations, clinical care, and quality improvement.} \\
\multicolumn{3}{@{}p{0.94\linewidth}}{Complete continuing medical education requirements, such as coursework, conferences, or literature review, to maintain medical licensure.} \\
\multicolumn{3}{@{}p{0.94\linewidth}}{Contact patients after emergency department visits to report test results.} \\
\multicolumn{3}{@{}p{0.94\linewidth}}{Counsel patients on risks and alternatives and obtain informed consent before invasive procedures, procedural sedation, or high-risk emergency treatments.} \\
\multicolumn{3}{@{}p{0.94\linewidth}}{Countersign resident and advanced practice provider charts to meet emergency department documentation requirements.} \\
\multicolumn{3}{@{}p{0.94\linewidth}}{Document procedures performed and time spent providing critical care, including compliance reporting requirements and billing codes.} \\
\multicolumn{3}{@{}p{0.94\linewidth}}{Evaluate new equipment, devices, and supply inventory for emergency department use.} \\
\multicolumn{3}{@{}p{0.94\linewidth}}{Evaluate residents and medical students on clinical performance, documenting their development and providing feedback after supervised shifts.} \\
\multicolumn{3}{@{}p{0.94\linewidth}}{Interview and rank residency applicants during the recruitment selection process.} \\
\multicolumn{3}{@{}p{0.94\linewidth}}{Onboard new physicians, advanced practice providers, and rotating residents to their emergency medicine roles.} \\
\multicolumn{3}{@{}p{0.94\linewidth}}{Participate in developing or updating clinical protocols and guidelines for emergency care.} \\
\multicolumn{3}{@{}p{0.94\linewidth}}{Participate in reviews of patient outcomes, safety events, quality measures, or research to help identify opportunities to improve emergency care.} \\
\multicolumn{3}{@{}p{0.94\linewidth}}{Perform bedside procedures, such as laceration repair, abscess drainage, fracture reduction, chest tube placement, or central line insertion.} \\
\multicolumn{3}{@{}p{0.94\linewidth}}{Receive handoff information on active emergency department patients from outgoing physicians or prehospital crews at shift change.} \\
\multicolumn{3}{@{}p{0.94\linewidth}}{Respond to prehospital communications from emergency medical services about incoming patients or needed medical direction.} \\
\multicolumn{3}{@{}p{0.94\linewidth}}{Teach residents, medical students, and other healthcare professionals through lectures, simulations, or clinical instruction.} \\
\end{longtable}
}

\section{Comparison with \onet}\label{app:comparison}

This appendix documents the comparison of \sonet with \onet in \Cref{sec:results}: the relation judge (\Cref{subsec:app-overlap}) and its human evaluation (\Cref{app:human-eval}).

\subsection{Task Overlap and Distinctiveness}\label{subsec:app-overlap}

We compare \sonet with \onet using two classifiers. The coverage judge
(\pref{coverage}; \Cref{app:prompts-system}) decides whether a statement covers a task. The relation judge (\pref{pair-relation}) labels each pair of statements, one from each inventory, as a \emph{subtask} (our statement is contained in the \onet
task), a \emph{supertask} (the \onet task is contained in ours), an \emph{overlap} (the two share work but neither contains the other, including the same work in different words), or \emph{unrelated}. We apply the relation judge to all pairs of \sonet and \onet statements within the same occupation.

For \Cref{fig:venn}, we assign each \sonet statement a single category based on its
pair labels. A statement is \emph{refined} if at least one of its pairs is a subtask;
otherwise, it is \emph{shared} if at least one pair is a supertask or overlap, and
\emph{new} if none of its pairs is related.

We call GPT-4.1 mini at temperature 0 with \pref{pair-relation} as the system prompt and
the two statements as the user message. The model answers with one letter per
relation. To avoid order effects, we judge each pair in both orders. The verdict is the label with the highest log-probability averaged across the two orders.

\promptfile[label={prompt:pair-relation}]{Task-Pair Relation Judge}{files/pair-relation.txt}

\subsection{Human Evaluation of the Relation Judge}\label{app:human-eval}

We evaluate the relation judge, which classifies \sonet statements relative to the \onet list (\Cref{fig:venn}), against two annotators, comparing the judge's agreement with them to their agreement with each other (\Cref{tab:human-eval}).

\begin{table}[H]
\centering
\small
\begin{threeparttable}
\caption{\textbf{Human evaluation of the coverage and relation judges.} Cells report agreement and Cohen's $\kappa$, comparing each judge's agreement with the annotators to the annotators' agreement with each other. Judge scores use labels agreed by both annotators.}
\label{tab:human-eval}
\setlength{\tabcolsep}{6pt}
\begin{tabular*}{\linewidth}{@{\extracolsep{\fill}}lcc@{}}
\toprule
Evaluation & Judge--annotators & Inter-annotator \\
\midrule
Coverage\tnote{a}
  & 87.4\% ($\kappa=0.75$)
  & 86.6\% ($\kappa=0.73$) \\
Pairs: new vs.\ related\tnote{b}
  & 98.7\% ($\kappa=0.76$)
  & 97.6\% ($\kappa=0.63$) \\
Pairs: new, refined, shared \tnote{b}
  & 98.5\% ($\kappa=0.63$)
  & 96.9\% ($\kappa=0.54$) \\
Statements: new vs.\ related\tnote{c}
  & 84.8\% ($\kappa=0.70$)
  & 82.5\% ($\kappa=0.66$) \\
Statements: new, refined, shared\tnote{c}
  & 71.4\% ($\kappa=0.52$)
  & 70.0\% ($\kappa=0.53$) \\
\bottomrule
\end{tabular*}

\end{threeparttable}
\end{table}

\subsubsection{Statement Pairs}\label{app:human-eval-pair}

The relation judge assigns each statement pair one of the four labels. 
We sampled anchors in two rounds of 40,  each with 20 of our occupational statements (the 204 rated by workers) and 20 \onet tasks, drawn at random within occupation in proportion to each occupation's number of statements.
For each sampled statement (the \emph{anchor}), annotators reviewed all statements for the same occupation in the other inventory (i.e., \onet for anchors from \sonet, and \sonet for anchors from \onet). They marked every statement describing work also included in the anchor and labeled its relation to the anchor as \emph{subtask}, \emph{supertask}, or \emph{overlap}. Each unmarked statement formed an \emph{unrelated} pair with the anchor.

The first round served to calibrate the annotators, who discussed disagreements and reached consensus labels to establish a shared interpretation of the relation categories. This round also informed the judge's prompt. We report results from the second round of 40 separately sampled anchors (\num{817} pairs not also in the first round).

Inter-annotator agreement is 97.6\% ($\kappa=0.63$) for relatedness and 96.9\% ($\kappa=0.54$) across the three labels (the raw rates are high because most pairs are unrelated). The annotators had particular difficulty distinguishing \emph{supertask} from \emph{overlap}. Among the seven pairs both labeled as one of these two relations, they agreed on the specific label in only three cases (43\%, $\kappa=-0.08$). This poor agreement led us to merge the two into \emph{related} for our counts and evaluation.

We evaluate the judge's relatedness decisions on 797 pairs for which the annotators agree.  The judge identifies 16 of the 18 related pairs (recall 88.9\%), and 16 of its 24 related predictions are correct (precision 66.7\%; $F_1=$0.76). On the 792 pairs with the same three-way label from both annotators, agreement across the three labels is $\kappa=$0.63.

\subsubsection{Statement Categories}\label{app:human-eval-statement}

\Cref{fig:venn} counts statements rather than pairs. We assign each statement a category based on the judge's verdicts against every task in its occupation's \onet list, to avoid double-counting statements related to multiple \onet tasks.
We assign each statement a single category: \emph{new} if all pairs are unrelated, \emph{refined} if at least one pair is a \emph{subtask}, and \emph{shared} otherwise. A \emph{subtask} verdict takes precedence because it identifies the statement as a more specific component of an existing \onet task. The statement still refines that \onet task, even if it also overlaps with others.

Two annotators independently labeled 40 \sonet statements, drawn at random within occupation, directly against their occupation's full \onet list. They agree on whether a statement is \emph{new} in 33 of 40 cases (82\%, $\kappa=0.66$) and across all three categories in 28 of 40 (70\%, $\kappa=0.53$).  On the statements where they agree, the judge matches them on 28 of 33 for new ($\kappa=$0.70), and 20 of 28 across all three categories ($\kappa=$0.52).  Refined is the least stable category for annotators and judge alike: the annotators label 10 and 14 statements as refined and agree on seven, and the judge, which labels ten, matches three of those seven.

\section{Inventory Representativeness}\label{app:representativeness}

This appendix documents the comparisons of \Cref{subsec:sample-comparison}: coverage and silhouette scores on held-out workers (\Cref{subsec:app-heldout}), the human evaluation of the coverage judge (\Cref{app:human-eval-coverage}), and coverage of job postings (\Cref{subsec:app-postings}).

\subsection{Representation of Held-Out Tasks}\label{subsec:app-heldout}

The held-out sample comprises 57 workers and \num{1184} tasks across the six occupations, recruited with the same procedure as the construction sample and not used to build our inventories. A task is one entry of a worker's verified task list.

\paragraph{Coverage} Each held-out task is compared with the five most similar statements of each inventory, by cosine similarity of \texttt{text-embedding-3-large} embeddings, plus any other statement with cosine similarity of at least 0.30. The coverage judge (\pref{coverage}) checks them in order of similarity, and the task is covered if the judge says yes to any of them. The per-task difference in coverage between the inventories is averaged within each occupation, and the pooled estimate weights the six occupations equally. Standard errors and $p$-values come from a paired cluster bootstrap that resamples held-out workers within each occupation (\num{10000} resamples). The $p$-values are computed from the bootstrap distribution recentered at zero, and the per-occupation tests are Holm-corrected across the six occupations. The same procedure gives the in-sample coverage in \Cref{subsec:results-review}, with the construction-sample tasks judged against the 230 system-generated statements.

\paragraph{Silhouette Score} 
\label{app:silhouette}
Silhouette scores require every task to belong to a group, but \onet does not assign
worker-reported tasks to its statements. We therefore place each task under one
statement, separately for each inventory. Each statement's group is anchored by source
tasks: the verified tasks of the construction-sample workers from which the statements
were built. Placement uses GPT-5.4~mini, which receives \pref{placement} as a single
user message together with the task and the inventory's numbered statements.

We score only held-out tasks. For each held-out worker, we combine the source tasks with that worker's tasks and
compute the silhouette of each of the worker's tasks, $(b-a)/\max(a,b)$, from cosine distances between \texttt{text-embedding-3-large} embeddings, where $a$ is the task's mean distance to the other tasks in its
group and $b$ is its mean distance to the tasks in the nearest other group. A task that is alone in its group scores zero. A worker's score is the mean over their tasks,
and we compare inventories by the within-worker difference in scores. Occupation
estimates average across workers, and the pooled estimate weights occupations equally.
Standard errors are the standard deviation of a bootstrap over held-out workers within occupation (\num{10000} resamples), and $p$-values, which determine the significance stars, come from its distribution recentered at zero.

The random baseline in \Cref{tab:silhouette} reassigns tasks to groups at random 60
times per worker, preserving group sizes. We report it alongside each inventory rather
than subtracting it from the difference, because the baseline depends on the number of
statements, and subtracting it would favor the inventory with more statements.

\promptfile[label={prompt:placement}]{Task Placement}{files/placement.txt}

\begin{table}[H]
\centering
\small
\setlength{\tabcolsep}{5pt}
\begin{threeparttable}
\caption{\textbf{Held-out tasks form more coherent groups under \sonet than under \onet.} Silhouette scores of held-out tasks under each inventory and a baseline averaged over 60 random reassignments of tasks to groups per worker. $\Delta$ is \sonet silhouette minus \onet silhouette. Occupation rows average across workers; pooled weights occupations equally. Standard errors are the standard deviation of a stratified worker bootstrap (10,000 replications). $^{*}p<.05$, $^{**}p<.01$, $^{***}p<.001$.}
\label{tab:silhouette}
\begin{tabular*}{\linewidth}{@{\extracolsep{\fill}}l
  S[table-format=-1.3] S[table-format=-1.3]
  c
  S[table-format=-1.3] S[table-format=-1.3]
  c
  r@{}l c@{}}
\toprule
& \multicolumn{2}{c}{\sonet} & & \multicolumn{2}{c}{\onet} & & \multicolumn{3}{c}{} \\
\cmidrule(lr){2-3} \cmidrule(lr){5-6}
Occupation & {Silhouette} & {Random} & & {Silhouette} & {Random} & & \multicolumn{2}{c}{$\Delta$} & SE \\
\midrule
Software Developers           & 0.026  & -0.116 & & -0.029 & -0.105 & & $+0.055$ & $^{***}$ & (0.006) \\
Lawyers                       & -0.008 & -0.108 & & -0.028 & -0.101 & & $+0.020$ & $^{*}$   & (0.008) \\
Elementary School Teachers    & 0.083  & -0.164 & & 0.020  & -0.171 & & $+0.063$ & $^{***}$ & (0.014) \\
Emergency Medicine Physicians & 0.082  & -0.134 & & 0.034  & -0.068 & & $+0.048$ & $^{***}$ & (0.013) \\
Personal Care Aides           & 0.097  & -0.165 & & 0.097  & -0.055 & & $0.000$  &          & (0.023) \\
Dishwashers                   & 0.031  & -0.084 & & 0.064  & -0.100 & & $-0.033$ &          & (0.028) \\
\midrule
Pooled                        & 0.052  & -0.129 & & 0.027  & -0.100 & & $+0.025$ & $^{***}$ & (0.007) \\
\bottomrule
\end{tabular*}

\end{threeparttable}
\end{table}

\subsection{Human Evaluation of the Coverage Judge}\label{app:human-eval-coverage}

We evaluate the coverage judge on held-out tasks paired with candidate statements. For each sampled task, we select one statement from each inventory: the first candidate the judge accepts as covering the task, or the most similar candidate if none is accepted.
We stratify tasks by the judge's verdicts across the two inventories (covered by both, ours only, \onet only, or neither), oversampling tasks on which the inventories differ. The first authors independently annotated 119 pairs from 60 tasks.

The LLM judge agrees with each annotator on 98 of 119 pairs (82.4\,\%, $\kappa=0.64$; positive agreement 0.84, negative 0.80), modestly below the annotators' agreement with each other (103 of 119, 86.6\,\%, $\kappa=0.73$; 0.88 and 0.85). On the 103 pairs the annotators agree on, the judge matches them on 90 (87.4\,\%, $\kappa=0.75$). Its errors are balanced, 10 false \emph{covered} and 11 false \emph{not covered}, and it calls 55\,\% of pairs covered, as does each annotator.

For the coverage comparison, we also assess whether the judge systematically favors either inventory. Its agreement is similar on pairs with \sonet statements ($\kappa=0.66$ and $0.70$ against the two annotators) and with \onet statements ($0.59$ and $0.56$). It calls 64\,\% of our pairs covered against the annotators' 69\,\% and 64\,\%, and 45\,\% of \onet pairs against 42\,\% and 47\,\%. These results show no clear directional bias toward either inventory in the annotated sample.

\subsection{Representation in Job Postings}\label{subsec:app-postings}

We use U.S. job postings from Revelio Labs dated 2026: a \qty{1}{\%} random sample \citep{redivis_sample}, assigned to occupations by Revelio's \onet-SOC code, plus \num{1000} randomly selected postings each for Personal Care Aides, Elementary School Teachers, and Emergency Medicine Physicians, which the sample covers thinly. Exact duplicates are dropped, and reposts of one template are merged when their task sentences overlap with a weighted Jaccard similarity of at least 0.5, where sentences shared by many near-identical templates (Jaccard of at least 0.8) are down-weighted.

The Job Ad Analysis Toolkit (JAAT) uses a sentence-level classifier to identify whether each sentence in a job posting describes a task performed by workers \citep{meisenbacher2025extractingonetfeaturesnlx}. A language model then filters postings and sentences for relevance to the occupation and splits each sentence into the activities it names, without seeing either task list (\pref{postings-activities}). For each activity, the model sees the occupation's full list in shuffled order, picks the closest statement, and counts the activity as covered if the statement names the same kind of action on the same object, at any level of generality, and is not a catch-all for the occupation's work (\pref{postings-match}). Each activity is judged once against each inventory and counts once per template. All calls use Claude Sonnet 4.6, with a thinking budget of \num{6000} tokens for matching.

Of \num{6422} postings, \num{5544} contain at least one sentence JAAT classifies as describing work (\num{62313} sentences). Merging reposts leaves \num{4295} templates, of which the language model judges \num{2964} to advertise the occupation. These contain \num{11286} sentences describing the occupation's own tasks, and \num{2186} templates with \num{12474} activities enter the analysis.

Coverage is the share of an occupation's activities that are covered, and the pooled figure is the unweighted mean over the six occupations. Standard errors are the standard deviation of \num{4000} bootstrap replications that resample templates within occupation, and $p$-values use the normal approximation.

\paragraph{Contributions by statement type.}\label{app:postings-decomp} The coverage difference equals the share of activities only \sonet covers minus the share only \onet covers, since activities both or neither cover cancel. We split each of these exclusive shares by the statement the judge matched the activity to (\Cref{tab:postings-gap}). Activities only \sonet covers are split by the type of the covering \sonet statement: new, refined, or shared (\Cref{subsec:app-overlap}). Activities only \onet covers are split by whether the covering \onet task has a related \sonet statement (a counterpart) or not (a missing task). New statements thus measure work in postings that only \sonet describes, missing tasks the reverse, and the two remaining parts measure work both inventories describe but only one matches in a given posting. Averaged over occupations, new statements cover \num{6.5} points of activities that \onet does not, missing tasks \num{3.4} points that \sonet does not, \onet tasks with a counterpart \num{7.4} points, and refined and shared statements \num{6.6} points.

\begin{table}[H]
\centering
\small
\setlength{\tabcolsep}{3.5pt}
\begin{threeparttable}
\caption{\textbf{New statements account for most of the activities only \sonet covers.} Percentage of each occupation's posting activities covered by both inventories, by neither, or by only one. Activities only \sonet covers are split by the type of the \sonet statement that covers them; activities only \onet covers, by whether the covering \onet task has a related \sonet statement. The gap, \sonet-only minus \onet-only, equals the coverage difference of \Cref{tab:postings_jaat_coverage}.}
\label{tab:postings-gap}
\begin{tabular*}{\linewidth}{@{\extracolsep{\fill}}lrr rrrr rrr r@{}}
\toprule
& & & \multicolumn{4}{c}{\sonet only} & \multicolumn{3}{c}{\onet only} & \\
\cmidrule(lr){4-7}\cmidrule(lr){8-10}
Occupation & Both & Neither & All & New & Refined & Shared & All & Counterpart & None & Gap \\
\midrule
Software Developers & 61.8 & 8.5 & 17.4 & 13.5 & 2.9 & 1.0 & 12.3 & 10.0 & 2.3 & $+5.0$ \\
Lawyers & 56.8 & 21.7 & 12.5 & 4.5 & 3.0 & 5.0 & 9.0 & 7.4 & 1.6 & $+3.5$ \\
Elementary School Teachers & 64.8 & 10.8 & 7.8 & 3.3 & 1.1 & 3.4 & 16.6 & 5.9 & 10.7 & $-8.8$ \\
Emergency Medicine Physicians & 50.8 & 23.1 & 18.1 & 9.0 & 1.0 & 8.0 & 8.0 & 7.1 & 0.9 & $+10.1$ \\
Personal Care Aides & 64.1 & 14.0 & 16.6 & 6.8 & 7.3 & 2.6 & 5.3 & 4.2 & 1.1 & $+11.4$ \\
Dishwashers & 57.7 & 22.0 & 6.4 & 2.1 & 1.4 & 2.9 & 13.9 & 9.9 & 4.0 & $-7.4$ \\
\midrule
Mean of six & 59.3 & 16.7 & 13.1 & 6.5 & 2.8 & 3.8 & 10.8 & 7.4 & 3.4 & $+2.3$ \\
\bottomrule
\end{tabular*}
\end{threeparttable}
\end{table}

\promptfile[label={prompt:postings-activities}]{Job Postings: Activity Splitting}{files/exposure/postings-activities.txt}

\promptfile[label={prompt:postings-match}]{Job Postings: Activity Matching}{files/exposure/postings-match.txt}

\section{Codebook for New, Refined, and Missing Tasks}\label{app:codebook}

This appendix documents the qualitative coding behind \Cref{sec:qualitative} and the theme decomposition of the exposure difference in \Cref{sec:downstream}.

\paragraph{Procedure.}
The first authors read every new, refined, and missing statement and developed the themes inductively. Each theme was written into the codebook as a definition with a one-line test, inclusion and exclusion criteria, and an example (\Cref{tab:codebook}). The codebook was frozen before coding. Statements were coded on three sheets:
\begin{itemize}
  \item \textbf{Sheet A} (\sonet{} statements): the 79 new statements mixed in random order with the 65 related statements, with category hidden, coded for four themes.
  \item \textbf{Sheet B} (Refined statements): the 58 refined statements, each shown with the \onet task it refines, coded for the type of refinement. Refinement can only be judged against the parent task, so this sheet is not blind.
  \item \textbf{Sheet C} (\onet tasks): the 30 missing \onet tasks mixed with the 88 covered tasks, with category hidden, coded for two themes.
\end{itemize}
Categories were joined to the coded sheets afterwards. The categories are those of \Cref{fig:venn}, computed against the 118 published \onet tasks.

\paragraph{Coding rules.}
\begin{enumerate}
  \item Code the statement as written; do not infer duties it does not name.
  \item Enter 1 if a code applies, \enquote{?} if unsure (with a note), and leave it blank otherwise.
  \item Sheet A: codes may overlap (approving a release is both oversight and coordination). Mark \emph{none} if no theme applies.
  \item Sheet B: mark \emph{split} and/or \emph{method or tool}, both if both apply, and \emph{other} only if neither applies.
  \item Sheet C: mark \emph{specialized} and/or \emph{dated} if they apply, and leave both blank otherwise.
\end{enumerate}

\paragraph{Interpretation.}
Because the themes were derived from the statements they describe, the frequencies in \Cref{tab:codebook-freq} describe which features distinguish each category in our data. They are not tests of hypotheses specified in advance. The themes are not exhaustive: some statements fall outside all of them, and others span several.

{\small
\setlength{\tabcolsep}{4pt}
\begin{longtable}{@{}>{\raggedright\arraybackslash}p{0.13\linewidth}>{\raggedright\arraybackslash}p{0.27\linewidth}>{\raggedright\arraybackslash}p{0.18\linewidth}>{\raggedright\arraybackslash}p{0.18\linewidth}>{\raggedright\arraybackslash}p{0.18\linewidth}@{}}
\caption{\textbf{Codebook.} Each code is defined by a test; near misses name the code to use instead.}\label{tab:codebook}\\
\toprule
Code & Definition and test & Include & Exclude (near miss) & Example \\
\midrule
\endfirsthead
\toprule
Code & Definition and test & Include & Exclude (near miss) & Example \\
\midrule
\endhead
\bottomrule
\endfoot
\multicolumn{5}{@{}l}{\emph{Sheet A: themes of \sonet{} statements (new and related)}}\\[2pt]
Coordination &
Workers hand off tasks, information, and responsibility between people, across shifts, and from one stage to the next. \emph{Test:} passes work, information, or responsibility to or from someone else. &
Handoffs, referrals, escalations, status updates, passing work to the next stage. &
Communication that is itself the service, e.g., casual conversation with families ($\to$ none). &
\enquote{Hand off completed features or production changes to quality assurance or production support teams.} \\[3pt]
Teaching and professional development &
Tasks that sustain the expertise an occupation depends on. \emph{Test:} builds the expertise of colleagues, trainees, or the worker themselves. &
Training, mentoring, evaluating, or onboarding colleagues; continuing education; safety refreshers. &
Teaching clients or students as the core service, e.g., arranging training for clients ($\to$ none). &
\enquote{Teach residents, medical students, and other healthcare professionals through lectures, simulations, or clinical instruction.} \\[3pt]
Oversight and quality assurance &
Tasks that maintain standards and establish accountability for the quality and safety of the work. \emph{Test:} checks, approves, or corrects work, or responds when something goes wrong. &
Reviewing or approving others' work, audits, compliance, safety reviews, incident response. &
Revising one's own work after review, e.g., revising pull requests ($\to$ coordination). &
\enquote{Countersign resident and advanced practice provider charts to meet emergency department documentation requirements.} \\[3pt]
New technology &
New technology that creates a task of its own. \emph{Test:} depends on a tool or practice that became common in roughly the last 15 years. &
AI and language models, CI/CD, cloud infrastructure, email when the task is defined by it. &
Long-standing tools, or tools named in passing, e.g., technical design documents ($\to$ none). &
\enquote{Integrate external services such as language models into backend systems and artificial intelligence agent workflows.} \\
\midrule
\multicolumn{5}{@{}l}{\emph{Sheet B: type of refinement (refined statement against its \onet parent)}}\\[2pt]
Split &
Splits a task into the steps or duties it bundles. \emph{Test:} the statement is one step, stage, or object of a multi-part \onet task. &
One stage of a process; one item from a bundled list. &
The same activity with a named method or standard ($\to$ method or tool). &
\enquote{Represent clients in court or before government agencies} $\to$ \enquote{Draft and file motions, briefs, pleadings, complaints, and related court filings for active cases.} \\[3pt]
Method or tool &
Specializes a task to a particular method, tool, or standard, or to the concrete activities a broadly stated role involves. \emph{Test:} the same activity, narrowed to a named method, tool, setting, or standard; or a role or goal in the \onet parent (\enquote{care for}, \enquote{ensure}, \enquote{support}) made into an activity. &
Gait belts, ceiling lifts, state standards, small-group instruction, AI-generated drafts; \enquote{care for individuals during incapacitation} $\to$ greeting clients and assessing their needs. &
A near-restatement of the parent, e.g., the parent already names ultrasound ($\to$ other). &
\enquote{Plan and conduct activities for a balanced program of instruction\ldots} $\to$ \enquote{Plan daily and weekly lessons across core subjects, aligned with state standards, pacing guides, and student assessment data.} \\
\midrule
\multicolumn{5}{@{}l}{\emph{Sheet C: themes of \onet tasks (missing and covered)}}\\[2pt]
Specialized &
Specialized or role-specific work. \emph{Test:} done by only a subset of incumbents, rarely, or by a senior or managerial version of the role. &
Practice-area work, events, supervising staff. &
Routine work most incumbents do, e.g., cleaning garbage cans (leave blank). &
\enquote{Set up banquet tables.} \\[3pt]
Dated &
The function persists, but in vocabulary that predates current practice. \emph{Test:} names an older technology or form of work organization; the coder records the modern form in a note. &
Older technology or work-organization terms. &
Wording that is merely formal or generic. &
\enquote{Obtain and evaluate information on factors such as reporting formats required, costs, or security needs to determine hardware configuration.} \\
\end{longtable}
}

\Cref{tab:codebook-freq} reports how often each code was applied. No statement was marked \enquote{?}. All four \onet tasks coded \emph{dated} belong to Software Developers: \enquote{Train users to use new or modified equipment,} \enquote{Monitor functioning of equipment to ensure system operates in conformance with specifications,} \enquote{Obtain and evaluate information on factors such as reporting formats required, costs, or security needs to determine hardware configuration,} and \enquote{Coordinate installation of software system.}

\begin{table}[H]
\centering
\small
\begin{threeparttable}
\caption{\textbf{Frequency of each code by category.} Count and share of statements in the category.}
\label{tab:codebook-freq}
\begin{tabular}{@{}l rr c rr@{}}
\toprule
\multicolumn{6}{@{}l}{\emph{Sheet A: \sonet{} statements}} \\
 & \multicolumn{2}{c}{New ($n=79$)} & & \multicolumn{2}{c}{Related ($n=65$)} \\
\cmidrule(lr){2-3} \cmidrule(l){5-6}
Coordination                          & 17 & \qty{22}{\%} & & 12 & \qty{18}{\%} \\
Teaching and professional development &  9 & \qty{11}{\%} & &  5 &  \qty{8}{\%} \\
Oversight and quality assurance       & 19 & \qty{24}{\%} & &  6 &  \qty{9}{\%} \\
New technology                        & 16 & \qty{20}{\%} & &  2 &  \qty{3}{\%} \\
\midrule
\multicolumn{6}{@{}l}{\emph{Sheet B: refined statements ($n=58$)}} \\
Split                                 & 28 & \qty{48}{\%} & & & \\
Method or tool                        & 34 & \qty{59}{\%} & & & \\
Other (neither)                       &  5 &  \qty{9}{\%} & & & \\
\midrule
\multicolumn{6}{@{}l}{\emph{Sheet C: \onet tasks}} \\
 & \multicolumn{2}{c}{Missing ($n=30$)} & & \multicolumn{2}{c}{Covered ($n=88$)} \\
\cmidrule(lr){2-3} \cmidrule(l){5-6}
Specialized                           &  8 & \qty{27}{\%} & & 3 & \qty{3}{\%} \\
Dated                                 &  3 & \qty{10}{\%} & & 1 & \qty{1}{\%} \\
\bottomrule
\end{tabular}
\begin{tablenotes}\footnotesize
\item Codes overlap within a sheet, so shares do not sum to 100\%.
\end{tablenotes}
\end{threeparttable}
\end{table}

\section{AI Exposure}\label{app:exposure}

This appendix documents the exposure analyses of \Cref{sec:downstream}: the predicted-exposure rubrics and their decomposition (\Cref{subsec:app-exposure,app:add-impacts,app:add-worktime}) and the matching of AI conversations to task statements (\Cref{subsec:app-chatlogs}).

\subsection{Predicted Exposure}\label{subsec:app-exposure}\label{app:exposure-measures}

All statements are rated once under each of two rubrics by Claude Fable 5.1 at temperature 0. A structured-output request that fails is repeated once as plain JSON.

\begin{description}
\item[LLM exposure (Eloundou-$\beta$)] Adapted from the rubric of \citet[Appendix~A.1]{eloundou2024gpts}: a task is E1 if an LLM alone would halve the time it takes, E2 if software built on an LLM would, and E0 otherwise. The original rubric labels image capabilities separately (E3) but merges them into E2 for all analyses; our prompt folds them into E2 directly. We use $\beta = \mathrm{E1} + 0.5\,\mathrm{E2}$ (\pref{eloundou}).
\item[Reinforcement-learning feasibility (RL)] From \citet[Appendix~B]{tomei2026rl}: how feasible it is to build an RL environment for the task with a verifiable reward. A gate first rules out physical tasks, then eight dimensions are rated on 1--10 scales (\pref{rl}).
\end{description}

\promptfile[label={prompt:eloundou}]{Exposure Rubric: E0/E1/E2}{files/exposure/eloundou.txt}

\promptfile[label={prompt:rl}]{Exposure Rubric: Exposure to Reinforcement Learning}{files/exposure/rl.txt}

\paragraph{Exposure levels and differences.} An occupation's exposure under an inventory is the mean score of its statements, with every statement weighted equally. The all-occupation figure is the unweighted mean over the six occupations. The difference between inventories is \sonet minus \onet.

\paragraph{Decomposition.} We split the difference exactly into three parts using the relation categories of \Cref{subsec:app-overlap}. \onet tasks are split into those related to at least one \sonet statement and those with none (\onet-only). \sonet statements are split into related and new. Let $\bar y_{O}$ and $\bar y_{S}$ be the mean exposure of \onet and \sonet, and $\bar y_{O,\text{rel}}$ and $\bar y_{S,\text{rel}}$ the means over their related tasks only. Then
\begin{equation*}
\bar y_{S}-\bar y_{O}
= \underbrace{\bigl(\bar y_{O,\text{rel}}-\bar y_{O}\bigr)}_{\text{(i) omitting \onet-only}}
+ \underbrace{\bigl(\bar y_{S}-\bar y_{S,\text{rel}}\bigr)}_{\text{(ii) adding new}}
+ \underbrace{\bigl(\bar y_{S,\text{rel}}-\bar y_{O,\text{rel}}\bigr)}_{\text{(iii) shared activities}},
\end{equation*}
where (iii) compares the same activities as \sonet and \onet word them.
The decomposition is computed within each occupation and averaged over the six, so the parts sum to the all-occupation difference. Equal statement weights also let the new-task term be split statement by statement (\Cref{app:exposure-themes}), which is why the levels above use them.

\paragraph{Exposure weighted by working time.}

We first estimate how much working time each statement accounts for. Raters report how often it is performed (frequency) and how long it takes each time (duration), both as response categories. We convert these categories to midpoints, expressed as occurrences per week and hours per occurrence, and multiply them to estimate hours per week. We then weight this estimate by the share of raters who report the task as part of their job. The concrete mappings are given in \Cref{tab:timeuse_midpoints}.

\begin{table}[H]
\centering
\small
\setlength{\tabcolsep}{5pt}
\begin{threeparttable}
\caption{\textbf{Frequency and duration categories are converted to working time through interval midpoints.} A workday is 8 hours and a month 4.33 weeks. Bounded categories are mapped to their interval midpoints; the two open-ended top categories are capped at 40 occurrences per week and 40 hours per occurrence. A rater's hours per week on a statement is the product of the two values. The statement's working time is this product, averaged over the raters who perform the task, multiplied by the estimated share of raters who perform it.}
\label{tab:timeuse_midpoints}
\begin{tabular*}{\linewidth}{@{\extracolsep{\fill}}clrl@{}}
\toprule
Code & Category & Value & Derivation \\
\midrule
\multicolumn{4}{@{}l}{\textit{Panel A. Frequency: occurrences per week}} \\
1 & Once per year or less & 0.019 & $1/52$ \\
2 & More than once per year & 0.077 & $4/52$ (quarterly) \\
3 & More than once per month & 0.577 & $2.5/4.33$ (2.5 per month, 4.33 weeks per month) \\
4 & More than once per week & 2.5 & 2.5 per week (as for code 3) \\
5 & Daily & 5 & five workdays \\
6 & Several times per day & 15 & three per day, five workdays \\
7 & Hourly or more often & 40 & once per hour, 40-hour week (open-ended; capped) \\
\addlinespace
\multicolumn{4}{@{}l}{\textit{Panel B. Duration: hours per occurrence}} \\
1 & Less than 15 minutes & 0.125 & midpoint (7.5 minutes) \\
2 & 15 to less than 30 minutes & 0.375 & midpoint (22.5 minutes) \\
3 & 30 minutes to less than 1 hour & 0.75 & midpoint \\
4 & 1 to less than 2 hours & 1.5 & midpoint \\
5 & 2 to less than 4 hours & 3 & midpoint \\
6 & 4 hours to less than 1 workday & 6 & midpoint of 4 to 8 hours \\
7 & 1 to less than 2 workdays & 12 & 1.5 workdays of 8 hours \\
8 & 2 to less than 4 workdays & 24 & 3 workdays of 8 hours \\
9 & 4 workdays or more & 40 & one 40-hour week (open-ended; capped) \\
\bottomrule
\end{tabular*}

\end{threeparttable}
\end{table}

For example, a task in the \enquote{more than once per week} frequency category and the \enquote{30 minutes to less than 1 hour} duration category is assigned 2.5 occurrences per week and 0.75 hours per occurrence, yielding 1.875 hours per week. If 60 percent of raters report performing it, the task contributes $\num{0.6} \times \num{1.875} = \num{1.125}$ hours per week. Summing across statements gives the occupation's total estimated working time.

We then ask how much of this working time is spent on exposed tasks. For a given exposure level, we sum up the working time of all statements scoring at or above that level and divide by the occupation's total working time. For comparison, we also compute the unweighted share, the fraction of statements scoring at or above the same level, which treats every statement as an equal share of work.

\subsection{Decomposition of Exposure Differences}\label{app:add-impacts}
\Cref{tab:impact_relation_decomposition} reports the decomposition of \Cref{subsec:app-exposure} for each occupation. All three parts raise exposure under both measures.

\begin{table}[H]
\centering
\small
\setlength{\tabcolsep}{6pt}
\begin{threeparttable}
\caption{\textbf{Adding new tasks accounts for most of the RL-feasibility difference between \sonet and \onet.} Differences are \sonet minus \onet, weighting statements equally within occupations and the six occupations equally.}
\label{tab:impact_relation_decomposition}
\begin{tabular}{@{}lcc@{}}
\toprule
Contribution & Eloundou-$\beta$ (0--1) & RL feasibility (0--100) \\
\midrule
Omitting \onet-only tasks & $+0.022$ & $+0.45$ \\
Adding new tasks & $+0.014$ & $+2.55$ \\
Changing shared activities & $+0.010$ & $+0.71$ \\
\midrule
Total difference & $+0.046$ & $+3.70$ \\
\bottomrule
\end{tabular}
\end{threeparttable}
\end{table}

\subsection{Exposure of New Statements by Theme}\label{app:exposure-themes}

We split the contribution of new tasks to the exposure difference (\Cref{app:add-impacts}) by the themes of the codebook (\Cref{app:codebook}). Within an occupation with $n$ \sonet statements, adding new tasks changes the mean by
\begin{equation*}
\bar y-\bar y_{\text{rel}}=\frac{1}{n}\sum_{s\,\in\,\text{new}}\bigl(y_s-\bar y_{\text{rel}}\bigr),
\end{equation*}
where $\bar y_{\text{rel}}$ is the mean exposure of the occupation's related statements. Each new statement's term $(y_s-\bar y_{\text{rel}})/n$ is assigned to its themes (coordination, teaching and professional development, oversight and quality assurance, new technology), split equally when a statement carries several, and to \emph{no theme} when it carries none. Averaging over occupations as in \Cref{tab:impact_relation_decomposition}, the theme contributions sum exactly to the contribution of new tasks. All 79 new statements were coded blind to category.

\begin{table}[H]
\centering
\small
\begin{threeparttable}
\caption{\textbf{Coordination and oversight tasks account for most of the exposure that new statements add.} A statement with several themes is split equally among them. }
\label{tab:exposure-by-theme}
\begin{tabular}{@{}lcc@{}}
\toprule
 & RL feasibility & Eloundou-$\beta$ \\
\midrule
Adding new tasks (total) & $+2.55$ & $+0.014$ \\
\midrule
\quad Coordination & $+0.98$ & $+0.007$ \\
\quad Oversight and quality assurance & $+0.85$ & $+0.008$ \\
\quad New technology & $+0.46$ & $+0.004$ \\
\quad Teaching and professional development & $+0.23$ & $-0.004$ \\
\quad No theme & $+0.03$ & $-0.001$ \\
\bottomrule
\end{tabular}
\end{threeparttable}
\end{table}

\subsection{Exposure by Working Time}\label{app:add-worktime}
\Cref{tab:worktime} reports the time-weighted and unweighted exposed shares defined in \Cref{subsec:app-exposure}.

\begin{table}[H]
\centering
\small
\setlength{\tabcolsep}{5pt}
\begin{threeparttable}
\caption{\textbf{Time weighting raises estimated exposure for some occupations and lowers it for others.} Share of task statements and of estimated working time at each exposure level, by occupation. Working time per statement is task frequency times duration, converted from response categories to midpoints (\Cref{tab:timeuse_midpoints}), weighted by the share of incumbents who report the task as relevant.}
\label{tab:worktime}
\begin{tabular*}{\linewidth}{@{\extracolsep{\fill}}lcc c cc@{}}
\toprule
 & \multicolumn{2}{c}{Eloundou E1 (Directly Exposed)} & & \multicolumn{2}{c}{RL-feasible (Score $\geq 50$)} \\
Occupation & Statements & Time &  & Statements & Time \\
\midrule
Software Developers & 61\% & 78\% &  & 86\% & 95\% \\
Lawyers & 16\% & 11\% &  & 62\% & 61\% \\
Elementary School Teachers & 26\% & 12\% &  & 38\% & 19\% \\
Emergency Medicine Physicians & 3\% & 0\% &  & 29\% & 29\% \\
Personal Care Aides & 11\% & 6\% &  & 17\% & 7\% \\
Dishwashers & 0\% & 0\% &  & 0\% & 0\% \\
\bottomrule
\end{tabular*}

\end{threeparttable}
\end{table}

\subsection{Alignment with Observed AI Usage}\label{subsec:app-chatlogs}\label{subsec:usage}

We ask whether the statements of each list describe what people actually bring to an AI assistant, measuring observed AI use by matching conversations to tasks as in prior work \citep{chatterji2025,appel2025anthropic,massenkoff2026labor}. Matches capture AI use for occupational tasks rather than worker adoption \citep{tomlinson2025working}. 
The conversations come from the Open Economic Index \citep{somerstep2026opensourceeconomicindex}, a subset of WildChat-4.8M \citep{zhao2024wildchat} in which an LLM has labeled each conversation as occupationally relevant or not and attached a country. We keep the \num{225703} conversations from the United States that the index labels as work-relevant. Three cleaning steps follow. (1) We drop conversations whose first user turn is shorter than 20 characters, which are mostly greetings (\num{223819} remain). (2) We keep one copy of each identical user text sent by the same user, identified by WildChat's hashed IP address (\num{210932} remain). (3) We remove near-duplicates across all users: two conversations are near-duplicates if the MinHash Jaccard similarity of the character 5-grams in the first \num{1500} characters of their first user turns is at least 0.7, and we keep one conversation per group of near-duplicates. This leaves \num{71953} conversations from \num{32006} users. The last step mostly removes automated pipelines that send one prompt with varying inputs. It also collapses a single user's successive revisions of the same request into one conversation, and it misses pipelines whose fixed instruction is short relative to the varying input; the largest of these, which asks for Vietnamese textbook passages, is kept.

An LLM judge (gpt-4.1-mini, temperature 0) matches conversations in two steps and screens the matches in a third. Every call reads the user's turns only, truncated to their first and last \num{3000} characters, which affects 9.2\% of conversations. Options are shuffled for every conversation and step.
\begin{enumerate}
    \item \textbf{Occupation.} The judge assigns the conversation to one of the six occupations, each described by its \onet definition, or to none (\pref{usage-occupation}). This step is shared by both inventories.
    \item \textbf{Statements.} For a conversation assigned to an occupation, the judge lists every statement of that occupation's list in the inventory that the request does work toward, or none (\pref{usage-statement}). Two rules handle cases a first version of the prompt got wrong: a request that produces something for later use (a plan, script, lesson or material) goes to the statement for preparing it, not to a statement for carrying out an activity with other people, and a request to write about the user's own job (a resume or cover letter) matches no statement.
    \item \textbf{Use case.} Each matched conversation is classified as work, coursework, or personal use with the use-case classifier of the Anthropic Economic Index, verbatim \citep{appel2026economicprimitives}. Only work conversations count, as in measures of observed exposure built on work-related usage \citep{massenkoff2026labor}.
\end{enumerate}
Each conversation counts once, its weight split equally across the statements it matches \citep{tomlinson2025working}. The occupation and statement prompts are our own; their choice among listed options follows \citet{handa2025which}, except that the judge may answer none and may list several statements.

\promptfile[label={prompt:usage-occupation}]{Chat-Log Matching: Occupation}{files/usage/occupation.txt}

\promptfile[label={prompt:usage-statement}]{Chat-Log Matching: Task Statements}{files/usage/statement.txt}

Of the \num{71953} conversations, \num{27069} are assigned to one of the six occupations: Software Developers \num{21911}, Elementary School Teachers \num{2974}, Lawyers \num{1690}, Emergency Medicine Physicians 278, Personal Care Aides 188, and Dishwashers 28. We analyze the first three only (\num{26575} conversations). The statement step declines 18.7\% of them for \onet and 23.8\% for \sonet; of the matched conversations, 29.4\% (\onet) and 30.9\% (\sonet) list two or more statements. Of the \num{23130} conversations matched under either inventory, \num{13435} are work, \num{5669} coursework, and \num{3987} personal (39 could not be classified). Coursework is concentrated among Elementary School Teachers, where it makes up 82\% of matched conversations, against 18\% for Software Developers and 12\% for Lawyers. The final counts are \num{11085} conversations under \onet and \num{10318} under \sonet for Software Developers, \num{1179} and \num{1058} for Lawyers, and 313 and 317 for Elementary School Teachers.

\begin{figure}[H]
    \centering
    \includegraphics[width=\linewidth]{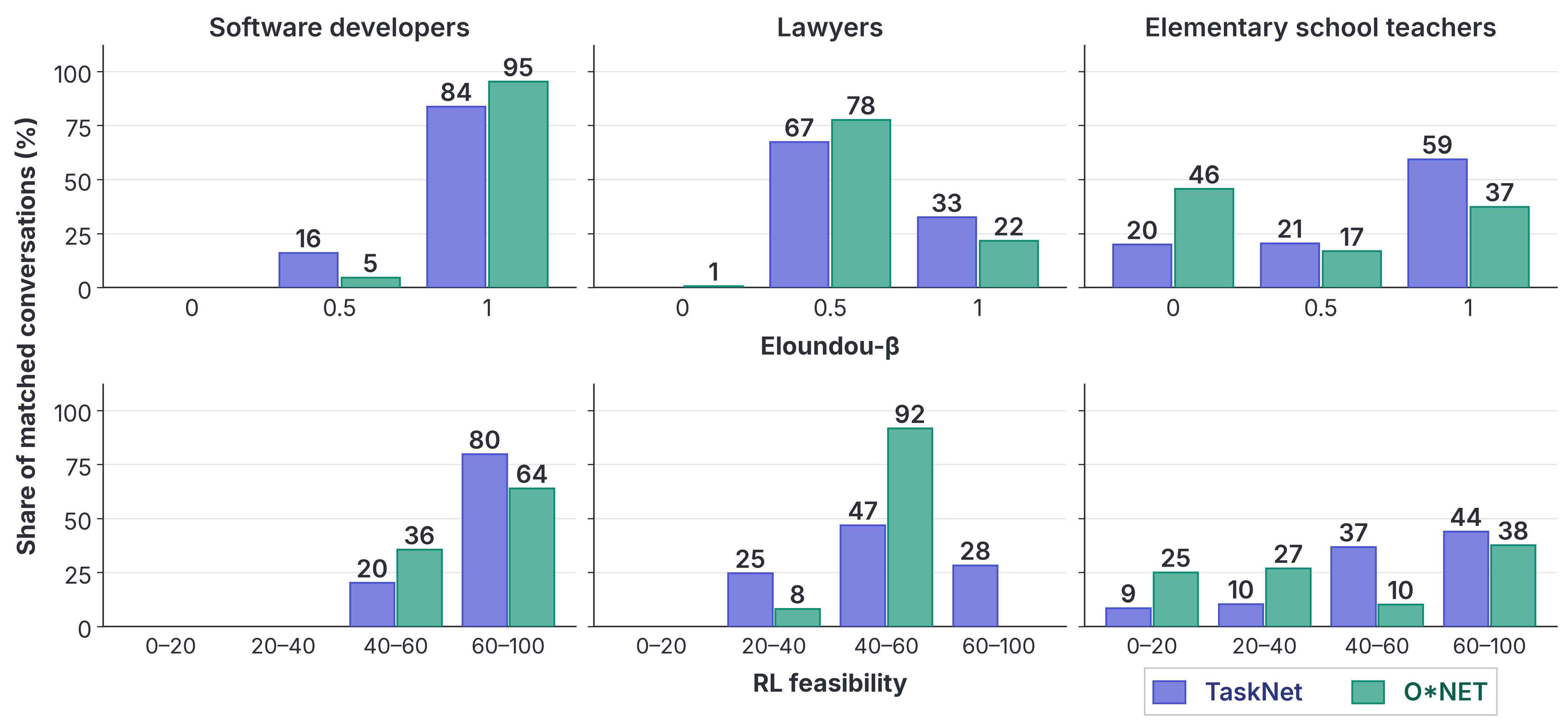}
    \caption{Exposure of the statements that AI conversations are matched to. For each occupation, bars show the percentage of an inventory's matched conversations that fall on statements at each level of Eloundou-$\beta$ (top) and in each band of RL feasibility (bottom).}
    \label{fig:usage-by-beta}
\end{figure}

\paragraph{Exposure scores are consistent with observed AI use.} Under both inventories, almost all matched conversations concern exposed statements with $\beta \ge 0.5$ (\qty{98.9}{\percent} under \onet; \qty{99.6}{\percent} under \sonet). However, \sonet shifts usage from partially to fully exposed statements: \qty{37}{\percent} of Lawyer and \qty{56}{\percent} of Teacher conversations match fully exposed statements, compared with \qty{24}{\percent} and \qty{36}{\percent} under \onet (\Cref{fig:usage-by-beta}). This partly reflects task bundling: \onet combines activities with different exposure levels, while \sonet separates them.

\section{Task Information}\label{app:characteristics}\label{sec:task-features}

\begin{figure}[H]
    \centering
    \includegraphics[width=\linewidth]{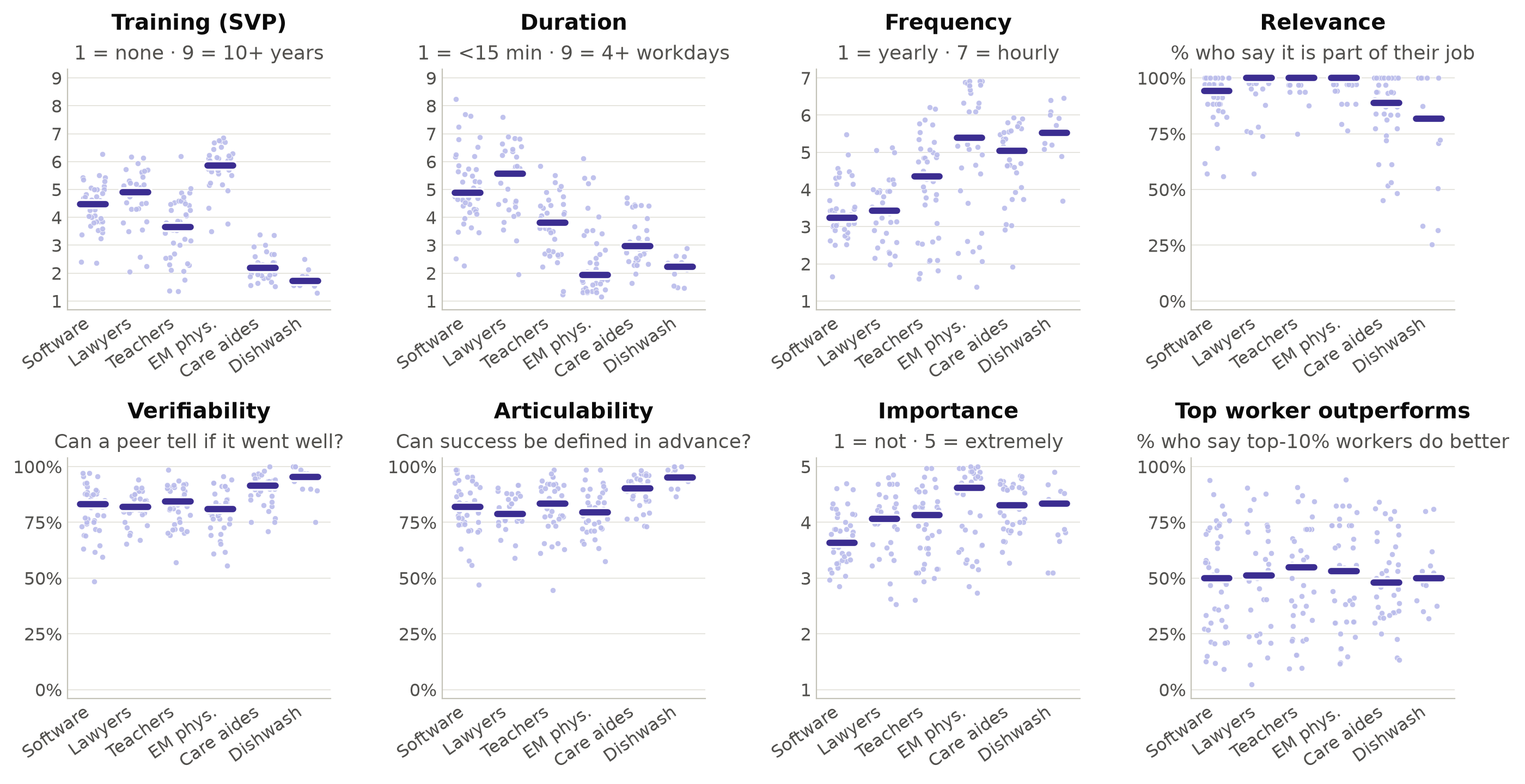}
    \caption{\textbf{Task characteristics by occupation.} Each dot is one \sonet statement's estimate; bars mark occupation medians.}
    \label{fig:items-by-occupation}
\end{figure}

\begin{figure}[H]
    \centering
    \includegraphics[width=.8\linewidth]{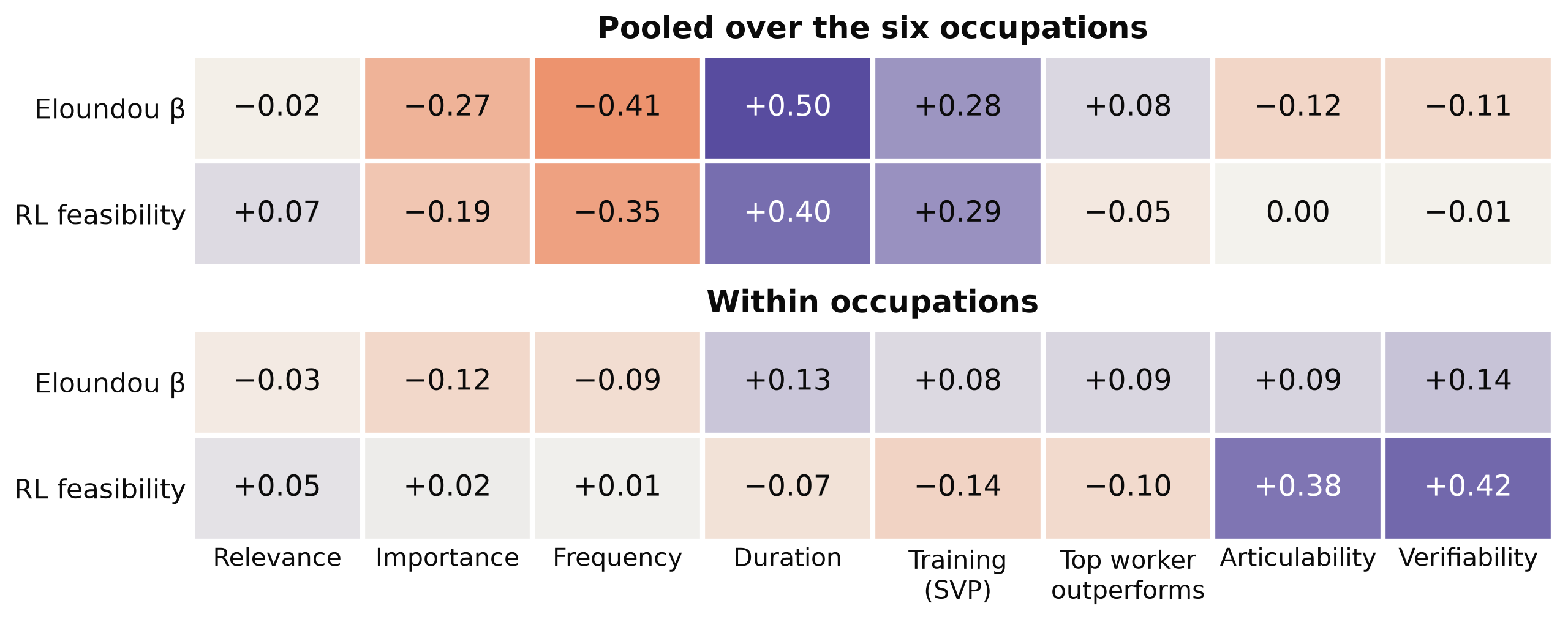}
    \caption{\textbf{Correlation of predicted exposure with task characteristics.} Spearman correlations across \sonet statements. \emph{Pooled}: over the statements of all six occupations. \emph{Within occupations}: of percentile ranks computed within each occupation, so differences between occupations do not contribute.}
    \label{fig:exposure-items-corr}
\end{figure}

Beyond the statements themselves, \sonet records information about each task that is relevant for policy and measurement. The 318 incumbents who rated \sonet statements also reported each task's training requirements, frequency, duration, verifiability, and variation in performance. \Cref{fig:items-by-occupation} shows each statement's estimates by occupation, and \Cref{fig:exposure-items-corr} their correlation with the two predicted exposure measures (\Cref{subsec:task-exposure}).

\paragraph{Occupations differ in training requirements, task frequency, and task duration.} Physicians, Personal Care Aides, and Dishwashers perform shorter tasks more frequently, while Software Developers, Lawyers, and Teachers perform longer tasks less often (\Cref{fig:items-by-occupation}). This finding is consistent with how we define task granularity: as goal-directed activities that abstract from the specific contexts in which they are performed. Under this definition, it is plausible that Software Developers, Lawyers, and Teachers work toward the same goal for longer, as for them \enquote{projects} are, by virtue of their jobs, longer. Emergency Physicians, Dishwashers, and Personal Care Aides have jobs that are structured by shorter intervals: visits in the emergency room, visits to those that the care aide cares for, and cleaning shifts, respectively.

The same two groups also differ in how training requirements vary across tasks. Physicians, Aides, and Dishwashers report similar requirements across their tasks, despite large differences in overall preparation, whereas Developers, Lawyers, and Teachers report more varied requirements.  The variance suggests a greater prevalence of on-the-job training and task-specific practice beyond the required training to start in the job.

\paragraph{RL feasibility aligns with verifiability, but not expertise.} Within occupations, tasks that are easier to describe and verify receive higher RL feasibility scores (\Cref{fig:exposure-items-corr}), while tasks requiring more vocational preparation receive lower scores ($\rho=-0.14$), as do tasks for which more respondents report that top workers clearly outperform median workers ($\rho=-0.10$). Eloundou-$\beta$ is at most weakly related to any of these characteristics within occupations ($\lvert\rho\rvert\le0.14$).

\end{document}